\documentclass[%
 reprints,nofootinbib
]{revtex4-2}
\PassOptionsToPackage{hypertexnames=false}{hyperref}
\usepackage{iceberg}

\usepackage[caption=false]{subfig}

\def\bra{\langle}
\def\ket{\rangle}
\def\lr{\leftrightarrow}
\def\backslash{\symbol{92}}
\def\ve{\varepsilon}
\def\weight{\mathfrak{w}}

\DeclareMathAlphabet{\dutchcal}{U}{dutchcal}{m}{n}
\docsvlist{A,B,C,D,E,F,G,H,I,J,K,L,M,N,O,P,Q,R,S,T,U,V,W,X,Y,Z}

\docsvlist{a,b,c,d,e,f,g,h,j,k,l,m,n,o,p,q,r,s,t,u,v,w,x,y,z}

\DeclareMathOperator{\sh}{sh}

\DeclareMathOperator{\desc}{desc}

\DeclareMathOperator{\hull}{hull}

\DeclareMathOperator{\diam}{diam}
\DeclareMathOperator{\res}{res}
\DeclareMathOperator{\MW}{MW}
\DeclareMathOperator{\gap}{gap}
\usepackage{accents}

\newcommand{\super}[1]{^{\scriptscriptstyle(#1)}}

\usepackage{dsfont}
\newcommand{\dnum}[1][1]{\mathds{#1}}

\usepackage{tikz-cd} % draw commutative diagram
\usetikzlibrary{matrix,arrows,decorations.pathmorphing}
\usetikzlibrary{fit, shapes.geometric,calc}
\makeatletter

\renewenvironment{algorithm}[1][]{%
  \par\addvspace{\intextsep}%
  \refstepcounter{algorithm}%
  \hrule height.8pt depth0pt \kern2pt%
  \def\caption##1{{\raggedright\textbf{\ALG@name~\thealgorithm}\ ##1\par}%
    \addcontentsline{loa}{algorithm}{\protect\numberline{\thealgorithm}##1}%
    \kern2pt\hrule\kern2pt\nobreak}%
}{%
  \kern2pt\hrule\par\addvspace{\intextsep}%
}
\makeatother

\algdef{SE}[REPEATN]{RepeatN}{EndRepeatN}[1]
{\textbf{repeat} #1 \textbf{times}}
{\textbf{end repeat}}
  
\begin{document}

\title{Almost optimal self-correcting quantum memories in $D\ge 3$ dimensions}
% \title{Almost optimal self-correcting quantum memories}
\author{Andrew C. Yuan}
% \author{Nouédyn Baspin}
% \author{Penguins}
\affiliation{%
 Iceberg Quantum, Sydney
}%
\author{{\scriptsize\texttt{\{andrew\}@iceberg-quantum.com}}}

\begin{abstract}
    We construct self-correcting CSS QLDPC codes in $D\ge 3$ Euclidean dimensions with code parameters $k,d$ and memory time $T_{\rm mem}$, all optimal up to polylogarithmic losses.
    Specifically, the code has parameters $[[L^D,\tilde{\Omega}(L^{D-2}),\tilde{\Omega}(L^{D-1})]]$ and $\log T_{\rm mem} =\tilde{\Omega}(L^{D-2})$.
    In fact, if $\eta_k,\eta_d,\eta_{\rm mem}$ are the corresponding exponents of the poly-log losses $\log^{-\eta} L$, then they can be as small as $\eta_k = 2+\ve$ and $\eta_d = 1+\ve +(D-2)^{-1}$ and $\eta_{\rm mem} = 1+\ve$ for any $\ve >0$.
    % The decoder is also linear in time.
    % The poly-logarithmic $\log^{\eta} L$ losses can be chosen to be small, with exponent $\eta$ given by $1+\ve,(D-1)/(D-2)+\ve,1+\ve$ for $k,d,\log T_{\rm mem}$, respectively, for any $\ve >0$.
    % The poly-logarithmic losses $\log^{\eta}$ possess small exponents, i.e., for any $\ve>0$, we can construct codes with exponent $\eta=1+\ve,4+\ve,1+\ve$ for $k,d,\log T_{\rm mem}$, respectively.
    % The code is naturally Cartesian
    % For example, for any $\ve>0$, we can construct code with $\log T_{\rm mem} = \tilde{\Omega}^{1+\ve}(L^{D-2})$; the numer of logicals and code distance experience similar small exponent polylogarithmic losses.
    % $[[L^D,\tilde{\Omega}^{2+\ve}(L^{D-2}),\tilde{\Omega}^{2(D-1)/(D-2)+\ve}(L^{D-1})]]$ and logarithmic memory time $\log T_{\rm mem} =\tilde{\Omega}^{1+\ve}(L^{D-2})$, where $\tilde{\Omega}^{\eta}$ hides polylogarithmic $\log^{\eta}$ losses of exponent $\eta$.

\end{abstract}

\maketitle

\tableofcontents
\section{Introduction}
\label{sec:intro}

A magnet can remember a bit for years. Thermal fluctuations disturb individual spins, but their collective orientation preserves the stored bit. A long-standing goal of quantum information science is to find a system that can do the same for a quantum state, preserving even the relative phase in a superposition~\cite{dennis2002topological,chesi2010thermodynamic}. In a self-correcting quantum memory, interactions among nearby qubits protect the state during storage, so active error correction can wait until readout. The ultimate goal is to understand what a given volume of matter can achieve: how much quantum information it can store, how large an error it can withstand, and how long it can preserve the entire stored state.

The 4D toric code gave an early example of self-correction~\cite{dennis2002topological,alicki2010thermal}, while its 2D surface code counterpart illustrates why achieving the same protection in low dimensions is difficult. 
Thermal fluctuations can create a pair of excitations and move them apart, extending a string of errors at no additional energy cost. If the string spans the memory, it can change the stored state. 
In fact, Bravyi and Terhal proved that every two-dimensional local stabilizer code admits a string-like logical error with a bounded energy barrier, ruling out a growing energy barrier for this class of memories~\cite{bravyi2009nogo}.

The 2D obstruction prompted a search for larger energy barriers in 3D (Fig.~\ref{fig:memory-timeline}). Haah's cubic code avoids string-like logical errors and has a logarithmic barrier~\cite{haah2011local,bravyihaah2011landscape}, yet thermalizes rapidly at every positive temperature~\cite{stengele2026haah}. Michnicki's welded code forces errors to branch, giving a polynomial barrier~\cite{michnicki2014welded} whose cost can be offset by the many possible error paths~\cite{siva2016marginal}. Even Layer codes~\cite{williamson2023layer,yuan20264d}, which attain the largest barrier allowed in 3D, were proved not to be self-correcting~\cite{baspin2025free,yuan2026optimal}.
% Lin, Wang and Hsieh proposed a fractal construction for which a growing energy barrier remains conjectural~\cite{lin2024proposals}. 

Balasubramanian, Davydova and Lin (BDL) took a decisive step toward this goal by proving that self-correction is possible in three spatial dimensions, resolving a question that had remained open for more than two decades~\cite{balasubramanian2026passive}. Their construction stores one qubit at a fixed, sufficiently low temperature. 
As the system size grows, the time for which that qubit can be recovered grows without bound.
From the standpoint of storage capacity and lifetime, however, BDL's guarantees are much less than ideal. 
The number of stored qubits stays fixed as the system grows, while the proof guarantees a lifetime at least exponential in $L^\alpha$, with an estimated side-length $L$ exponent $\alpha\approx 0.006$.

The gap between existence and optimality persists even in four dimensions, where self-correction has long been known. 
The 4D toric code stores a fixed number of logical qubits. Its distance is $L^2$, meaning that an undetectable error that changes the stored state must act on at least $L^2$ qubits. At a fixed, sufficiently low temperature, the logarithm of its lifetime grows linearly with $L$~\cite{dennis2002topological,alicki2010thermal}. Here we construct a family of self-correcting memories in every fixed dimension $D\geq 3$ that simultaneously approaches the limits on storage, distance and (log-)lifetime, all up to poly-logarithmic corrections.

\begin{figure}[tb]
    \centering
    \resizebox{\linewidth}{!}{\begin{tikzpicture}[
    x=.55cm,y=1cm,font=\sffamily\small,
    milestone/.style={align=center,draw=memoryblue,fill=memoryblue!5,
        rounded corners=2pt,inner xsep=5pt,inner ysep=4pt},
]
\definecolor{memoryblue}{HTML}{245684}
\draw[->,>=stealth,line width=.9pt] (-.7,0) -- (30.9,0);
% Offsets are in years from 1 January 1997, using the actual length of each year.
\foreach \offset/\entry/\labelx/\height in {
    0.51781/{\textbf{(1)}}/0.518/0.34,% 1997-07-09  arXiv:quant-ph/9707021v1
    4.81096/{\textbf{(2)}}/4.811/0.34,% 2001-10-24  arXiv:quant-ph/0110143v1
    7.26503/{(3)}/7.265/0.34,% 2004-04-07  arXiv:cond-mat/0404182v1
    8.41644/{(4)}/8.416/0.34,% 2005-06-02  arXiv:quant-ph/0506023v1
    11.77596/{(5)}/11.776/0.34,% 2008-10-11  arXiv:0810.1983v1
    14.02466/{\textbf{(6)}}/13.700/0.58,% 2011-01-10  arXiv:1101.1962v1
    14.38082/{(7)}/14.580/1.06,% 2011-05-20  arXiv:1105.4159v1
    15.62295/{(8)}/15.830/0.32,% 2012-08-16  arXiv:1208.3496v1
    16.67123/{(9)}/16.660/0.82,% 2013-09-03  arXiv:1309.0621v1
    17.89863/{(10)}/17.899/0.34,% 2014-11-25  arXiv:1411.7046v1
    21.33425/{(11)}/21.334/0.34,% 2018-05-03  arXiv:1805.01474v1
    26.73973/{\textbf{(12)}}/26.140/0.52,% 2023-09-28  arXiv:2309.16503v1
    27.84426/{(13)}/27.720/0.95,% 2024-11-05  arXiv:2411.03115v1
    28.76438/{(14)}/28.870/0.35}% 2025-10-07  arXiv:2510.05479v1
{
    \node[anchor=south,inner sep=1pt] at (\labelx,\height) {\entry};
    \draw[black!60] (\labelx,\height) -- (\offset,0);
    \fill (\offset,0) circle (.95pt);
}
\foreach \year in {1997,2001,2004,2005,2008,2011,2012,2013,2014,2018,2023,2024,2025,2026,2027}{
    \pgfmathtruncatemacro{\offset}{\year-1997}
    \draw[black!65] (\offset,0) -- (\offset,-.08);
    \node[rotate=55,anchor=east,inner sep=1pt,font=\sffamily\bfseries\small]
        at (\offset,-.08) {\year};
}
\node[milestone] (bdl) at (21.8,2.24)
    {\textbf{BDL}~\cite{balasubramanian2026passive}\\Self-correction in 3D};
\node[milestone] (ours) at (30.1,2.24)
    {\textbf{This work: all $D\geq 3$}\\Near-optimal storage, distance\\and log-lifetime};
% BDL preprint: 2026-05-11. This manuscript: 2026-11-18.
\draw[memoryblue] (bdl.south) -- (21.8,1.42) -- (29.35616,1.42) -- (29.35616,0);
\draw[memoryblue] (ours.south) -- (29.87945,0);
\foreach \offset in {29.35616,29.87945}
    \fill[memoryblue] (\offset,0) circle (1.75pt);
\end{tikzpicture}}
    \par\smallskip
    {\small\raggedright
    \begin{tabular*}{\linewidth}{@{}r@{\enspace}p{.423\linewidth}@{\extracolsep{\fill}}r@{\enspace}p{.438\linewidth}@{}}
    \href{https://arxiv.org/abs/quant-ph/9707021v1}{\textbf{(1)}} & \textbf{2D toric code}~\cite{kitaev1997fault} & \href{https://arxiv.org/abs/1208.3496v1}{(8)} & Welded code with a power-law barrier~\cite{michnicki2012welding} \\
    \href{https://arxiv.org/abs/quant-ph/0110143v1}{\textbf{(2)}} & \textbf{4D toric memory}~\cite{dennis2002topological} & \href{https://arxiv.org/abs/1309.0621v1}{(9)} & Toric code coupled to a 3D bosonic bath~\cite{pedrocchi2013bosonic} \\
    \href{https://arxiv.org/abs/cond-mat/0404182v1}{(3)} & Slow relaxation in a 3D spin model~\cite{chamon2005glassiness} & \href{https://arxiv.org/abs/1411.7046v1}{(10)} & Fractal product code proposal~\cite{brell2014proposal} \\
    \href{https://arxiv.org/abs/quant-ph/0506023v1}{(4)} & Subsystem memory proposal~\cite{bacon2006operator} & \href{https://arxiv.org/abs/1805.01474v1}{(11)} & Protection by an enforced symmetry~\cite{roberts2020symmetry} \\
    \href{https://arxiv.org/abs/0810.1983v1}{(5)} & 2D stabilizer-code obstruction~\cite{bravyi2009nogo} & \href{https://arxiv.org/abs/2309.16503v1}{\textbf{(12)}} & \textbf{Layer codes with a linear energy barrier}~\cite{williamson2023layer} \\
    \href{https://arxiv.org/abs/1101.1962v1}{\textbf{(6)}} & \textbf{Haah's cubic code without logical strings}~\cite{haah2011local} & \href{https://arxiv.org/abs/2411.03115v1}{(13)} & Cubic and fractal candidates~\cite{lin2024proposals} \\
    \href{https://arxiv.org/abs/1105.4159v1}{(7)} & Logarithmic barrier in the cubic code~\cite{bravyihaah2011landscape} & \href{https://arxiv.org/abs/2510.05479v1}{(14)} & Thermal simulations of cored product codes~\cite{roberts2025cored} \\
    \end{tabular*}\par}
    \caption{From the toric codes to self-correcting memories in three dimensions. BDL proved that one qubit can be protected passively in 3D for a time exponential in a power of the side length. The present work approaches the geometric limits on storage, distance and log-lifetime simultaneously.}
    \label{fig:memory-timeline}
\end{figure}

Geometric bounds give a target for each dimension. Let $k$ be the number of encoded qubits, $d$ the distance, and $\Delta$ the energy barrier. For a local stabilizer code in a box of side length $L$ at bounded qubit density, the Bravyi--Poulin--Terhal tradeoff~\cite{bravyi2010tradeoffs} and the Bravyi--Terhal bounds~\cite{bravyi2009nogo} give
\begin{equation}
    k\,d^{2/(D-1)}=O(L^D), \qquad
    d=O(L^{D-1}), \qquad
    \Delta=O(L^{D-2}).
\end{equation}
At the largest distance scaling, the first bound allows order $L^{D-2}$ encoded qubits. As the Layer codes illustrate, even a code that attains the optimal energy barrier can have a log-lifetime far below that scale. The path of local errors used to prove the barrier bound does, however, give an upper bound on the lifetime: for the local thermal dynamics considered here, we use this path to show that $\log T_{\rm mem}=O(L^{D-2})$ at fixed temperature (Appendix~\ref{sec:memory-upper-bound}).

Our construction nearly attains this upper bound on the log-lifetime while also approaching the largest allowed distance and the largest storage capacity compatible with that distance. In every fixed dimension $D\geq 3$, the same family achieves all three scalings up to polylogarithmic factors at a fixed, sufficiently low temperature:
\begin{equation}
    k=\widetilde{\Theta}(L^{D-2}), \qquad
    d=\widetilde{\Theta}(L^{D-1}), \qquad
    \log T_{\rm mem}=\widetilde{\Theta}(L^{D-2}).
\end{equation}
The tilde allows factors that are powers of $\log L$. In three dimensions, for example, the distance is nearly $L^2$, while both the number of stored qubits and the logarithm of their joint storage time grow nearly linearly in $L$.

\begin{figure}[tb]
    \centering
    \resizebox{\linewidth}{!}{\begin{tikzpicture}[font=\sffamily\small,line cap=round,line join=round]
\definecolor{ovblue}{HTML}{3269BD}
\definecolor{ovgold}{HTML}{D9A518}
\definecolor{ovred}{HTML}{D64B4B}
\definecolor{ovink}{HTML}{233747}
\useasboundingbox (0,3.05) rectangle (16,11.1);
\node[anchor=west,font=\sffamily\bfseries] at (0.05,10.8) {\textbf{a}\quad Almost optimal 3D quantum memory};
\node[anchor=west,font=\sffamily\bfseries] at (9.1,10.8) {\textbf{b}\quad Protection across scales};
\draw[ovblue!35,line width=0.7pt] (1.9100,4.7700) -- (4.9500,3.7700);
\draw[ovblue!35,line width=0.7pt] (1.9100,7.8900) -- (4.9500,6.8900);
\draw[ovblue!35,line width=0.7pt] (3.7500,6.4100) -- (6.7900,5.4100);
\draw[ovblue!35,line width=0.7pt] (3.7500,9.5300) -- (6.7900,8.5300);
\draw[ovblue!35,line width=0.7pt] (1.9100,4.7700) -- (3.7500,6.4100);
\draw[ovblue!35,line width=0.7pt] (1.9100,7.8900) -- (3.7500,9.5300);
\draw[ovblue!35,line width=0.7pt] (4.9500,3.7700) -- (6.7900,5.4100);
\draw[ovblue!35,line width=0.7pt] (4.9500,6.8900) -- (6.7900,8.5300);
\draw[ovblue!35,line width=0.7pt] (1.9100,4.7700) -- (1.9100,7.8900);
\draw[ovblue!35,line width=0.7pt] (3.7500,6.4100) -- (3.7500,9.5300);
\draw[ovblue!35,line width=0.7pt] (4.9500,3.7700) -- (4.9500,6.8900);
\draw[ovblue!35,line width=0.7pt] (6.7900,5.4100) -- (6.7900,8.5300);
\draw[ovblue,line width=0.95pt] (2.0780,5.0610) -- (4.2060,4.3610);
\draw[ovblue,line width=0.95pt] (2.0780,7.3230) -- (4.2060,6.6230);
\draw[ovblue,line width=0.95pt] (3.2740,6.1270) -- (5.4020,5.4270);
\draw[ovblue,line width=0.95pt] (3.2740,8.3890) -- (5.4020,7.6890);
\draw[ovblue,line width=0.95pt] (2.0780,5.0610) -- (3.2740,6.1270);
\draw[ovblue,line width=0.95pt] (2.0780,7.3230) -- (3.2740,8.3890);
\draw[ovblue,line width=0.95pt] (4.2060,4.3610) -- (5.4020,5.4270);
\draw[ovblue,line width=0.95pt] (4.2060,6.6230) -- (5.4020,7.6890);
\draw[ovblue,line width=0.95pt] (2.0780,5.0610) -- (2.0780,7.3230);
\draw[ovblue,line width=0.95pt] (3.2740,6.1270) -- (3.2740,8.3890);
\draw[ovblue,line width=0.95pt] (4.2060,4.3610) -- (4.2060,6.6230);
\draw[ovblue,line width=0.95pt] (5.4020,5.4270) -- (5.4020,7.6890);
\draw[ovblue!65,line width=0.95pt] (3.4200,5.9390) -- (5.3960,5.2890);
\draw[ovblue!65,line width=0.95pt] (3.4200,8.0450) -- (5.3960,7.3950);
\draw[ovblue!65,line width=0.95pt] (4.5700,6.9640) -- (6.5460,6.3140);
\draw[ovblue!65,line width=0.95pt] (4.5700,9.0700) -- (6.5460,8.4200);
\draw[ovblue!65,line width=0.95pt] (3.4200,5.9390) -- (4.5700,6.9640);
\draw[ovblue!65,line width=0.95pt] (3.4200,8.0450) -- (4.5700,9.0700);
\draw[ovblue!65,line width=0.95pt] (5.3960,5.2890) -- (6.5460,6.3140);
\draw[ovblue!65,line width=0.95pt] (5.3960,7.3950) -- (6.5460,8.4200);
\draw[ovblue!65,line width=0.95pt] (3.4200,5.9390) -- (3.4200,8.0450);
\draw[ovblue!65,line width=0.95pt] (4.5700,6.9640) -- (4.5700,9.0700);
\draw[ovblue!65,line width=0.95pt] (5.3960,5.2890) -- (5.3960,7.3950);
\draw[ovblue!65,line width=0.95pt] (6.5460,6.3140) -- (6.5460,8.4200);
\draw[ovgold,line width=1.15pt] (2.3680,5.3680) -- (3.4320,5.0180);
\draw[ovgold,line width=1.15pt] (2.3680,6.4600) -- (3.4320,6.1100);
\draw[ovgold,line width=1.15pt] (3.0120,5.9420) -- (4.0760,5.5920);
\draw[ovgold,line width=1.15pt] (3.0120,7.0340) -- (4.0760,6.6840);
\draw[ovgold,line width=1.15pt] (2.3680,5.3680) -- (3.0120,5.9420);
\draw[ovgold,line width=1.15pt] (2.3680,6.4600) -- (3.0120,7.0340);
\draw[ovgold,line width=1.15pt] (3.4320,5.0180) -- (4.0760,5.5920);
\draw[ovgold,line width=1.15pt] (3.4320,6.1100) -- (4.0760,6.6840);
\draw[ovgold,line width=1.15pt] (2.3680,5.3680) -- (2.3680,6.4600);
\draw[ovgold,line width=1.15pt] (3.0120,5.9420) -- (3.0120,7.0340);
\draw[ovgold,line width=1.15pt] (3.4320,5.0180) -- (3.4320,6.1100);
\draw[ovgold,line width=1.15pt] (4.0760,5.5920) -- (4.0760,6.6840);
\fill[ovred] (2.368,5.368) circle (2pt);
\fill[ovred] (4.076,6.684) circle (2pt);
\draw[ovgold,line width=1.15pt] (4.0000,6.5530) -- (4.9120,6.2530);
\draw[ovgold,line width=1.15pt] (4.0000,7.5670) -- (4.9120,7.2670);
\draw[ovgold,line width=1.15pt] (4.5520,7.0450) -- (5.4640,6.7450);
\draw[ovgold,line width=1.15pt] (4.5520,8.0590) -- (5.4640,7.7590);
\draw[ovgold,line width=1.15pt] (4.0000,6.5530) -- (4.5520,7.0450);
\draw[ovgold,line width=1.15pt] (4.0000,7.5670) -- (4.5520,8.0590);
\draw[ovgold,line width=1.15pt] (4.9120,6.2530) -- (5.4640,6.7450);
\draw[ovgold,line width=1.15pt] (4.9120,7.2670) -- (5.4640,7.7590);
\draw[ovgold,line width=1.15pt] (4.0000,6.5530) -- (4.0000,7.5670);
\draw[ovgold,line width=1.15pt] (4.5520,7.0450) -- (4.5520,8.0590);
\draw[ovgold,line width=1.15pt] (4.9120,6.2530) -- (4.9120,7.2670);
\draw[ovgold,line width=1.15pt] (5.4640,6.7450) -- (5.4640,7.7590);
\fill[ovred] (3.9999999999999996,6.553) circle (2pt);
\fill[ovred] (5.464,7.759) circle (2pt);
\draw[ovgold,line width=1.15pt] (5.2800,7.2830) -- (5.8880,7.0830);
\draw[ovgold,line width=1.15pt] (5.2800,7.9850) -- (5.8880,7.7850);
\draw[ovgold,line width=1.15pt] (5.6940,7.6520) -- (6.3020,7.4520);
\draw[ovgold,line width=1.15pt] (5.6940,8.3540) -- (6.3020,8.1540);
\draw[ovgold,line width=1.15pt] (5.2800,7.2830) -- (5.6940,7.6520);
\draw[ovgold,line width=1.15pt] (5.2800,7.9850) -- (5.6940,8.3540);
\draw[ovgold,line width=1.15pt] (5.8880,7.0830) -- (6.3020,7.4520);
\draw[ovgold,line width=1.15pt] (5.8880,7.7850) -- (6.3020,8.1540);
\draw[ovgold,line width=1.15pt] (5.2800,7.2830) -- (5.2800,7.9850);
\draw[ovgold,line width=1.15pt] (5.6940,7.6520) -- (5.6940,8.3540);
\draw[ovgold,line width=1.15pt] (5.8880,7.0830) -- (5.8880,7.7850);
\draw[ovgold,line width=1.15pt] (6.3020,7.4520) -- (6.3020,8.1540);
\fill[ovred] (5.28,7.283) circle (2pt);
\fill[ovred] (6.302,8.154) circle (2pt);
\draw[ovink,line width=2pt] (2.8100,5.8590) -- (2.9772,5.8040) -- (2.9772,5.9756);
\draw[ovink,line width=2pt] (4.8080,7.3260) -- (4.9752,7.2710) -- (4.9752,7.4426);
\draw[ovink,line width=2pt] (5.8140,7.5440) -- (5.9812,7.4890) -- (5.9812,7.6606);
\node[text=ovink] at (4.3,3.75) {Local carriers $\;\cdot\;$ nested protection};
\draw[ovblue,line width=1.5pt] (0.6500,3.3500) -- (1.0500,3.3500);
\node[anchor=west,font=\sffamily\scriptsize] at (1.1500000000000001,3.35) {$X$ carriers};
\draw[ovgold,line width=1.5pt] (3.4000,3.3500) -- (3.8000,3.3500);
\node[anchor=west,font=\sffamily\scriptsize] at (3.8999999999999995,3.35) {Qubit carriers};
\draw[ovred,line width=1.5pt] (6.1500,3.3500) -- (6.5500,3.3500);
\node[anchor=west,font=\sffamily\scriptsize] at (6.6499999999999995,3.35) {$Z$ terminals};
\draw[ovblue!35,line width=.45pt] (9.3500,7.7000) -- (9.3500,9.6200);
\draw[ovblue!35,line width=.45pt] (9.3500,7.7000) -- (11.2700,7.7000);
\draw[ovblue!35,line width=.45pt] (9.6700,7.7000) -- (9.6700,9.6200);
\draw[ovblue!35,line width=.45pt] (9.3500,8.0200) -- (11.2700,8.0200);
\draw[ovblue!35,line width=.45pt] (9.9900,7.7000) -- (9.9900,9.6200);
\draw[ovblue!35,line width=.45pt] (9.3500,8.3400) -- (11.2700,8.3400);
\draw[ovblue!35,line width=.45pt] (10.3100,7.7000) -- (10.3100,9.6200);
\draw[ovblue!35,line width=.45pt] (9.3500,8.6600) -- (11.2700,8.6600);
\draw[ovblue!35,line width=.45pt] (10.6300,7.7000) -- (10.6300,9.6200);
\draw[ovblue!35,line width=.45pt] (9.3500,8.9800) -- (11.2700,8.9800);
\draw[ovblue!35,line width=.45pt] (10.9500,7.7000) -- (10.9500,9.6200);
\draw[ovblue!35,line width=.45pt] (9.3500,9.3000) -- (11.2700,9.3000);
\draw[ovblue!35,line width=.45pt] (11.2700,7.7000) -- (11.2700,9.6200);
\draw[ovblue!35,line width=.45pt] (9.3500,9.6200) -- (11.2700,9.6200);
\draw[ovink,line width=2pt] (9.6500,8.1000) -- (9.9500,8.1000);
\draw[ovink,line width=2pt] (10.6000,9.0500) -- (10.6000,9.3500);
\draw[ovink,line width=2pt] (10.6000,9.3500) -- (10.8500,9.3500);
\draw[ovblue!35,line width=.45pt] (12.4500,7.7000) -- (12.4500,9.6200);
\draw[ovblue!35,line width=.45pt] (12.4500,7.7000) -- (14.3700,7.7000);
\draw[ovblue!35,line width=.45pt] (13.0900,7.7000) -- (13.0900,9.6200);
\draw[ovblue!35,line width=.45pt] (12.4500,8.3400) -- (14.3700,8.3400);
\draw[ovblue!35,line width=.45pt] (13.7300,7.7000) -- (13.7300,9.6200);
\draw[ovblue!35,line width=.45pt] (12.4500,8.9800) -- (14.3700,8.9800);
\draw[ovblue!35,line width=.45pt] (14.3700,7.7000) -- (14.3700,9.6200);
\draw[ovblue!35,line width=.45pt] (12.4500,9.6200) -- (14.3700,9.6200);
\draw[ovink,line width=1.5pt] (13.7500,8.3000) -- (14.0500,8.3000);
\draw[ovblue!35,line width=.45pt] (13.0500,5.4500) -- (13.0500,6.1500);
\draw[ovblue!35,line width=.45pt] (13.0500,5.4500) -- (13.7500,5.4500);
\draw[ovblue!35,line width=.45pt] (13.7500,5.4500) -- (13.7500,6.1500);
\draw[ovblue!35,line width=.45pt] (13.0500,6.1500) -- (13.7500,6.1500);
\node[font=\sffamily\scriptsize] at (10.3,7.35) {Fine scale};
\node[font=\sffamily\scriptsize] at (13.4,7.35) {Coarser scale};
\draw[->,ovink,line width=.9pt] (11.5000,8.6000) -- (12.2000,8.6000);
\draw[->,ovink,line width=.9pt] (13.4000,7.0500) -- (13.4000,6.4500);
\node[align=center,text=ovink] at (10.7,6.45) {Coarse-grained\\readout};
\node[font=\sffamily\scriptsize] at (13.4,5.1) {Stable logical readout};
\node[align=center,text=ovink] at (12.3,4.1) {Rare fine-scale errors become\\sparser at the seed scale};
\node[font=\sffamily\scriptsize,text=ovink] at (12.3,3.35) {\textbf{Passive storage; decoding at readout}};
\end{tikzpicture}}
    \caption{A self-correcting quantum memory in three dimensions.
    \textbf{a}, The memory is built from regions nested at several length scales. Blue wireframes carry $X$ checks, yellow graphs carry qubits, and red points mark $Z$ terminals. Dark segments represent local errors.
    \textbf{b}, At readout, the decoder uses the nested geometry to resolve errors on successively larger scales. The arrows show the steps taken when the stored state is retrieved.}
    \label{fig:memory-overview}
\end{figure}
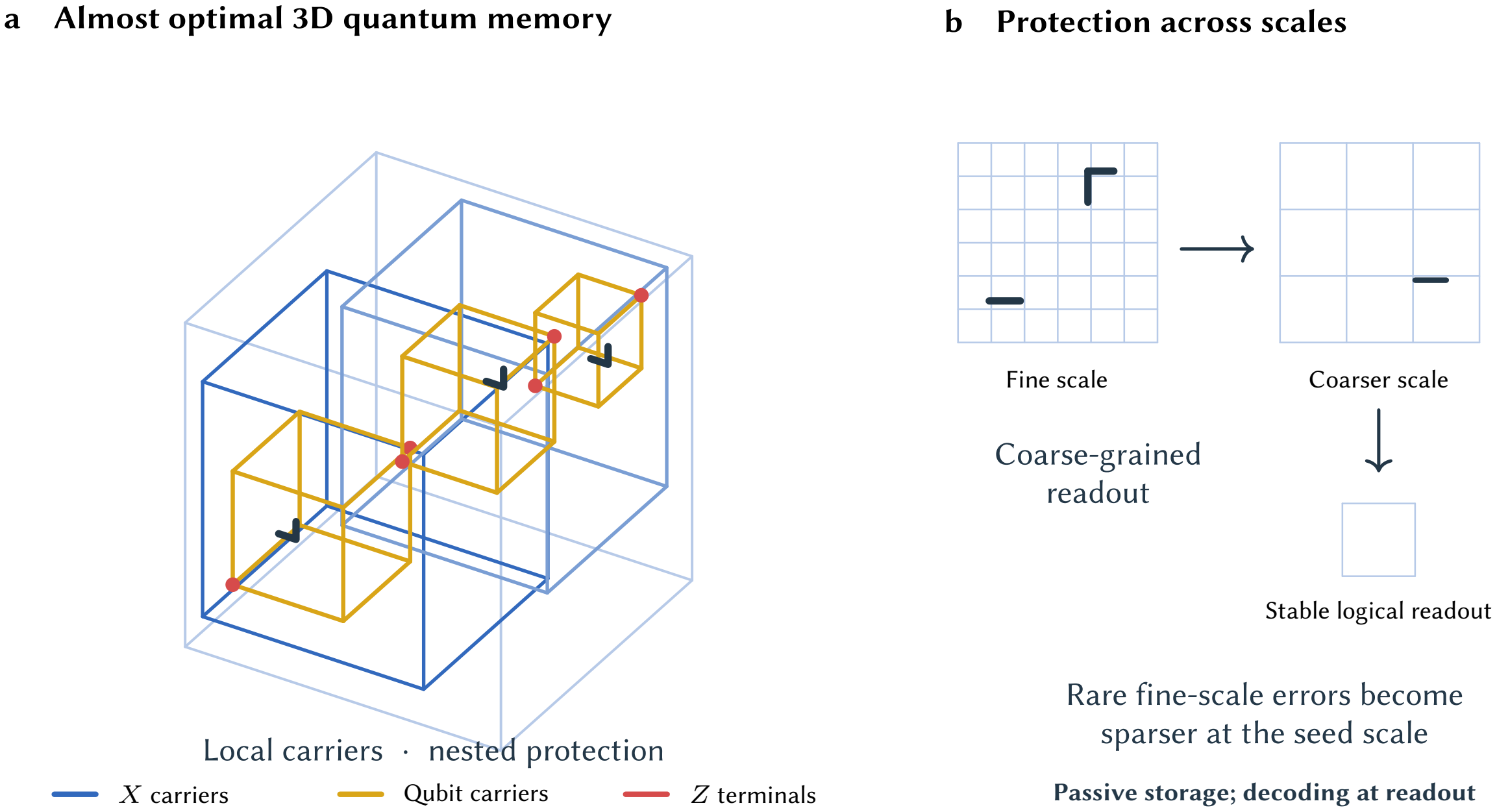

The starting point is a Layer code. It already has the desired storage capacity and distance, yet its optimal energy barrier alone cannot protect the stored state for exponentially long times at fixed temperature~\cite{williamson2023layer,baspin2025free,yuan2026optimal}.\footnote{Subdivision codes also approach the geometric bounds on storage and distance, but with poly-log losses ~\cite{li2026almost,lin2023geometrically}. Lin, Wills and Hsieh conjectured that these codes lack self-correction~\cite{lin2023geometrically}.} We build a new memory by repeatedly encoding the Layer code in nested regions, keeping interactions local at every scale (Fig.~\ref{fig:memory-overview}). The hierarchy is built into the memory during storage. At readout, a decoder resolves local errors within the smallest regions and passes the remaining signs of error to the next scale. We prove that these signs become sparser at each step. By the time they reach the original Layer code, a thermal fluctuation large enough to defeat recovery of the register is exponentially rare. The nesting achieves this protection while preserving the leading powers of $L$ in the capacity and distance.

\section{Overview}

Write $C_0=C\super{0}$ for the seed code, $\Delta_0$ for its energy barrier, and $L_0$ for its side length. Write $L$ for the side length of the output box.
Here, we show that using the RG method refined in \cite{yuan2026one} (and inspired by \cite{balasubramanian2026passive}), a CSS seed code with large energy barrier $\Delta_0$ (but not necessarily self-correcting) can be \textit{enhanced} to a self-correcting code with memory time $\log T_{\rm mem} = \tilde{\Omega}(\Delta_0)$ by adding a poly-logarithmic overhead.
It then follows that if the seed code is optimal (BPT saturating) in $D\ge 3$ dimensions, and the RG method is well-defined in $D$ dimensions, then the final output code is self-correcting with \textit{almost} optimal code parameters and memory time.

We adopt the notation of Ref.~\cite{yuan2026one} for level maps and towers of codes. Section~\ref{sec:prelim} collects the CSS code and strong deformation retract conventions used throughout.

\subsection{Adversarial Stability}

Generally, to prove that a QLDPC code (equipped with some decoder) is self-correcting, it's sufficient to prove that the decoder is \textbf{stochastically stable}, i.e., (valid) syndromes are \textit{unstable} relative to the decoder with exponentially small probability \cite{balasubramanian2026passive,alicki2010thermal}.
Although a code with large energy barrier $\Delta$ does not necessarily imply stochastic stability, we can, however, prove that it implies \textbf{adversarial stability}, i.e., there exists a decoder such that syndromes with weight $O(\Delta)$ are stable relative to the decoder.
The \textit{adversarial} property will then be \textit{enhanced} to its stochastic counterpart via the RG method in \cite{yuan2026one} by adding a polylog overhead.

\begin{definition}[Stability]
    Let $C$ be a QLDPC CSS code with decoder $\cE$. Then a valid syndrome $\sigma$ is \textbf{stable} relative to $\cE$ if for any single qubit $q\in \cQ$
    \begin{equation}
        q + \cE(\sigma) + \cE(\sigma+\delta q) \in \im \delta
    \end{equation}
\end{definition}

\begin{definition}
    Let $C$ be a QLDPC code with decoder $\cE$. Then $\cE$ is \textbf{adversarially $w$-stable} with \textbf{radius} $\Delta_w(\cE)$ if
    \begin{equation}
        e +\cE(\sigma_-) + \cE(\sigma_+) \in \im \delta
    \end{equation}
    for any valid syndromes $\sigma_\pm \in \im \delta$ with difference $\sigma_+ +\sigma_- =\delta e$ where $|e|\le w$, and weight $|\sigma|,|\tau|\le R$.
    We omit $w$ if $w=1$.
\end{definition}

\begin{lemma}[Energy implies Adversarial Stability]
    \label{lem:energy-implies-adv-stability}
    Let $C$ be a QLDPC code with energy $w$-barrier\footnote{Permit $(\le w)$-step Pauli paths \cite{yuan20264d}, instead of only single-step Pauli paths} $\Delta_w$. 
    Then there exists decoder $\cE:\im \delta \to Q$ which is adversarially $w$-stable with radius
    \begin{equation}
        \Delta_{w}(\cE) = \left\lfloor \frac{\Delta_{w}-1}{2}\right\rfloor
    \end{equation}
\end{lemma}

\begin{remark}[Compare with Code distance]
    Note that the global min-weight (MW) decoder has decoding distance 
    \begin{equation}
        d(\MW) = \left\lfloor \frac{d-1}{2}\right\rfloor
    \end{equation}
\end{remark}

\begin{remark}[Efficiency]
    \label{rem:efficiency}
    Note that the existence of adversarially stable decoder does not tell us whether the decoder is efficient or not; similar to how the global min-weight decoder is not efficient.
    For efficiency, we use the good quantum locally testable codes of Ref.~\cite{gay2026asymptotically}; Appendix~\ref{sec:stable-decoder} proves linear-time adversarially stable decoding and its transfer to Layer Codes.
\end{remark}
\begin{proof}
    Let's focus on the case where $w=1$; the general case is similar.
    Let $2R <\Delta$.
    Consider an abstract graph with vertices consisting all valid syndromes $\sigma\in \im \delta$ with weight $|\sigma| \le R$, and edges $\sigma \tau$ if there exists a single qubit $q$ such that $\sigma +\tau = \delta q$.
    We will allow possible parallel edges so that each edge is labeled by a distinct qubit $q$.
    Consider a closed path on this abstract graph starting from $\sigma_0$.
    Note that the accumulated single-qubit Pauli path from $\sigma_0 \to \sigma_i$ is given by
    \begin{equation}
        \gamma_i = \sum_{j\le i} q_j
    \end{equation}
    where $q_j$ labels the edge between $\sigma_{j-1},\sigma_j$.
    Note that $|\delta \gamma_i| = |\sigma_0 + \sigma_{i}|\le 2R$ and thus $\gamma$ is a single-qubit Pauli path which does not surpass the energy barrier.
    In particular, if $\sigma_n = \sigma_0$, then $\delta \gamma_n = 0$ and thus error $\gamma_n$ due to the closed path must be a stabilizer, i.e., $\gamma_n\in \im \delta$.
    Now consider the decoder defined as follows.
    For every connected component of the abstract graph, choose a spanning tree $T$ with root $\sigma_*$ and let $f_*\in Q$ be any error such that $\sigma_* = \delta f_*$.
    Then given any valid $\sigma$ with weight $|\sigma|<R$, let $\gamma =\gamma(\sigma_* \to \sigma)$ be the unique path from root $\sigma_* \to \sigma$ in the spanning tree $T$ and define 
    \begin{equation}
        f(\sigma) = f_* +\gamma
    \end{equation} 
    where, with slight abuse of notation, $\gamma$ also denotes the summation of single-qubits along the path.
    Then it's clear that $\delta f(\sigma) = \sigma$, but more importantly, we see that if $\sigma+ \tau =\delta q$ with weight $|\sigma|,|\tau|\le R$, then
    \begin{align}
        q + f(\sigma) + f(\tau) = q + \gamma(\sigma_* \to \sigma) + \gamma(\sigma_* \to \tau) \in \im \delta
    \end{align}
    where we used the fact that the right-side is a closed path.

\end{proof}

\subsection{Enhance}
For completeness, we collect the necessary lemmas and statements in \cite{yuan2026one} here.

\begin{remark}[Setup, \cite{yuan2026one}]
    \label{rem:setup}
    Let $\bar{\Theta}$ be a QLDPC preserving, bounded level map, and consider the tower $\bm{C}$ constructed with QLDPC seed code $C_0$ so that the tower $\bm{C}$ is uniformly QLDPC.
    It is also equipped with cleaning $f$ with contraction $\kappa<1$.    
    The corresponding constants are collected as
    \begin{equation}
        \label{eq:constants}
        \Delta_{\rm sh},\fw,\fd,\kappa
    \end{equation}
    where $\Delta_{\rm sh}$ is the uniform bound on the layers and $\fw,\fd$ denote the max check weight and qubit degrees of uniformly QLDPC $\bm{C}$, respectively.
    We further assume that the seed code $C_0$ is \textbf{locally trivial}, i.e., every physical ($X$-Pauli) error $h$ in the seed code $C_0$ supported within one seed $X$-check or one qubit such that $\delta h=0$ is a stabilizer $h\in \im \delta$, and similarly for $Z$-Pauli errors.
    
\end{remark}

\begin{definition}[Noise Model]
    \label{def:noise-model}
    By Remark \ref{rem:setup}, the output code is the final level $C\super{\ell}$.
    Since the construction is CSS and symmetric in $X,Z$-sectors, we shall treat $Z$-type syndromes (induced from $X$-Pauli errors) without loss of generality.
    Hence, consider $\sigma\super{\ell} \in \im \delta \cap Z\super{\ell}$ which satisfies the Gibbs measure at inverse temperature $\beta$, i.e.,
    \begin{equation}
        \Pr_{\beta}[\sigma\super{\ell}] \propto e^{-\beta|\sigma\super{\ell}|}
    \end{equation}
\end{definition}

\begin{lemma}[Gibbs is LS, \cite{yuan2026one}]
    \label{lem:Gibbs-is-LS}
    The Gibbs measure at inverse temperature $\beta$ is local stochastic (LS) with error rate $p=e^{-\beta}$, i.e., for any subset $K\subseteq \cZ\super{\ell}$,
    \begin{equation}
        \Pr_{\beta} [K\subseteq \sigma\super{\ell}] \le p^{|K|}
    \end{equation}
\end{lemma}

% \begin{definition}[Noise Model]
%     \label{def:noise-model}
%     By Remark \ref{rem:setup}, the output code is the final level $C\super{\ell}$.
%     Since the construction is CSS and symmetric in $X,Z$-sectors, we shall treat $X$-type Pauli errors $e\super{\ell}$ without loss of generality, so that $e\super{\ell}\in Q\super{\ell}$ is \textbf{local stochastic (LS)} with \textbf{error rate} $p$, i.e.,
%     \begin{equation}
%         \Pr[\cS \subseteq e\super{\ell}] \le p^{|\cS|}
%     \end{equation}
%     for any fixed collection of qubits $\cS\subseteq \cQ\super{\ell}$.
%     Note $\sigma\super{\ell}=\delta e\super{\ell}$ is the measured syndrome; since we are dealing with self-correction, measurement errors are absent.
%     By Remark \ref{rem:setup}, let $\bm{e}$ to be the descent history of $e\super{\ell}$, i.e., $e\super{i-1} = \desc e\super{i}$ for all $i\in [\ell]$, so that $e\super{0}$ is the \textbf{seed level error} descended from physical error $e\super{\ell}$.
% \end{definition}

% \begin{definition}[RG Decoder]
%     Let $\bm{\sigma}$ be the syndrome descent history with cleaning history $\bm{f}$ so that $f\super{i}=f(\sigma\super{i})$.
%     The \textbf{RG decoder} for $C\super{\ell}$ is defined as 
%     \begin{equation}
%         \cE(\sigma\super{\ell}) = \Sigma \bm{f} + \cE_0(\sigma\super{0})
%     \end{equation}
%     where $\cE_0$ is the seed level decoder. Note that $\sigma\super{i}$ is valid for all $i\in [0,\ell]$ by construction; we refer to $\sigma\super{0}$ as the \textbf{descended seed level syndrome}
% \end{definition}
\begin{theorem}[Noise Transfer, \cite{yuan2026one}]
    \label{thm:noise-transfer}
    Consider the noise model in Definition \ref{def:noise-model}, and let $\bm{\sigma}$ denote the syndrome history via cleaning, i.e, defined inductively via $\sigma\super{i-1}=\desc \sigma\super{i}$.
    Then there exists $\beta_{\rm c}>\beta_{0}>0$ and $c>0$, depending only on the constants in Eq. \eqref{eq:constants}, such that if the inverse temperature $\beta > \beta_{\rm c}$, then the descended (valid) syndrome $\sigma\super{0}$ at the seed level is LS with error rate $e^{-\gamma_{\beta} \kappa^{-\ell}}$ where $\gamma_{\beta} = c(\beta - \beta_{0})$. In particular,
    \begin{equation}
        \Pr_{\beta} [|\sigma\super{0}|\ge h] \le \exp\left(-h \left(\gamma_{\beta} \kappa^{-\ell} - \log \frac{e|\cZ\super{0}|}{h}\right)\right)
    \end{equation}
\end{theorem}
\begin{proof}
    By utilizing Lemma \ref{lem:Gibbs-is-LS}, the proof is similar to the noise transfer theorem in \cite{yuan2026one}. In particular, using the original constants $0< p_{\rm RG},a<1$ in \cite{yuan2026one}, we have $\beta_0 = -\log p_{\rm RG}$ and $\beta_{\rm c} = \beta_0 - \log a$.
    The final inequality then follows from
    \begin{equation}
        \Pr_{\beta}[|\sigma\super{0}|\ge h] \le \left( |\cZ\super{0}|\atop h\right) e^{-\gamma_{\beta} \kappa^{-\ell}}
    \end{equation}
\end{proof}

\begin{remark}[Enhance]
    \label{rem:enhance}
    By Lemma \ref{lem:energy-implies-adv-stability}, if the seed code has large energy barrier, then by Theorem \ref{thm:noise-transfer}, the RG output code is stochastically stable with the RG decoder provided that $\kappa^{-\ell} = \Omega(\log n)$.
    Since the overhead of the RG embedding is $=O(\Delta_{\sh}^{\ell})$, we see that a poly-logrithmic overhead is sufficient to enhance adversarial stability to stochastic stability.
\end{remark}

\subsection{Main Result}

We use the decoder-defined thermal encoding in Eq.~\eqref{eq:decoder-thermal-encoding}, with the RG decoder in the two CSS sectors. The syndrome is initially Gibbs distributed, and $T_{\rm mem}$ measures recovery of the full register under the single-qubit thermal dynamics of Appendix~\ref{sec:memory-upper-bound}, with bounded update rate per qubit.

\begin{theorem}[Almost Optimal SC]
    \label{thm:almost-optimal-SC}
    Let $D\ge 3$.
    Let $C_0$ be a $D$-dimensional Layer code of side length $L_0$ with optimal (BPT-saturating) parameters, i.e., 
    \begin{equation}
    [[\Theta(L_0^D),\Theta(L_0^{D-2}),\Theta(L_0^{D-1})]], \quad \Delta_0 = \Theta(L_0^{D-2})
    \end{equation}
    Let $\bar{\bm{C}}$ be the tower constructed from $C_0$ and Cartesian nesting $\bar{\Theta}$ (with thickness parameter $s\ge 2$) defined in Section \ref{sec:cartesian} (Theorem \ref{thm:full-step}).
    If $\kappa^{-\ell} =\Theta(\log L_0)$, then $C=C\super{\ell}$ is a $D$-dimensional QLDPC self-correcting code (at sufficient large $\beta$) with almost optimal parameters, i.e.,
    \begin{equation}
    [[\tilde{\Theta}(L^D),\tilde{\Theta}(L^{D-2}),\tilde{\Theta}(L^{D-1})]], \quad \log T_{\rm mem} = \tilde{\Theta}(L^{D-2})
    \end{equation}
\end{theorem}
\begin{remark}[Variations]
    \label{rem:variations}
    The proof only relies on Lemma \ref{lem:energy-implies-adv-stability} and Theorem \ref{thm:noise-transfer}.
    Hence, the seed code does not necessarily need to be the $D$-dimensional Layer codes; it could also be the \textit{almost} optimal subdivision codes \cite{li2026almost,lin2023geometrically,portnoy2023local}.
    Similarly, the $D$-dimensional level map $\bar{\Theta}$ need not be the newly defined Cartesian nesting in this work; it could also be that defined by random embedding in \cite{balasubramanian2026passive} (assuming that their method extends beyond $D=3$ dimensions).
    However, using the $D$-dimensional Layer codes and Cartesian nesting, further properties can be optimized as discussed in the next section, and summarized in Tables~\ref{tab:seed-comparison} and~\ref{tab:rg-comparison}.
\end{remark}
\begin{proof}
    By Theorem \ref{thm:full-step}, the constructed tow $\bar{\bm{C}}$ satisfies the setup in Remark \ref{rem:setup}, and is embedded in $D$-dimensions.
    Let $\cE_0$ be an adversarially $\fw$-stable decoder with radius $\Delta_{\fw}(\cE_0)=\Omega(\Delta_0)$ at the seed code level, whose existence is guaranteed by Lemma \ref{lem:energy-implies-adv-stability}.
    Let $\cE$ be the RG decoder \cite{yuan2026one}, defined as 
    \begin{equation}
        \cE(\sigma\super{\ell}) = \Sigma \bm{f} + \cE_0(\sigma\super{0})
    \end{equation}
    where $\bm{\sigma}$ is th syndrome history defined by $\sigma\super{i-1}=\desc \sigma\super{i}$ for $i\in [\ell]$, and $\bm{f}$ is the cleaning history $f\super{i} = f(\sigma\super{i})$ for $i\in [\ell]$.
    Let us now consider 
    \begin{equation}
        \Pr_{\beta} [\sigma_-\super{\ell} \text{ unstable}]
    \end{equation}
    Since $\sigma_-\super{\ell}$ is a valid syndrome, there exists physical $e_-\super{\ell}$ such that $\sigma_-\super{\ell} = \delta e_-\super{\ell}$.
    If $\sigma\super{\ell}$ is unstable, then there exists single qubit $q = q\super{\ell}$ such that 
    \begin{equation}
        q +\cE(\sigma_-\super{\ell}) + \cE(\sigma_+\super{\ell}) \notin \im \delta
    \end{equation}
    where $\sigma_+\super{\ell} = \delta e_+\super{\ell}$ and $e_+\super{\ell} = e_-\super{\ell} + q$.
    Let $\bm{\sigma}_\pm$ be the syndrome descent of $\sigma_\pm\super{\ell}$ and similarly, let $\bm{e}_\pm$ be the physical descent of $e_\pm\super{\ell}$ so that $\sigma_\pm \super{i} = \delta e_\pm\super{i}$.
    Note that by local stability \cite{yuan2026one,balasubramanian2026passive}, the descended seed level errors $e_\pm\super{0}$ must only differ in $\{\succeq w_q\}$ where $w_{q} = \sh \circ \cdots \circ \sh q$ is the shadow cell at the seed level.
    In particular, we see that 
    \begin{equation}
        q +\cE(\sigma_+\super{\ell}) + \cE(\sigma_-\super{\ell}) = e\super{0} +\cE_0(\sigma_+\super{0}) + \cE_0(\sigma_-\super{0})
    \end{equation}
    where $e\super{0} = e_+\super{0} + e_-\super{0}$ is the difference and must be of weight $\le \fw$ since it is supported in $\{\succeq w_q\}$.
    By definition of $\cE_0$, we see that if $|\sigma_\pm\super{0}|\le \Delta_{\fw\fd}(\cE_0)$, then the right side must be a stabilizer.
    Hence, if $|\sigma_-\super{0}| \le \Delta_{\fw} (\cE_0) - \fw\fd$, then $|\sigma_\pm\super{0}|\le \Delta_{\fw}(\cE_0)$ and thus $\sigma_-\super{\ell}$ would be stable.
    Hence,
    \begin{equation}
        \Pr_{\beta}[\sigma_-\super{\ell} \text{ unstable}] \le \Pr_{\beta}[|\sigma_{-}\super{0}| >\Delta_{\fw}(\cE_0)-\fw\fd ]
    \end{equation} 
    By Theorem \ref{thm:noise-transfer}, we thus have
    \begin{equation}
        \Pr_{\beta}[\sigma_-\super{\ell} \text{ unstable}] \le \exp\left(-\Omega(L_0^{D-2}) \left(\gamma_{\beta} \kappa^{-\ell} - b \log L_0\right)\right)
    \end{equation}
    for some constant $b>0$. Take $\kappa^{-\ell} = \Theta(\log L_0)$ and we see that for sufficiently large $\beta$,
    \begin{equation}
        \Pr_{\beta}[\sigma_-\super{\ell} \text{ unstable}] \le \exp(-\Omega(L_0^{D-2} \log L_0))
    \end{equation}
    To pass from this equilibrium estimate to lifetime, use decoder stability as in Ref.~\cite{balasubramanian2026passive}. Let $U$ contain the full syndromes from which some allowed single-qubit update changes the decoded logical Pauli. For $X$ and $Z$ updates its Gibbs probability is bounded by the sum of the two CSS sector instability probabilities. If $Y$ updates are included, decompose $Y_q$ into $X_q$ followed by $Z_q$: instability requires an unstable first step or an unstable second step at the shifted syndrome. Each such shift changes energy by $O(1)$, so at fixed $\beta$ a union bound over qubits costs at most $O_\beta(n(C))$ in the probability estimate.
    The syndrome marginal is stationary under thermal encoding. If $R$ bounds the total jump rate, the expected number of jumps whose source lies in $U$ up to time $t$ is at most $Rt\mu_\beta(U)$. Along every trajectory with no such jump, the successive decoder corrections telescope modulo stabilizers, so final decoding recovers the whole logical state, including its entanglement with the reference. Thus the recovered entanglement fidelity is at least $1-Rt\mu_\beta(U)$. Since $R=O_\beta(n(C))$, the polynomial prefactors leave the stated logarithmic lifetime scaling unchanged.
    Hence, the memory time satisfies $\log T_{\rm mem} = \Omega(L_0^{D-2} \log L_0)$ for sufficiently large $\beta$.
    Note that the final code $C= C\super{\ell}$ has qubit overhead 
    \begin{equation}
        \label{eq:poly-log-exp}
        \frac{n(C)}{n(C_0)} = O(\Delta_{\sh}\super{\ell}) = O(\log^\alpha L_0), \quad \alpha = \frac{\log \Delta_{\rm sh}}{\log (1/\kappa)}
    \end{equation}
    Hence, almost optimality follows.
    Notice that (almost) optimality of the $\log T_{\rm mem}$ follows from the fact that it's upper bounded by the (monotone) energy barrier (see Appendix \ref{sec:memory-upper-bound}, or specifically, Theorem \ref{thm:slab-sweep-memory-upper}).
\end{proof}

\subsection{Further Properties}

This subsection is devoted to further properties of the almost optimal self-correcting codes constructed in Theorem \ref{thm:almost-optimal-SC}.
We focus mainly on characterizing its poly-log losses and its decoder efficiency.
Tables~\ref{tab:seed-comparison} and~\ref{tab:rg-comparison} compares the choices of seed code and RG construction, respectively.

\begin{table}[htbp]
    \centering
    \caption{Comparison of seed inputs $C_0$. Optimality refers to the $D$-dimensional BPT parameter scaling; decoding guarantees assume suitable efficiently decodable QLDPC inputs.}
    \label{tab:seed-comparison}
    \renewcommand{\arraystretch}{1.2}
    \begin{tabular}{@{}p{0.25\linewidth}p{0.22\linewidth}p{0.20\linewidth}p{0.23\linewidth}@{}}
        \toprule
        Seed code & Optimality & Decoder & Construction \\
        \midrule
        Subdivision codes& Polylogarithmic losses & Almost linear time & Probabilistic embedding \\
        \cite{li2026almost,lin2023geometrically,portnoy2023local} \\
        Layer codes 
        & Exact optimality & Linear time & Explicit construction \\
        \cite{williamson2023layer,yuan20264d,yuan2026optimal} \\
        \bottomrule
    \end{tabular}
\end{table}

\begin{table}[htbp]
    \centering
    \caption{Comparison of RG constructions.}
    \label{tab:rg-comparison}
    \renewcommand{\arraystretch}{1.2}
    \begin{tabular}{@{}p{0.29\linewidth}p{0.38\linewidth}p{0.25\linewidth}@{}}
        \toprule
        RG method & Losses in optimality & Construction \\
        \midrule
        Random embedding (BDL)~\cite{balasubramanian2026passive}
        & Roughly $(\log L)^{\approx100}$ in $D=3$ & Probabilistic embedding \\
        Cartesian nesting (\textbf{this work})
        & Polylogarithmic; Corollary~\ref{cor:polylog-losses} & Explicit construction \\
        \bottomrule
    \end{tabular}
\end{table}

\begin{corollary}[Poly-log Losses]
    \label{cor:polylog-losses}
    Let $\bar{\bm{C}}$ and $C=C\super{\ell}$ be as in Theorem \ref{thm:almost-optimal-SC}.
    Then for any $\ve>0$, by tuning the thickness parameter $s\ge 2$, there exists a code $C$ embedded in a box of side length $L$, and thus with qubits $\Theta(L^D)$, so that its code parameters has poly-log losses characterized by
    \begin{align}
        \frac{k}{L^{D-2}} = \Omega(\log^{-(2+\ve)} L), \quad \frac{d}{L^{D-1}}= \Omega(\log^{-(1+\ve + (D-2)^{-1})} L), \quad \frac{\log T_{\rm mem}}{L^{D-2}} = \Omega(\log^{-(1+\ve)} L)
    \end{align}
\end{corollary}

\begin{proof}
    Let $L_0$ be the seed side length and $L$ the side length of the output box. Lemma~\ref{lem:density} bounds the anchor range and density at each new level independently of $s$. Hence Lemma~\ref{lem:conflict-coloring} gives a uniform bound on every $K_i$. In coordinate $i$ the thickened atlas replaces one anchor site by a block of $sK_i$ sites. Subdivision stays between the extreme blocks, as do the floor-of-center anchors for the next half-step. Thus one half-step multiplies the box side length by at most $Cs$, and a full step by at most $b=C_bs^2$, where $C_b$ is independent of $s$ and of the level. After $\ell$ full steps, the output box has side length $L\le L_0b^\ell$, and bounded density gives $n(C)=O(L^D)$.
    By Theorem~\ref{thm:full-step}, the syndrome and physical contractions per full step are
    \begin{equation}
        \kappa=\frac{\ft}{s^{D-2}},\qquad
        \kappa_{\rm phys}=\frac{4\ft^2\fw^2\fd}{s^{D-1}}.
    \end{equation}
    Descending a minimum-weight nontrivial logical representative preserves its nontrivial class and bounds its reduced weight at the preceding level by $\kappa_{\rm phys}$ times its original weight. Thus each full step increases the distance by a factor of at least $1/\kappa_{\rm phys}$. Fix $s$ large enough that both contractions are less than one, and take $\ell=\lceil\log_{1/\kappa}\log L_0\rceil$, so that $\kappa^{-\ell}=\Theta_s(\log L_0)$. Preservation of the logical dimension, the seed distance, and the instability estimate in the proof of Theorem~\ref{thm:almost-optimal-SC} at sufficiently low fixed temperature give
    \begin{align}
        L &= O(L_0b^\ell), & k&=\Omega(L_0^{D-2}), \nonumber\\
        d&=\Omega(L_0^{D-1}\kappa_{\rm phys}^{-\ell}), & \log T_{\rm mem}&=\Omega(L_0^{D-2}\log L_0).
    \end{align}
    Since $k\le n(C)=O(L^D)$ and $\ell=O_s(\log\log L_0)$, these bounds give $\log L=\Theta(\log L_0)$. Dividing by the respective powers of $L$ gives logarithmic loss exponents
    \begin{equation}
        \eta_k=(D-2)\frac{\log b}{\log(1/\kappa)},\qquad
        \eta_d=\frac{(D-1)\log b-\log(1/\kappa_{\rm phys})}{\log(1/\kappa)},\qquad
        \eta_{\rm mem}=\eta_k-1 .
    \end{equation}
    As $s$ increases, $\log b=2\log s+O(1)$, $\log(1/\kappa)=(D-2)\log s+O(1)$, and $\log(1/\kappa_{\rm phys})=(D-1)\log s+O(1)$. The three exponents thus converge to $2$, $(D-1)/(D-2)$, and $1$, respectively. Given $\ve>0$, one fixed choice of $s$ puts all three within $\ve$ of these limits.
\end{proof} 
\begin{corollary}[Efficiency]
    Let $C\super{-1}$ be the good QLDPC locally testable codes equipped with linear time $O(n(C\super{-1}))$ adversarially stable decoder, and let $C_0$ be the $D$-dimensional Layer Codes constructed with input code $C\super{-1}$.
    Let $\bm{C}$ and $C=C\super{\ell}$ be as in Theorem \ref{thm:almost-optimal-SC}.
    Then $C$ equipped with the RG decoder also runs in linear time $O(n(C))$.
\end{corollary}

\begin{proof}
    Follows from Theorem \ref{thm:stable-layer-decoder} and \ref{thm:almost-optimal-SC}.
\end{proof}

\section{Preliminaries}
\label{sec:prelim}

This section collects the bare minimum preliminaries necessary for the main result, all of which are simply a subset of preliminaries in \cite{yuan2026unified,yuan20264d,yuan2026one}.

\subsection{Notation}
\begin{definition}
    We write $[n]=\{1,...,n\}$ and $[n)=\{1,...,n-1\}$.
    We also write $[a,b]$ to only denote the integer values within the interval and similarly for $[a,b),(a,b],(a,b)$.
    We add a subscript $\R$ if we wish to denote the continuous subsets in $\R$.
    % Write, e.g., $\bm{[0,n]}$, to denote the continuous interval in $\dR$.
\end{definition}

\begin{definition}[Cell Complex]
    Consider a $\F_2$ complex
    \begin{equation}
        C = \cdots \to C_1 \xrightarrow{\partial} C_0
    \end{equation}
    equipped with basis $\cC = \bigsqcup \cC_i$ so that $\cC_i$ is a basis for $C_i$.
    Then $C$ is a \textbf{cell complex} if $|\partial c_1| =2$ for every $c_1\in \cC_1$, in which case, we call basis elements in $(\cC_i)$ $\cC$ as ($i$) \textbf{cells}; for emphasis, we may call $0,1,2$ cells as vertices, edges, and faces, respectively.
    In particular, we call $C$ a \textbf{graph complex} if it only contains $0$ and $1$ cells.
    We also define the $i$\textbf{-skeleton} of $C$ as the trunction of $C$ so that only $j\le i$ cells are included, i.e., $C_{i} \to \cdots \to C_0$.
    We write $C^{\top} = C^{\bullet}$ as the transpose with codifferential $\delta = \partial^{\top}$.
\end{definition}

\begin{definition}[CSS Code]
    \label{def:CSS-code}
    By default, we shall represent a CSS code as a $\F_2$ \textbf{cocomplex} 
    \begin{equation}
        C=X\to Q\to Z
    \end{equation}
    with \textbf{codifferential} $\delta$ satisfying $\delta^2=0$ and $X,Q,Z$ denoting the $\F_2$ space of $X$-check, qubits and $Z$-checks, equipped with basis $\cX,\cQ,\cZ$.
    \begin{itemize}
        \item We reserve notation $x,q,z$ for the \textbf{cells}, i.e., basis elements, in $\cX,\cQ,\cZ$, respectively, and write $x\prec q\prec z$ to denote the adjacency relation so that $\prec$ defines a partial ordering on cells $\cC\equiv \cX\sqcup \cQ\sqcup \cZ$.
        For a subset $\cS\subseteq\cC$, write $\{\succeq\cS\}=\{c\in\cC:\exists s\in\cS,\ c\succeq s\}$ for its upward closure and $\{\preceq\cS\}=\{c\in\cC:\exists s\in\cS,\ c\preceq s\}$ for its downward closure. For a single cell $s$, write these as $\{\succeq s\}$ and $\{\preceq s\}$, respectively.
        \item Note that any \textbf{chain} (element) $c$ in $C$ can be regarded as a subset of cells, and vice-versa, so that the Hamming weight $|c|$ is also the cardinality.
        Write $\dnum_u c = c|_u$ to denote the \textbf{projection} of $c$ onto the cell $u$ so that $\cong \F_2$; similarly define $\dnum_{\cS} c= c|_{\cS}$ to denote that onto a subset $\cS$ of cells, and also write $|c|_{\cS}$ to denote the Hamming weight of the projection $c|_{\cS}$.
        \item  $C$ is \textbf{QLDPC} if the column and row weights of all $\delta$ are bounded; we write $\fw, \fd$ to denote the max check weights and total qubit degrees, respectively, and write $\fw_\alpha,\fd_{\alpha},\alpha=X,Z$ if we wish to emphasize the max check weights and qubit degrees of $X,Z$ checks, separately.
        Also write $x\wedge z\subseteq \cQ$ to denote the common support and $\ft = \max_{xz} |x\wedge z|$ to denote the maximum overlap.
        \item Unless we are referring to cell (co)complexes, we will not use the term $i$-cell, since CSS codes do not have a canonical convention.
        Instead, we refer to $X,Q,Z$ as the $X$-check, qubit, and $Z$-check \textbf{degree}; in particular, $\deg x=X$ and similarly for $q,z$.
    \end{itemize}
\end{definition}

\begin{definition}[Meta-Checks]
    \label{def:meta-checks}
    In the case where the CSS code has meta-checks, we write
    \begin{equation}
        \bar{C} =  MX \to  X\to Q\to Z \to MZ
    \end{equation}
    so that the bar notation emphasizes that the code has meta-checks $\bar{C}=(\bar{C},\bar{\delta})$, while the \textbf{bare code} is simply $C=(C,\delta)$.
    Also note that if \textbf{syndrome} $\sigma\in Z$ is induced by physical errors $\in \im \delta$, we say it is \textbf{valid}, and if it's consistent with all meta-checks $\in \ker \bar{\delta}$, then it is \textbf{clean}.
    It should be noted that even if the bare code is QLDPC, it's possible that meta-check weights and degrees are unbounded.
\end{definition}

% \begin{definition}[Repetition]
%     Let $R=E\to V$ denote the repetition code on a simple path with vertices $\cV$.
%     % It may be worth mentioning that the construction also applies to any tree graph.
% \end{definition}

\begin{definition}[Contractible]
    A (co)complex $C$ is \textbf{(chain) contractible} if its homology $=0$ for all degrees except one, at which the homology is $\cong \F_2$, i.e.,
    \begin{equation}
        H_{\bullet}(C) \cong \F_2 1\{\bullet = \deg \}
    \end{equation}
    For example, a connected tree graph complex is contractible at degree 0.
\end{definition}

\subsection{SDR}

\cite{yuan2026unified} first recognized that the iterative mapping cone is a suitable framework to describe code embedding.
It was then further refined by \cite{balasubramanian2026passive} as an instance of the homological perturbation lemma (HPL).
Hence, this subsection introduces the framework as a strong deformation retract (SDR), a term derived from the homological perturbation lemma (HPL).
For further details, we recommend the reader to refer to the Level Data section in \cite{yuan2026one}.

\begin{definition}[SDR]
    Let $A,B$ denote be (co)complexes. Then $A$ is a \textbf{strong deformation retract (SDR)} of $B$ with associated $(\iota ,\pi,\phi)$ as shown below
    \begin{equation}
        \begin{tikzpicture}[baseline]
        \matrix(a)[matrix of math nodes, nodes in empty cells, nodes={minimum size=25pt},
        row sep=2em, column sep=3em,
        text height=1.25ex, text depth=0.25ex]
        {\cdots & A_{i-1}& A_{i}  & A_{i+1}  &\cdots \\
         \cdots & B_{i-1} & B_{i}  & B_{i+1} & \cdots \\};
        \path[-left to,font=\scriptsize,transform canvas={yshift=0.2ex}]
        (a-1-1) edge (a-1-2)
        (a-1-2) edge (a-1-3)
        (a-1-3) edge (a-1-4)
        (a-1-4) edge (a-1-5)
        (a-2-1) edge (a-2-2)
        (a-2-2) edge (a-2-3)
        (a-2-3) edge (a-2-4)
        (a-2-4) edge (a-2-5);
        \path[left to-,font=\scriptsize,transform canvas={yshift=-0.2ex}]
        (a-2-1) edge node[below]{$\phi$}  (a-2-2)
        (a-2-2) edge node[below]{$\phi$}  (a-2-3)
        (a-2-3) edge node[below]{$\phi$}  (a-2-4)
        (a-2-4) edge node[below]{$\phi$}  (a-2-5);
        \path[-left to,font=\scriptsize,transform canvas={xshift=0.2ex}]
        (a-1-1) edge (a-2-1)
        (a-1-2) edge node[right]{$\iota$}  (a-2-2)
        (a-1-3) edge node[right]{$\iota$}  (a-2-3)
        (a-1-4) edge node[right]{$\iota$}  (a-2-4)
        (a-1-5) edge (a-2-5);
        \path[left to-,font=\scriptsize,transform canvas={xshift=-0.2ex}]
        (a-1-1) edge (a-2-1)
        (a-1-2) edge node[left]{$\pi$}  (a-2-2)
        (a-1-3) edge node[left]{$\pi$}  (a-2-3)
        (a-1-4) edge node[left]{$\pi$}  (a-2-4)
        (a-1-5) edge (a-2-5);
        \end{tikzpicture}
    \end{equation}
    if \textbf{inclusion} $\iota$ and \textbf{projection} $\pi$ are chain maps, $\phi^2 = \pi\phi= \phi\iota=0$, and 
    \begin{equation}
        \pi\iota= \mathrm{id}_A, \quad \iota\pi = \mathrm{id}_B + \phi\delta +\delta \phi
    \end{equation}
    We write $A\to B$ is an SDR with tuple $(\iota,\pi,\phi)$.
\end{definition}

\begin{example}[Subidivision]
    In topology, subdivision between \textbf{coarse} cells and \textbf{fine} cells $A_{\rm c} \to A_{\rm f}$ is an SDR, e.g., subdividing edges of a graph.
    See, e.g., Lemma \ref{lem:subdivision-SDR}, for a detailed example.
\end{example}

\begin{remark}[Homology Equivalence]
    \label{rem:homology-equivalence}
    If $A\to B$ forms an SDR with tuple $(\iota,\pi,\phi)$, then $H_{\bullet}(A) \cong H_{\bullet}(B)$ with bijective maps $[\iota],[\pi]$ (which are induced via the quotient map).
    In particular, note that
    \begin{equation}
        \ker \delta =  \iota (\ker\delta)+ \im \delta
    \end{equation}
    In terms of CSS codes, this implies that logicals are equal to an inclusion up to stabilizers; similarly, clean syndromes are equal to an inclusion up to valid syndromes.
\end{remark}

\begin{remark}[Composition]
    \label{rem:composed-SDR}
    It's straightforward to check that if $A_0\to A_1 \to A_2$ is a sequence of SDRs with tuples $(\iota_1,\pi_1,\phi_1)$ and $(\iota_2,\pi_2,\phi_2)$, then $A_0 \to A_2$ is a SDR with tuple
    \begin{equation}
        \iota = \iota_2\iota_1, \quad \pi = \pi_1\pi_2, \quad \phi = \phi_2 + \iota_2 \phi_1 \pi_2 
    \end{equation}
\end{remark}

\begin{remark}[Tensor Product]
    \label{rem:tensor-prod}
    It's straightforward to check that if $A_h \to B_h$ are SDRs with tuples $(\iota_h,\pi_h,\phi_h)$, and $A,B$ denote the tensor products of $A_h,B_h$, respectively, then $A\to B$ is a SDR with tuple
    \begin{equation}
        \iota = \bigotimes_h \iota_h, \quad \pi =\bigotimes_{h} \pi_h, \quad \phi = \sum_{h} \bigotimes_{s < h}(\iota_s \pi_s) \otimes \phi_h \otimes \bigotimes_{s>h} \mathrm{id}
    \end{equation}
\end{remark}

\section{Cartesian Nesting}
\label{sec:cartesian}

For consistency, we shall follow the notation of the preliminary section in \cite{yuan2026one}.
Similar to \cite{yuan2026one}, we shall construct the half step $\bar{\Gamma}$, which ultimately defines the level map $\bar{\Theta}=\bar{\Gamma}_*\circ \bar{\Gamma}$ where $\bar{\Gamma}_*$ is the dual step of $\bar{\Gamma}$.
Let $C= X\to Q\to Z$ be a complex with cells in $\cC = \cX\sqcup \cQ \sqcup \cZ$ and partial order $\prec $. Denote weights $\fw_{\alpha},\fd_{\alpha}$ for $\alpha=X,Z$ and max overlap $\ft= \max |x \wedge z|\ge 2$.

\subsection{Half-Step}

\begin{figure}[tb]
    \centering
    \definecolor{cartblue}{HTML}{3269BD}
    \definecolor{cartyellow}{HTML}{E8BB35}
    \definecolor{cartpink}{HTML}{D64B4B}
    \subfloat[The 29-qubit Layer code.\label{fig:layer-seed-geometry}]{%
        \begin{minipage}[b]{.56\linewidth}\centering
        \resizebox{\linewidth}{!}{\input{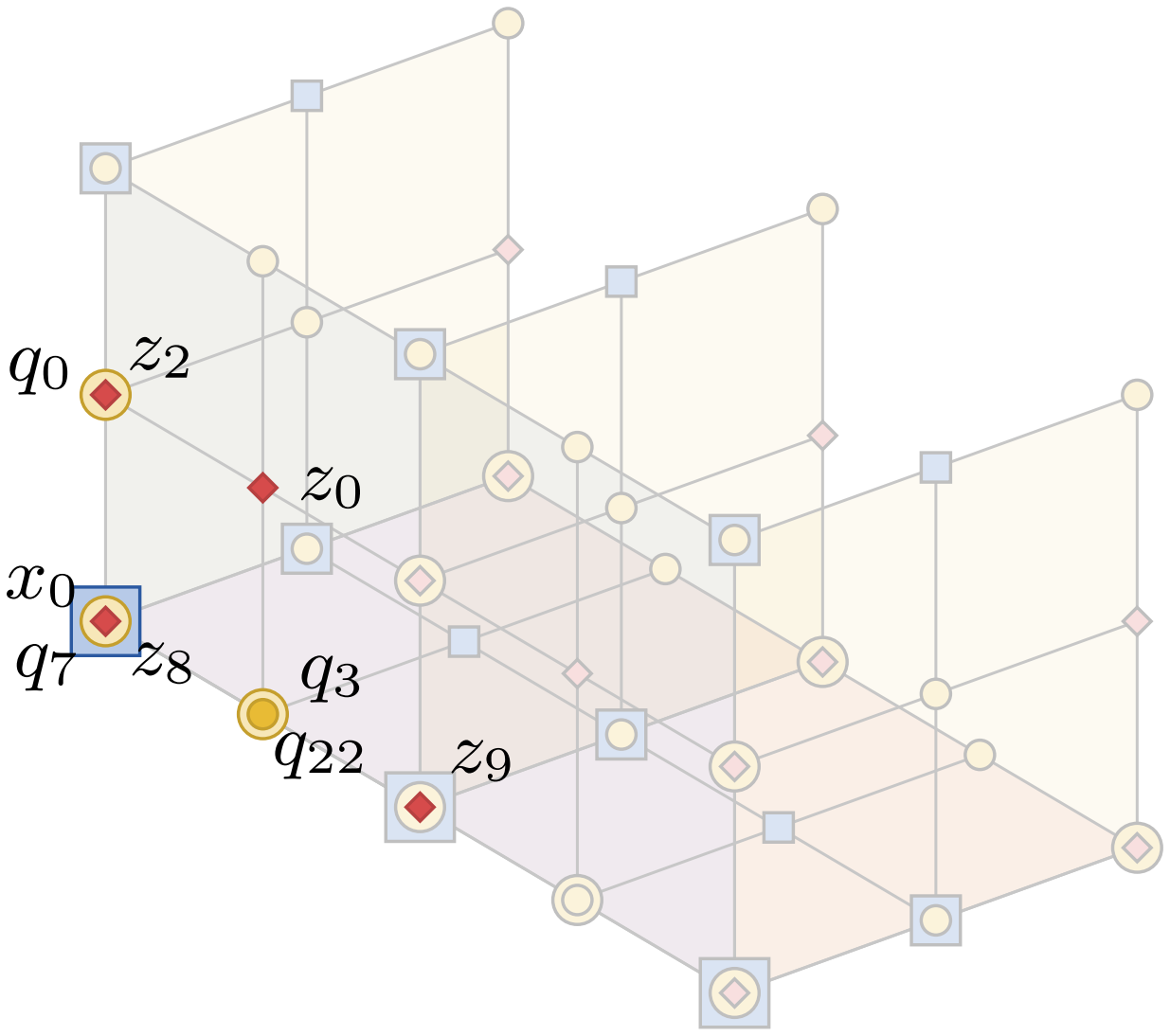}
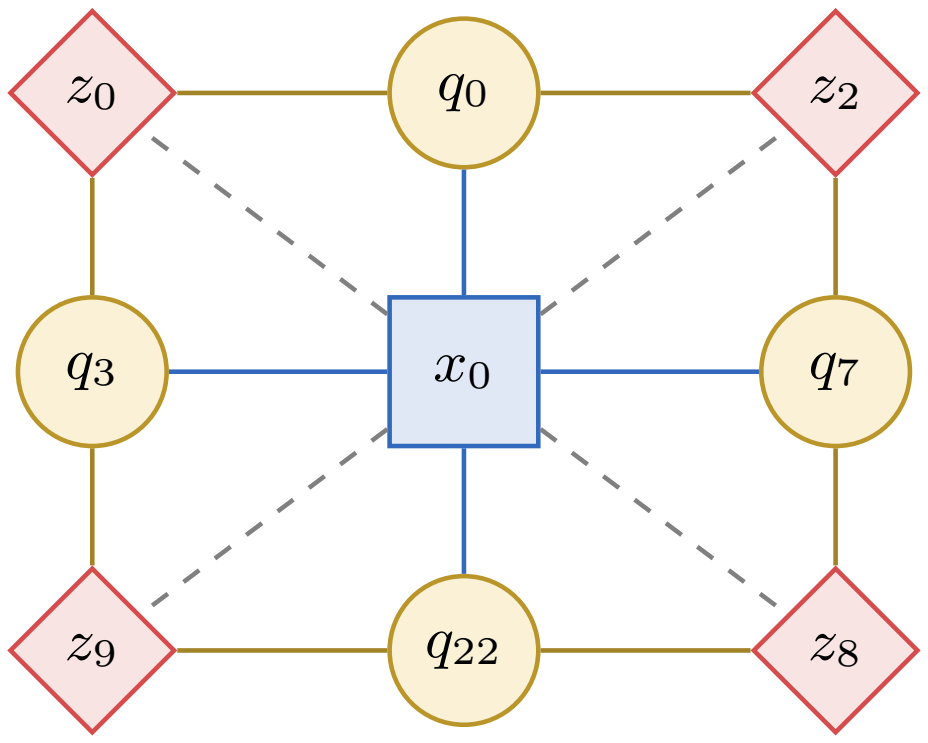}
        \end{minipage}}\hfill
    \subfloat[Incidences above $x_0$.\label{fig:cartesian-incidence}]{%
        \begin{minipage}[b]{.36\linewidth}\centering
        \resizebox{\linewidth}{!}{\begin{tikzpicture}[
  font=\small,line width=.7pt,
  xcheck/.style={rectangle,draw=cartblue,fill=cartblue!15,minimum size=8mm},
  qubit/.style={circle,draw=cartyellow!80!black,fill=cartyellow!20,minimum size=8mm},
  zcheck/.style={diamond,aspect=1,draw=cartpink,fill=cartpink!15,minimum size=7mm}]
\node[xcheck] (x) at (0,0) {$x_0$};
\node[zcheck] (z0) at (-2,1.5) {$z_0$};
\node[zcheck] (z2) at (2,1.5) {$z_2$};
\node[zcheck] (z8) at (2,-1.5) {$z_8$};
\node[zcheck] (z9) at (-2,-1.5) {$z_9$};
\node[qubit] (q0) at (0,1.5) {$q_0$};
\node[qubit] (q7) at (2,0) {$q_7$};
\node[qubit] (q22) at (0,-1.5) {$q_{22}$};
\node[qubit] (q3) at (-2,0) {$q_3$};
\foreach \q in {0,3,7,22} \draw[cartblue] (x)--(q\q);
\foreach \q/\z in {0/0,0/2,3/0,3/9,7/2,7/8,22/8,22/9}
  \draw[cartyellow!70!black] (q\q)--(z\z);
\foreach \z in {0,2,8,9} \draw[gray,dashed] (x)--(z\z);
\end{tikzpicture}}
        \end{minipage}}
    \caption{A sample 3D Layer code built from $XXI$ and $ZZZ$.
    (a) Squares, circles, and diamonds denote $X$-checks, qubits, and $Z$-checks, respectively.
    The fixed check $x_0$ is highlighted in blue, all four $q\succ x_0$ in yellow, and all four $z\succ x_0$ in red; other cells are faded and all incidence edges are neutral gray.
    Shaded sheets indicate the original check layers and the three qubit patches.
    % The original layer coordinates preserve the natural boundary alignment. Concentric markers distinguish coincident cells, including $x_0,q_7,z_8$ at the same vertex.
    (b) The highlighted incidences, with dashed lines indicating the transitive relations $x_0\prec z$.
    }
    \label{fig:layer-seed}
\end{figure}

\begin{definition}[Hull]
    \label{def:hull}
    Let $a:\cZ \to \Z^D$ be a labeling of the $z$-checks and $a_h(c) = \{a_h(z):z\succeq c\}$ for cells $c=x,q,z$, and 
    \begin{equation}
        a(c) = \prod_{h} a_h(c)
    \end{equation}
    Similar to \cite{yuan2026optimal}, let the \textbf{(coarse) coordinate hull} $\hull_{\rm c} a_h(c)$ denote the graph (co)complex with vertices in $a_h(c)$ and edges corresponding to consecutive vertices in $a_h(c)$.
    Let the \textbf{(coarse) hull} be the length $D$ cell (co)complex defined by the (tensor) product of all coordinate hulls, i.e.,
    \begin{equation}
        \hull_{\rm c} a(c) = \bigotimes_{h} \hull a_h(c)
    \end{equation}
    Note that every $i$ cell is of the form
    \begin{equation} 
        \prod_{h\in F} u_h v_h \times \prod_{h\notin F} p_h, \quad |F|=i
    \end{equation}
    where we refer to $F$ as the \textbf{free} indices, so that \textbf{free coordinates} are edges $u_h v_h \in \hull_{\rm c}a_h(c)$ and \textbf{pinned coordinates} are $p_h\in a_h(c)$.
    Write $\lambda_{\rm c}(a(c))$ as the $1$-skeleton of the coarse hull, i.e., only include $i\le 1$ cells in $\hull_{\rm c} a(c)$; similarly, write $\Lambda_{\rm c}(a(c))$ for the 2-skeleton.
    One can also define the \textbf{continuous coordinate hull} the \textbf{continuous hull} as
    \begin{equation}
        \hull_{\R} a(c) = \prod_{h} \hull_{\R} a_h(c), \quad \hull_{\R} a_h(c) = [\min a_h(c),\max a_h(c)]_{\R}
    \end{equation}
\end{definition}

\begin{remark}[Layer Codes]
    In comparison, the $D$-dimensional Layer codes applies a similar hull method.
    However, the \textit{labeling} was applied to qubits $\cQ$, i.e., a bijective map $\alpha:\cQ\to [L]^{D-2}$ was provided instead of $a:\cZ \to \Z^D$.
\end{remark}

\begin{remark}[Nesting]
    \label{rem:nesting}
    If $x\prec q\prec z$, then $a(z) \subseteq a(q) \subseteq a(x)$ are nested.
    In particular, their continuous coordinate hulls and skeleta are nested.
\end{remark}

\begin{remark}[Homology]
    $\Lambda_{\rm c} (a(c))$ is connected with only trivial cycles, i.e., $H_1(\Lambda_{\rm c} (a(c))) =0$ for all cells $c\in \cC$.
    This follows from the fact that the coarse hull is contractible, and restricting to the 2-skeleton does not change the 1-homology.
\end{remark}

\begin{definition}[Anchor]
    An \textbf{anchor} is a map $a:\cZ\to \Z^D$ such that $\diam a_h(u)\le R$ for all indices $h\in [D]$ and cells $u\in \cC$ and that $a$ is at most $M$-to-1, i.e., $|\{a=v\}|\le M$ for any $v\in \Z^D$.
    We refer to $R$ as the \textbf{interaction range} and $M$ as the \textbf{density}.
\end{definition}

\begin{example}[Layer Codes, Fig. \ref{fig:layer-seed}]
    Suppose the $D$-dimensional Layer codes were used as the seed code $C\super{0}$.
    Then we take the natural convention that check layers vertices are placed on a unit grid $\Z^D$, while qubit layer (surface code) qubits are placed on the vertices and faces of a unit grid.
    Then the anchor $a:\cZ\super{0} \to \Z^D$ of $C\super{0}$ be the \textit{floor} of the center of vertices, edges, and faces.
    In particular, it has interaction range $R=1$ and density $\le D^2$.
\end{example}

\begin{definition}[Conflict Graph]
    \label{def:conflict-graph}
    Let $a:\cZ \to \Z^D$ be given and $h\in [D]$ be an index.
    Define the \textbf{conflict set} as
    \begin{equation}
        \cC_{a,h}(v) = \{z:v_h=a_h(z),\exists c \prec z,v\in a(c)\} 
    \end{equation}
    The $h$-index \textbf{conflict graph} $\cG_{a,h}$ has vertex set $\cZ$. Distinct checks $z,z'$ are adjacent if and only if $z,z'\in\cC_{a,h}(v)$ for some $v\in\Z^D$.
\end{definition}

\begin{lemma}[Coloring]
    \label{lem:conflict-coloring}
    The $h$ index conflict graph $\cG_{a,h}$ relative to an achor $a$ can be vertex colored using at most $K_h\le M(2R+1)^{D-1}$ colors.
\end{lemma}
\begin{proof}
    Choose distinct labels $j(z)\in\{1,\ldots,M\}$ within each anchor site. Since the coordinates are integral, take $R$ integral and put $m=2R+1$. For direction $h$, use the color
    \begin{equation}
        \eta_h(z)=\bigl(j(z),(a_i(z)\bmod m)_{i\ne h}\bigr).
    \end{equation}
    This uses at most $Mm^{D-1}$ colors. Suppose $a_h(z)=a_h(z')$ and $\|a(z)-a(z')\|_\infty\le 2R$. Equal colors force each transverse coordinate difference to be a multiple of $m$ of magnitude less than $m$, hence zero. The anchors then coincide, and equality of the site labels gives $z=z'$. In particular this separates adjacent checks: a witness $v$ in Definition~\ref{def:conflict-graph} has $v_h=a_h(z)=a_h(z')$ and is within distance $R$ of each anchor.
\end{proof}

\begin{definition}[Atlas]
    \label{def:atlas}
    Enumerate the $K_h$ colors used in Lemma~\ref{lem:conflict-coloring} by $[0,K_h)$ and write $\eta_h(z)$ for the integer assigned to the color of $z$.
    Define the \textbf{atlas} $A:\cZ \to \Z^D$ relative to anchor $a$ by
    \begin{equation}
        A_h(z) = K_h a_h (z) + \eta_h (z)
    \end{equation}
\end{definition}

\begin{definition}[Thickened Atlas]
    \label{def:thickened-atlas}
    Let $s\in\Z_{\ge 1}$ be a \textbf{thickening} parameter and $A$ denote the atlas in Definition \ref{def:atlas}.
    The \textbf{thickened atlas} is $\bar{A}(z)$ with components
    \begin{equation}
        \bar{A}_h(z)  = s A_h(z) + [0,s)
    \end{equation}
    where the definition is nontrivial if $s\ge 2$.
    Note that if $A_h(z)\ne A_h(z')$, then $\bar{A}_h(z),\bar{A}_h(z')$ are disjoint.
    The coordinate sets $\bar A_h(c)$, their product $\bar A(c)$, and their hulls are defined similarly to Definition~\ref{def:hull}. In the thickened conflict set $\cC_{\bar A,h}(v)$, the coordinate condition is $v_h\in\bar A_h(z)$.
\end{definition}

\begin{figure}[tb]
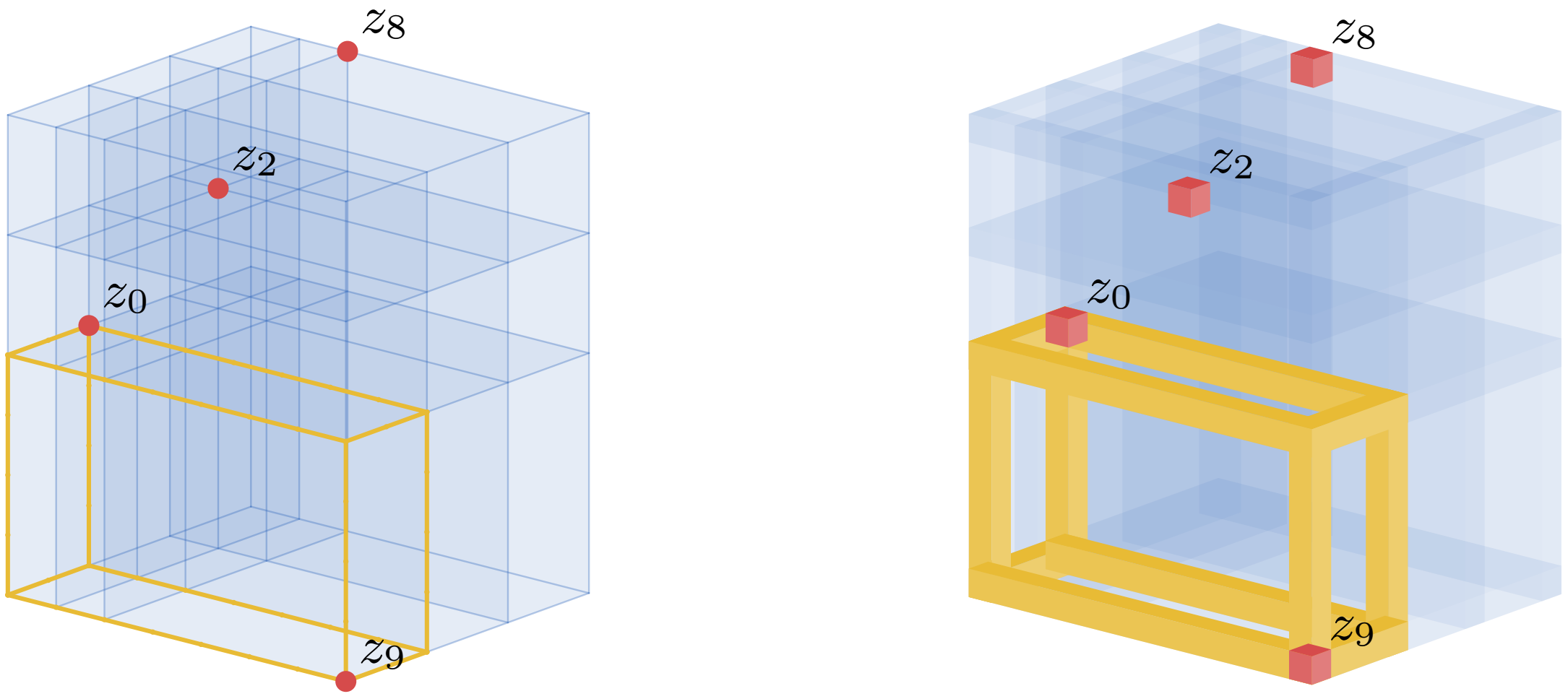

    \centering
    \definecolor{cartblue}{HTML}{3269BD}
    \definecolor{cartyellow}{HTML}{E8BB35}
    \definecolor{cartpink}{HTML}{D64B4B}
    \subfloat[$s=1$, selected qubit $q_3$.\label{fig:cartesian-s1}]{%
        \begin{minipage}[b]{.48\linewidth}\centering
        \resizebox{\linewidth}{!}{\input{cartesian-s1.tex}}
        \end{minipage}}\hfill
    \subfloat[$s=2$, selected qubit $q_3$.\label{fig:cartesian-s2}]{%
        \begin{minipage}[b]{.48\linewidth}\centering
        \resizebox{\linewidth}{!}{\input{cartesian-s2.tex}}
        \end{minipage}}
    \caption{Cartesian Nesting, using the check $x_0$ and qubit $q_3$ highlighted in Figure~\ref{fig:layer-seed}.
    (a) Blue coordinate plates show $Y(x_0)$, yellow edges show the subdivided one-skeleton $Y(q_3)$, and red points mark terminals.
    (b) Thickened carriers are shown by shaded blue plates for $x_0$, yellow rods for $q_3$, and red terminal boxes.}
    \label{fig:cartesian-carriers}
\end{figure}

\begin{definition}[Cartesian Nesting, Fig. \ref{fig:cartesian-carriers}]
    \label{def:nested-complex}
    Let $Y(x)$ be the unit grid subdivision of the $2$-skeleton $\Lambda_{\rm c}(\bar{A}(x))$, and $Y(q)$ be that of the $1$-skeleton $\lambda_{\rm c}(\bar{A}(q))$, and $Y(z)$ be that of the $0$-skeleton $=\bar{A}(z)$.
    Let the $\Gamma=\Gamma(C)$ denote the \textbf{(half-step) nested complex}, with $c$ \textbf{layers} $Y(c)$, as follows
    \begin{equation}
        \Gamma(C)=
        \begin{tikzpicture}[baseline]
        \matrix(a)[matrix of math nodes, nodes in empty cells, nodes={minimum size=5mm},
        row sep=1.2em, column sep=1.2em,
        text height=1.5ex, text depth=0.25ex]
        {
            Y^0(x) & Y^1(x) & Y^2(x) \\
            Y^0(q) & Y^1(q) & \\
            Y^0(z) && \\
        };
        \path[->,font=\scriptsize]
        (a-1-1) edge (a-1-2)
        (a-1-2) edge (a-1-3)    
        (a-2-1) edge (a-2-2)
        (a-1-1) edge (a-2-1)
        (a-1-2) edge (a-2-2)
        (a-2-1) edge (a-3-1);
        \end{tikzpicture}  
    \end{equation}
    where $Y^{\bullet}(c)$ denote the cocomplex with $i$-cells $\cY^i(c)$; by Remark \ref{rem:nesting}, the cells are \textit{nested}, i.e.,
    \begin{equation}
        \cY(z) \subseteq \cY(q) \subseteq \cY(x)
    \end{equation}
    Hence, the gluing is naturally defined by the restriction.
    For example, if vertex $v\in Y(x)\cap Y(q)$ and $q\succ x$, then gluing maps $v\in Y^0(x)$ to the corresponding vertex in $Y^0(q)$; hence, we shall instead write $\res^{q} f$ to denote the \textbf{restriction} of $f\in Y(x)$ to $Y(q)$, and similarly for $\res^{z}$. 
    Also, define the \textbf{terminal vertices} of $c=x,q$ cells as
    \begin{equation}
        \cT(c) = \bigsqcup_{z\succeq c} \cY^0(z),\quad  |\cT(c)|=B_c s^D
    \end{equation}
    where $B_c =|\{z:z\succeq c\}|$.
    We also write $|\cdot|_{\cT(c)}$ to denote the weight restricted to terminal vertices $\cT(c)$.
\end{definition}

For a fine cell $u$ in the copy of $Y(c)$ labeled by $c$, its \textbf{shadow} is $\sh u=c$. For a fine chain $e$, let $\sh e$ be the set of shadows of its support. Write $e^c=e|^c$ for its component in $Y(c)$ and $\delta^c$ for the internal differential there. For example, $e|^{\cX}=\sum_{x\in\cX}e^x$ and $|e|^X=\sum_{x\in\cX}|e^x|$, with the same conventions for $Q$ and $Z$. A map is \textbf{layer-local} if its output on layer $c$ depends only on its input on layers $c'\preceq c$. For maps between the fine and coarse codes, each coarse cell is its own layer. Write $X(\Gamma),Q(\Gamma),Z(\Gamma)$ for the three total-degree spaces in the diagram, each the direct sum of its layer components, and $\cX(\Gamma),\cQ(\Gamma),\cZ(\Gamma)$ for their cell bases.

% \paragraph{Illustration of Cartesian nesting.}
% Figures~\ref{fig:layer-seed} and~\ref{fig:cartesian-carriers} illustrate Definition~\ref{def:nested-complex} using a fixed check $x_0$ of the padded three-dimensional Layer code built from $XXI$ and $ZZZ$.
% The qubits above this check are $q_0,q_3,q_7,q_{22}$, and the checks above it are $z_0,z_2,z_8,z_9$.
% Their atlas coordinates are
% \begin{equation}
%     A(z_0)=(9,5,15),\quad A(z_2)=(11,6,17),\quad
%     A(z_8)=(13,7,19),\quad A(z_9)=(7,12,11).
% \end{equation}
% Each incidence $x_0\prec q\prec z$ gives an inclusion of terminal vertices into the qubit graph and then into the check's two-dimensional complex.
% In the convention of Definition~\ref{def:thickened-atlas}, $s=1$ leaves the atlas points unchanged, while $s=2$ replaces each point by the eight vertices of $2A(z)+\{0,1\}^3$.

\begin{remark}[Iterative Anchor]
    \label{rem:iterative-anchor}
    Since we will be applying this construction iteratively, we take the natural convention that vertices are placed on a unit grid $\Z^D$, so that in the next iteration, the anchor $a:\cZ(\Gamma) \to \Z^D$ will be the \textit{floor} of the center of vertices, edges and faces.
\end{remark}
\begin{remark}[SDR]
    \label{rem:meta-checks}
    Following the level map of \cite{yuan2026one}, the half-step $\Gamma$ should be further extended $\bar{\Gamma}$ to include meta-checks. We postpone the detailed extension to Appendix \ref{sec:meta-checks} to avoid obscuring the simplistic cartesian structure of $\Gamma$. 
    Instead, we only note that by Theorem~\ref{thm:half-step-SDR}, the (extended) half-step $C\mapsto \bar{\Gamma}$ satisfies the SDR property in \cite{yuan2026one} with layer-local $\iota,\pi,\phi$ and $\iota$ is defined by
    \begin{equation}
        \iota c = \bm{1}^c, \quad c=x,q,z
    \end{equation}
    where $\bm{1}^c$ is the constant function in $Y^0(c)$, i.e., collection of all vertices.
\end{remark}
\begin{lemma}[Local Uniqueness]
    \label{lem:local-uniquenss-thickened}
    Let $v\in \Z^D$. Then for any $h$ index, the conflict set
    \begin{equation}
        |\cC_{\bar{A},h}(v)|\le 1
    \end{equation}
    In particular, distinct $z$ checks adjacent to the same cell $\succ c$ must have disjoint thickened coordinates $\bar{A}_h(z)$ for all $h$.
\end{lemma}

\begin{proof}
    For an integer grid point $v$ define $P(v)$ coordinatewise by
    \begin{equation}
        P_i(v_i)=\left\lfloor\frac{v_i}{sK_i}\right\rfloor .
    \end{equation}
    Each $v_i\in\bar A_i(z)$ has the form $sK_i a_i(z)+s\eta_i(z)+r$ with $0\le r<s$, so $P_i(v_i)=a_i(z)$. In particular, $v\in\bar A(c)$ implies $P(v)\in a(c)$ by the product definition. If $z,z'\in\cC_{\bar A,h}(v)$, they therefore lie in the same coarse conflict set at $P(v)$. Their overlapping $h$-blocks also give $\eta_h(z)=\eta_h(z')$, which forces $z=z'$. For terminals above a common cell, distinct coarse $h$-coordinates give disjoint blocks, and equal coarse $h$-coordinates are separated by the coloring since the two anchors are within $R$ of one another.

    The same uniqueness holds at a subdivided edge or face, as needed for Lemma~\ref{lem:density}. Suppose two carriers through $v$, belonging to cells $c,c'$, have their $h$-coordinate pinned by terminals $z\succeq c$ and $z'\succeq c'$. On a free coordinate $i$, monotonicity puts $P_i(v_i)$ between $\min a_i(c)$ and $\max a_i(c)$, and the same interval bound holds on a pinned coordinate. Thus $P(v)$ is within distance $R$ of $a(z)$ and, by the same argument for $c'$, of $a(z')$. The shared pinned coordinate gives $a_h(z)=a_h(z')$ and $\eta_h(z)=\eta_h(z')$. The separation property proved in Lemma~\ref{lem:conflict-coloring} now gives $z=z'$.
\end{proof}

% \begin{remark}[Three-axis Separation,\red{***}]
%     The current construction forces distinct $z$ checks adjacent to the same cell to be \textit{separated} along all axes.
%     This becomes less efficient in higher dimensions $D$, and thus one way to improve this is to only require that they are separated along three axes.
%     However, the improvement is only a constant and thus ignored.
% \end{remark}

\begin{lemma}[Density]
    \label{lem:density}
    Let $v\in \Z^D$ and $b=D/(D-2)$. Then
    \begin{align}
        |\{q \succ x:v\in \cY^0(q)\}| &\le b \ft, \quad  \forall x \\
        |\{c\in \cC:v\in \cY^0(c)\}| &\le b\max_z |\{\preceq z\}|.
    \end{align}
    In particular, $\Gamma$ is embedded in a $D$-dimensional Cartesian grid with bounded density, and the next iteration anchor in Remark \ref{rem:iterative-anchor} has diameter $R=1$ and density $M = b \fw \fd D^2$.
\end{lemma}

\begin{proof}
    For each layer $c$ with $v\in\cY^0(c)$, consider the coarse cell whose relative interior contains $v$. It has dimension at most two, so at least $D-2$ coordinates are pinned. In each pinned direction $h$, there is a terminal $z\succeq c$ with $v_h\in\bar A_h(z)$. By the subdivided-cell argument in the proof of Lemma~\ref{lem:local-uniquenss-thickened}, all layers pinned at $v$ in direction $h$ have the same such terminal $z$.
    Count the pairs $(q,h)$ for $q\succ x$ with $v\in\cY^0(q)$ and $h$ pinned. Each $q$ contributes at least $D-2$ pairs, while each $h$ contributes at most $|x\wedge z|\le\ft$ pairs. Dividing by $D-2$ gives the first bound. Counting $(c,h)$ over all layers through $v$ gives the second bound, since each $h$ contributes at most $\max_z|\{\preceq z\}|$ pairs.
    Due to the nested structure of $\Gamma$, it's then clear that $\Gamma$ is embedded with bounded density $O(\weight_Z \fd_X)$.
    By Remark \ref{rem:iterative-anchor}, we need to consider all possible edges and faces adjacent to a vertex, and thus $M\le b\fw \fd D^2$.
\end{proof}

\begin{lemma}[QLDPC]
    \label{lem:sparsity}
    Let the prime notation denote weights, degrees and overlaps of $\Gamma$.
    Then $\ft' \le \ft$ and
    \begin{equation}\label{eq:recurrences}
        \begin{aligned}
        \fw_X'&\le 2D + b \ft,&
        \fd_X'&\le \max(\fd_X, 2)\\
        \fw_Z'&\le\max (4,\fd_X+2,\fw_Z),&
        \fd_Z'&\le 2D + \max(1 ,b\ft-2)
        \end{aligned}
    \end{equation}
    where $b=D/(D-2)$.
\end{lemma}
\begin{proof}
    Straightforward to check and thus omitted.
\end{proof}

\subsection{Cleaning}

Most required lemmas are postponed to the Appendix \ref{sec:clean}, which elaborates on the topological/geometric aspect of the proof.
Here, we focus on the algebraic aspect to simplify discussion.

\begin{theorem}[Cleaning]
    \label{thm:cleaning}
    Let $\Gamma=\Gamma(C)$ be as in Definition \ref{def:nested-complex} with thickening parameter $s\ge 2$. 
    There exists a layer-local map $f:\im \delta \cap Z(\Gamma) \to Q(\Gamma)$ defined on valid syndromes of $\Gamma$ such that $f(0)=0$, 
    \begin{equation}
        \sigma +\delta f(\sigma) \in \im \iota.
    \end{equation}
    Adopting the notation of the Level Map section of Ref.~\cite{yuan2026one}, define the syndrome and physical descents by
    \begin{equation}
        \desc\sigma=\pi(\sigma+\delta f(\sigma)),\qquad
        \desc e=\pi(e+f(\delta e)),\quad e\in Q(\Gamma).
    \end{equation}
    The syndrome descent satisfies
    \begin{equation}
        |\desc \sigma | \le \kappa |\sigma|, \quad \kappa = \frac{\ft}{s^{D-2}}
    \end{equation}
    Moreover, $f$ satisfies passthrough: $f(\sigma+\iota\tau)=f(\sigma)$ for $\tau\in Z(C)$ whenever both arguments are valid syndromes. It also satisfies the fill bound
    \begin{equation}
        |\sh \{ \succeq f(\sigma)\}\backslash \sh \sigma|\le c_f |\sigma|,\quad c_f= \fw (1+\fd)
    \end{equation}
\end{theorem}
\begin{remark}[Thickness Choice]
    By Lemma \ref{lem:sparsity}, if a $D$-dimensional Layer Code is used as the seed code for $D\ge 3$, then $\ft =2$ and thus $s=3$ implies that $\kappa<1$ for all $D\ge 3$-dimensional level maps.
    We remark that it is possible to optimize $\kappa$ so that $s=2$ implies $\kappa<1$.
\end{remark}

\begin{proof}
    Since $\sigma\in \im \delta$, we see that $\sigma = \delta e$ for some $e\in Q(\Gamma)$ and thus
    \begin{align}
        \sigma^x &= \delta^x e^x \\
        \sigma^q &= \delta^q e^q + \sum_{x\prec q} \res^q e^x \\
        \sigma^z &= \sum_{q\prec z} \res^z e^q
    \end{align}
    where the superscript denotes the restriction to the correspond layer. Let $f^x$ be as in Lemma \ref{lem:X-cleaning}, and with slight abuse of notation, write $f(\sigma)|^{\cX}$ as the sum $f^x(\sigma^x)$ over all $x\in \cX$ so that
    \begin{align}
        \everymath{\displaystyle}
        (\sigma + \delta\bigl(f(\sigma)|^{\cX}\bigr))|^c = 
        \begin{cases}
            0 & c=x\\
            \delta^q e^q + \sum_{x\prec q} \res^q (e^x + f^x) & c=q\\
            \sum_{q\prec z} \res^z e^q & c=z
        \end{cases}
    \end{align}
    Note that $e^x +f^x =\delta^x s^x$ for some $s^x \in Y^0(x)$ since $H^1(Y(x))=0$. 
    Since $\res^q$ is a chain map, we see that $(\sigma+\delta\bigl(f(\sigma)|^{\cX}\bigr))|^q \in \im \delta^q$.
    By Lemma \ref{lem:Q-cleaning}, let $f^q(\sigma)$ be the minimum terminal weight $h^q \in Y(q)$ such that $(\sigma+\delta\bigl(f(\sigma)|^{\cX}\bigr))|^q = \delta^q h^q$.
    Since $H^0(Y(q))\cong \F_2$ with unique nonzero element $\cY^0(q)$, we see that
    \begin{align}
        \sigma^q + \sum_{x\prec q} \res^q f^x &= \delta^q f^q \\
        e^q + f^q + \sum_{x\prec q} \res^q s^x &= a_q \bm{1}_{\cY^0(q)},  \quad a_q \in \F_2
    \end{align}
    Let $f(\sigma)|^{\cQ}$ be the sum of $f^q(\sigma)$ over all $q\in \cQ$, and $f(\sigma) = f(\sigma)|^{\cX} + f(\sigma)|^{\cQ}$. 
    By definition, we see that $f(\sigma)$ is layer-local with
    \begin{align}
        \sigma + \delta f(\sigma) &= \sum_{z} (\sigma^z +\sum_{q\prec z} \res^z f^q) \\
        &=\sum_{z} \left(\sum_{q\prec z} a_q\right) \bm{1}^z \\
        &= \iota (\delta a)
    \end{align}
    where the last equality follows by viewing $a\in Q$. Hence, we see that $\sigma +\delta f(\sigma) \in \im \iota$.
    Let $\Psi^q$ denote the $Q$-transport of Definition~\ref{def:Q-transport}. By Remark \ref{rem:Q-motivation}, \ref{rem:sub-additive} and Lemma \ref{lem:Q-cleaning}, \ref{lem:X-cleaning}, we have
    \begin{align}
        |\desc \sigma| &\le \frac{1}{s^D} \left(|\sigma|^Z +\sum_{q} \sum_{z\succ q} |\res^z f^q|\right) \\
        &\le \frac{1}{s^D} |\sigma|^Z +\sum_{q} \Psi^q(\delta^q f^q) \\
        &\le \frac{1}{s^D} |\sigma|^Z +\sum_{q} \Psi^q(\sigma^q) +\sum_{q} \sum_{x\prec q} \Psi^q(\res^q f^x) \\
        &\le \frac{1}{s^D} |\sigma|^Z + \frac{1}{s^{D-1}} |\sigma|^Q + \frac{\ft}{s^{D-2}} |\sigma|^X \\
        &\le \frac{\ft}{s^{D-2}} |\sigma|
    \end{align}
    where we used $s\ge 2$. Note that $f(\sigma+\iota\tau)=f(\sigma)$ for the stated shifts, since $\iota\tau$ is supported on $z$-layers and $f$ only depends on $\sigma$ via its value of $x,q$ layers.
    Also note that by layer-locality, we have
    \begin{equation}
        \sh \{\succeq f(\sigma)\} \subseteq \{\succeq \sh f(\sigma)\} \subseteq \{\succeq \sh \sigma\}        
    \end{equation}
    Hence, we see that
    \begin{equation}
        |\sh \{\succeq f(\sigma)\}|\le (1+\fw + \fw \fd) |\sh \sigma|
    \end{equation}
    The fill bound then follows.
\end{proof}

\begin{theorem}[Physical Contraction]
    \label{thm:physical-contraction}
    Let $f$ be as in Theorem \ref{thm:cleaning}. Then the \textbf{physical contraction} $\kappa_{\rm phys}$ satisfies
    \begin{equation}
        \|\desc e\|_{\rm stab} \le \kappa_{\rm phys} |e|, \quad \kappa_{\rm phys} = \frac{4\ft^2 \fw^2 \fd}{s^{D-1}}
    \end{equation}
    where $\|\cdots\|_{\rm stab}$ is the reduced weight modulo stabilizers $\im \delta$.
    The bound also holds with $\|e\|_{\rm stab}$ instead of $|e|$.
    In particular, the $X$-sector code distance satisfies 
    \begin{equation}
        d_X(\Gamma) \ge \kappa_{\rm phys}^{-1} d_X(C)
    \end{equation}
\end{theorem}

\begin{remark}[$Z$-sector distance]
    We continue to track $X$-sector distance for the dual step $\Gamma_*(C)=\Gamma(C^\top)^\top$ in the next subsection. Since transposition exchanges $X$ and $Z$, Theorem~\ref{thm:dual-cleaning} applied to $C^\top$ gives $d_Z(\Gamma(C))\ge d_Z(C)$ for the present half-step. Conversely, the $X$-distance amplification above applied to $C^\top$ gives the corresponding $Z$-distance amplification in the dual step. Thus each sector gains its amplification in one of the two half-steps of Theorem~\ref{thm:full-step}.
\end{remark}

\begin{proof}
    Note that by definition, we have
    \begin{equation}
        \desc e = \pi (e +f(\delta e)) = 
        \pi
        \begin{bmatrix}
            e^x +f^x \\
            e^q +f^q \\
            \cdots
        \end{bmatrix}
    \end{equation}
    where we are not worried about the $z$-layer since by layer-locality, the projection $\pi$ on qubit $q$ only depends on $x\prec q$ layers and the $q$ layer itself, and we are implicitly assuming a summation over all $x\in \cX$ and $q\in \cQ$.
    Note that $f^x$ is chosen so that $e^x + f^x \in \ker \delta^x = \im \delta^x$.
    Choose any $h^x$ such that $e^x +f^x = \delta^x h^x$ and $h$ be the (direct) sum over all $h^x$.
    Note that by definition, $f^q$ is chosen so that 
    \begin{equation}
        f^q + e^q + \sum_{x\prec q} \res^q h^x \in \ker \delta^q
    \end{equation}
    Hence, there exists constants $a_q\in \F_2$ such that 
    \begin{equation}
        f^q + e^q + \sum_{x\prec q} \res^q h^x = a_q \bm{1}^{q}
    \end{equation}
    For fixed $x$ and $q\succ x$, let $j(q)$ index the terminal component containing the checks $z\succ q$. Choose $c_{x,j(q)}$ as in Corollary \ref{cor:X-lower-bound} relative to $h^x$, and by Remark \ref{rem:stabilizer}, let 
    \begin{equation}
        r_x = \sum_{q \succ x} c_{x,j(q)} q
    \end{equation}
    Then $r_x$ is a stabilizer of the input code. Let $r$ be the summation of $r_x$ over all $x$ checks. 
    Note that by layer-locality, the inclusion $\iota r$ is zero on any $x$-layer, while
    \begin{equation}
        (\iota r)|^{q} = \sum_{x\prec q} c_{x,j(q)} \bm{1}^q
    \end{equation}
    Then we see that
    \begin{align}
        \desc e + \delta \pi h + r &= \pi (e +f + \delta h + \iota r) \\
        &= \pi 
        \begin{bmatrix}
            0 \\
            e^q + f^q + \sum_{x\prec q} \res^q(h^x+ c_{x,j(q)}) \\
            \cdots
        \end{bmatrix} \\
        \|\desc e\|_{\rm stab} &\le  \sum_{q} 1\left\{ e^q + f^q + \sum_{x\prec q} \res^q(h^x+ c_{x,j(q)}) \ne 0\right\}
    \end{align}
    Note that there exists $b_q\in F_2$ such that
    \begin{equation}
        e^q + f^q + \sum_{x\prec q} \res^q(h^x+ c_{x,j(q)}) = b_q \bm{1}_{\cY^0(q)}
    \end{equation}
    By Lemma \ref{lem:Q-cleaning}, the choice $f^q$ is chosen to minimize its terminal weight, i.e.,
    \begin{equation}
        |f^q|_{\cT(q)} \le \frac{|\cT(q)|}{2}
    \end{equation}
    Hence, if $b_q \ne 0$, then
    \begin{equation}
        |e^q + \sum_{x\prec q} (h^x+ c_{x,j(q)})|_{\cT(q)} \ge \frac{|\cT(q)|}{2}
    \end{equation}
    Let $\Psi^x$ denote the $X$-transport of Definition~\ref{def:X-transport}. By Lemma \ref{lem:reduced-transport} and Corollary \ref{cor:X-lower-bound}, we have
    \begin{align}
        \|\desc e\|_{\rm stab} &\le \frac{2}{s^D}\sum_{q} \frac{1}{B_q} \left(|e^q|_{\cT(q)} + \sum_{x\prec q}  |h^x + c_{x,j(q)}|_{\cT(q)}\right) \\
        &\le \frac{2}{s^D} |e|^Q +  \ft \fw^2 \fd \sum_{x} \Psi^x(\delta^x h^x) \\
        &\le \frac{2}{s^D} |e|^Q + \ft \fw^2 \fd \frac{4\ft}{s^{D-1}} |e|^X \\
        &\le \kappa_{\rm phys} |e|, \quad \kappa_{\rm phys} = \frac{4\ft^2 \fw^2 \fd}{s^{D-1}}
    \end{align}
    Let $\ell$ be a nontrivial $X$ logical of $\Gamma$.
    Then it's clear that $\desc \ell = \pi \ell$ is a nontrivial logical of $C$. Hence, $\|\desc \ell\|_{\rm stab} \ge d_X(C)$ and thus the statement follows.
\end{proof}

% \subsubsection{$Q\to Z$ Cleaning}

% \begin{remark}[Uniform Sparsity]
%     If $\Theta = \Gamma_*\circ \Gamma$ and $C\super{i} = \Theta^{i} (C)$. Then for $i\ge 1$, the weights, degrees and overlap are bounded by
%     \begin{equation}
%         \fw\super{i}_\alpha \le 2D +\max(3,c \ft\super{0}), \quad \fd\super{i}_\alpha \le 2(D-1)+\max (3,c \ft\super{0}), \quad \ft\super{i}\le \ft\super{0}
%     \end{equation}
%     If $D$-dimensional Layer codes were used as the seed code, then $\ft\super{0}=2$ and thus $c\ft\super{0}\le3$.
% \end{remark}

\subsection{Full Step}

The extension $\bar\Gamma$ of the half-step in Definition~\ref{def:nested-complex}, described in Remark~\ref{rem:meta-checks}, provides meta-checks in the $Z$ sector, and thus to provide meta-checks for the $X$-sector, we consider the dual step $\bar{\Gamma}_*(C) := \bar{\Gamma}(C^{\top})^{\top}$.
By Remark \ref{rem:meta-checks} (or Theorem \ref{thm:half-step-SDR}) and Lemma \ref{lem:sparsity}, we see that $C \to \bar{\Gamma}$ forms a QLDPC preserving bound level map.
By taking transpose (as in Remark \ref{rem:transpose}), it's clear that $C\to \bar{\Gamma}_*$ also forms a QLDPC preserving bounded level map.
Recall that $Y^{\bullet}(c)$ is the cocomplex of the layer complex $Y_{\bullet}(c)$. For the layers constructed on $C^\top$, transposition gives the following dual step:
\begin{equation}
    \Gamma_*(C)= X(\Gamma_*) \to Q(\Gamma_*) \to Z(\Gamma_*) =
    \begin{tikzpicture}[baseline]
    \matrix(a)[matrix of math nodes, nodes in empty cells, nodes={minimum size=5mm},
    row sep=1.2em, column sep=1.2em,
    text height=1.5ex, text depth=0.25ex]
    {
        && Y_0(x) \\
        & Y_1(q) & Y_0(q) \\
        Y_2(z) & Y_1(z) & Y_0(z) \\
    };
    \path[->,font=\scriptsize]
    (a-3-1) edge (a-3-2)
    (a-3-2) edge (a-3-3)    
    (a-2-2) edge (a-2-3)
    (a-1-3) edge (a-2-3)
    (a-2-2) edge (a-3-2)
    (a-2-3) edge (a-3-3);
    \end{tikzpicture}  
\end{equation}
Hence, it remains to define the cleaning map for $C\to \bar{\Gamma}_*$.
As shown explicitly in \cite{yuan2026one} (and implicitly in \cite{balasubramanian2026passive}), this cleaning map can simply be the corresponding (dual) homotopy $\phi_*$ in the SDR $C\to \bar{\Gamma}_*(C)$.

\begin{theorem}[Dual Cleaning]
    \label{thm:dual-cleaning}
    If $(\iota,\pi,\phi)$ is the SDR tuple of the half-step on $C^\top$, then $(\iota_*,\pi_*,\phi_*)=(\pi^\top,\iota^\top,\phi^\top)$ is the SDR tuple of the dual map $C\to\bar\Gamma_*(C)$ (Remark~\ref{rem:transpose}).
    Choose $\phi_*:Z(\Gamma_*) \to Q(\Gamma_*)$ as the dual cleaning. Then it has syndrome contraction $\kappa=1$, physical contraction $=1$, and fill bound $c_f=0$, i.e., if $\sigma$ is a valid syndrome then
    \begin{align}
        |\desc \sigma| &\le |\sigma| \\
        \|\desc e\|_{\rm stab} & \le \|e\|_{\rm stab} \\
        |\sh\{\succeq \phi_* \sigma\}\backslash \sh \sigma| &=0
    \end{align}
\end{theorem}
\begin{proof}
    Since $\pi_*\phi_* =0$ and $\pi_*$ commutes with $\delta$, we see that
    \begin{align}
        \desc \sigma &= \pi_*(\sigma +\delta \phi_* \sigma) \\
        &= \pi_* \sigma, \quad \pi_*\phi_* =0 \\
        |\desc \sigma| &\le |\sigma|
    \end{align}
    where we utilized the fact that $\pi_*$ is the tranpose of the inclusion, which satisfies property in Remark \ref{rem:meta-checks}, so that $\pi_*$ simply computes the parity.
    Similarly, the projection $\pi_*$ for qubits is such that $(\pi_* e)_q$ computes the parity of $e^q$, i.e.,
    \begin{equation}
        \bra \pi_* e,q\ket = \bra e, \iota q\ket = \bra e,\bm{1}^q\ket
    \end{equation} 
    and thus $|\pi_* e|\le |e|^Q \le |e|$. Hence, $|\desc e| \le |e|$.
    Since $\desc (e+\delta h) = \desc e + \delta \pi_* h$, we see that the physical contraction follows.
    The fill bound is similarly obtained by noting that $\phi_*$ maps a vertex $v$ in the $z$ layer to a \textit{string} in the $z$ layer connecting the vertex $v$ to a \textit{root} vertex in the same $z$-layers.
\end{proof}

The full level map is then obtained via the composition $\bar{\Theta} = \bar{\Gamma}_*\circ \bar{\Gamma}$.
\begin{theorem}[Full Step]
    \label{thm:full-step}
    Let $\bar{\Theta} = \bar{\Gamma}_*\circ \bar{\Gamma}$ where $\bar\Gamma$ is the meta-check extension of Definition~\ref{def:nested-complex} described in Remark~\ref{rem:meta-checks}.
    Let $C\super{0}$ denote a locally trivial QLDPC (seed) code embedded in $D\ge 3$ dimensions with anchor radius $R\super{0}$ and density $M\super{0}$.
    Let $\bar{\bm{C}}$ denote the hierachy obtained from $C\super{0}$ and $\bar{\Theta}$. 
    Then $\bar{\bm{C}}$ has weights, degrees, and overlap bounded uniformly
    \begin{equation}
        \fw \le \max\{\fw\super{0}, 2D + b\ft\super{0}\}, \quad \fd \le \max\{\fd\super{0},4D + \ft\super{0}\}, \quad \ft \le \ft\super{0}
    \end{equation}
    where $\fw\super{0},\fd\super{0},\ft\super{0}$ are those of the seed code and $b=D/(D-2)$.
    The tower $\bm{C}$ also bounded in layer size with 
    \begin{equation}
        \Delta_{\rm sh} = O(s^{2D})
    \end{equation}
    By Theorem \ref{thm:cleaning} and \ref{thm:dual-cleaning}, it is also equipped with a cleaning map $f$ with syndrome contraction $\kappa$, physical contraction $\kappa_{\rm phys}$ and fill bound
    \begin{align}
        \kappa &= \frac{\ft}{s^{D-2}} \\
        \kappa_{\rm phys} &= 4\ft^2 \fw^2\fd \frac{1}{s^{D-1}} \\
        c_f &= \fw (1+\fd)
    \end{align}
    Moreover, any $C\super{i},i\ge 1$ is embedded in $D\ge 3$ dimensions with anchor interaction $R =1$ and density $M\le b\fw \fd D^2$.
\end{theorem}

\begin{proof}
    The weight and overlap bounds follow by applying Lemma \ref{lem:sparsity} to each full step, switching $X\lr Z$ for $\Gamma_*$. For the total degree, an edge in an $x$-layer belongs to at most $\ft$ incident qubit graphs: any coordinate transverse to the edge identifies a unique terminal $z$ by local uniqueness, and each contributing $q$ lies in $x\wedge z$. Thus, after the primal half-step, a physical qubit has $Z$-degree at most $2D+1$ if it is a qubit-layer vertex, and at most $2(D-1)+\ft$ if it is a check-layer edge. In the dual half-step, a qubit-layer vertex inherits this $Z$-degree as gluing incidences and acquires at most $2D$ internal edge checks and one terminal check. Its total degree is therefore at most $4D+2$ or $4D+\ft-1$, respectively. The other output qubits are check-layer edges, of total degree at most $2D+\ft$. Since the overlap never increases, the stated total-degree bound holds at every full-step level, including the seed.
    The layer size $\Delta_{\rm sh}$ follows from the thickened atlas in Definition~\ref{def:thickened-atlas}.
    The level map and cleaning properties then follow from composition of the dual and its half step \cite{yuan2026one}.
    The embedding properties then follow from Lemma \ref{lem:density}.
\end{proof}

% \input{intro}
% % \input{overview}
% \input{prelim}
% \input{SS-to-SC}
% \input{level}
% \input{RG}
% \input{run-failure}
% \input{enhance}
% \input{repair}

\clearpage
\appendix
\section{SDR}
\label{sec:meta-checks}

Consider the half-step $\Gamma=\Gamma(C)$ in Definition \ref{def:nested-complex}.
Similar to Theorem 64 of \cite{yuan2026optimal}, we will construct an SDR $H^{\bullet}(Y(c)) \to Y^{\bullet}(c)$ for each layer, so that the meta-checks of each layer are naturally induced via rearranging the diagrams (as in Remark 65 of \cite{yuan2026optimal}).
The full SDR $C \to \bar{\Gamma}(C)$ then follow from the homological perturbation lemma, as shown in Appendix B.3 of \cite{yuan2026optimal}.

\subsection{Layers}

\begin{lemma}[Coarse SDR]
    \label{lem:coarse-SDR}
    Let $\Lambda_{\rm c}$ be the 2-skeleton of a coarse hull. Then the following forms an SDR
    \begin{equation}
        H_{\bullet}(\Lambda_{\rm c})\to \Lambda_{\rm c}
    \end{equation}
    More specifically, for any root vertex $r\in Y_0(x)$ and permutation $\tau$ of coodinates $[D]$, we can choose a SDR tuple $(\iota,\pi,\phi)$ such that
    \begin{itemize}
        \item $\iota$ at degree 0 maps $H_0(Y(x))\cong \F_2$ to a root vertex $r\in Y_0(x)$.
        \item $\pi$ at degree 0 computes the parity
        \item $\phi u =P_{\tau}(r,u)$ is the Cartesian path from $r\to u$ in $Y(x)$ which traverse the coordinates in order relative to $\tau$
        \item $\phi e = R_{\tau}(r, e)$ is the collection of faces in $Y(x)$ defined as follows. If $e=uv$ is an edge in $Y(x)$, say parallel to the $j$ axis so that it has fixed coordinates $w_h$ for all $h\ne j$ and thus can be concisely denoted as
        \begin{equation}
            e= \prod_{h\ne j} w_h \times u_jv_j
        \end{equation}
        where $u_jv_j$ is the segment in $\Z$ with ends $u_j,v_j$.
        For every $k>_{\tau} j$ relative to the order of $\tau$, add the following rectangular planes to the collection
        \begin{equation}
            \prod_{h<_{\tau} k} w_h \times u_jv_j\times  r_k w_k\times \prod_{h>_{\tau} k} r_h
        \end{equation}
        The collection of all faces is $\phi e = R_{\tau}(r,e)$.
    \end{itemize}
\end{lemma}

\begin{figure}[htbp]
    \centering
    % Coordinate order: horizontal, receding, vertical. Any remaining axes are fixed.
\begin{tikzpicture}[x={(2.1cm,0cm)},y={(.78cm,.65cm)},z={(0cm,1.55cm)},
    line join=round,line cap=round,font=\small]
\definecolor{sdrblue}{HTML}{276EB3}
\definecolor{sdrpurple}{HTML}{8056A3}
\definecolor{sdrred}{HTML}{C74446}
\foreach \panel/\shift in {a/0cm,b/6cm}{
  \begin{scope}[xshift=\shift]
    \coordinate (r) at (0,0,0);
    \coordinate (u) at (0,1,1);
    \coordinate (v) at (1,1,1);
    \if a\panel
      \foreach \a in {0,1}{
        \foreach \b in {0,1}{
          \draw[black!25] (0,\a,\b) -- (1,\a,\b);
          \draw[black!25] (\a,0,\b) -- (\a,1,\b);
          \draw[black!25] (\a,\b,0) -- (\a,\b,1);
        }
      }
    \else
      \fill[sdrred!35] (r) -- (1,0,0) -- (1,1,0) -- (0,1,0) -- cycle;
      \fill[sdrred!16] (0,1,0) -- (1,1,0) -- (v) -- (u) -- cycle;
      \draw[sdrred,densely dashed] (0,1,0) -- (1,1,0);
    \filldraw[fill=sdrred!23,draw=sdrred] (r) -- (1,0,0) -- (1,1,0) -- (0,1,0) -- cycle;
      \filldraw[fill=sdrred!23,draw=sdrred] (0,1,0) -- (1,1,0) -- (v) -- (u) -- cycle;
    \fi
    \draw[sdrblue,very thick] (r) -- (0,1,0) -- (u);
    \draw[sdrpurple,very thick] (r) -- (1,0,0) -- (1,1,0) -- (v);
    \draw[black,very thick] (u) -- node[above] {$e$} (v);
    \foreach \p/\pos in {r/below left,u/above left,v/above right}
      \fill (\p) circle (1.5pt) node[\pos] {$\p$};
    \if a\panel
      \node[above=12pt] at (.5,1,1) {\textbf{(a)} Root paths};
      \node[below=12pt] at (.5,.5,0) {$\phi u=P_\tau(r,u),\quad \phi v=P_\tau(r,v)$};
    \else
      \node[above=12pt] at (.5,1,1) {\textbf{(b)} Filling of the edge cycle};
      \node[below=12pt] at (.5,.5,0) {$\partial\phi e=e+\phi u+\phi v$};
    \fi
  \end{scope}
}
\end{tikzpicture}
    \caption{Coarse SDR of Lemma~\ref{lem:coarse-SDR}, illustrated in three coarse coordinates.
    In degree zero, $\pi$ takes the parity of a vertex chain and $\iota$ sends the generator to the root $r$.
    (a) The blue and purple paths follow the same coordinate order $\tau$ from $r$ to the endpoints of $e=uv$.
    (b) The two red faces form $\phi e=R_\tau(r,e)$. The dashed fold marks their common edge, which cancels over $\F_2$, leaving $e$ and the two root paths as the boundary.}
    \label{fig:coarse-sdr}
\end{figure}
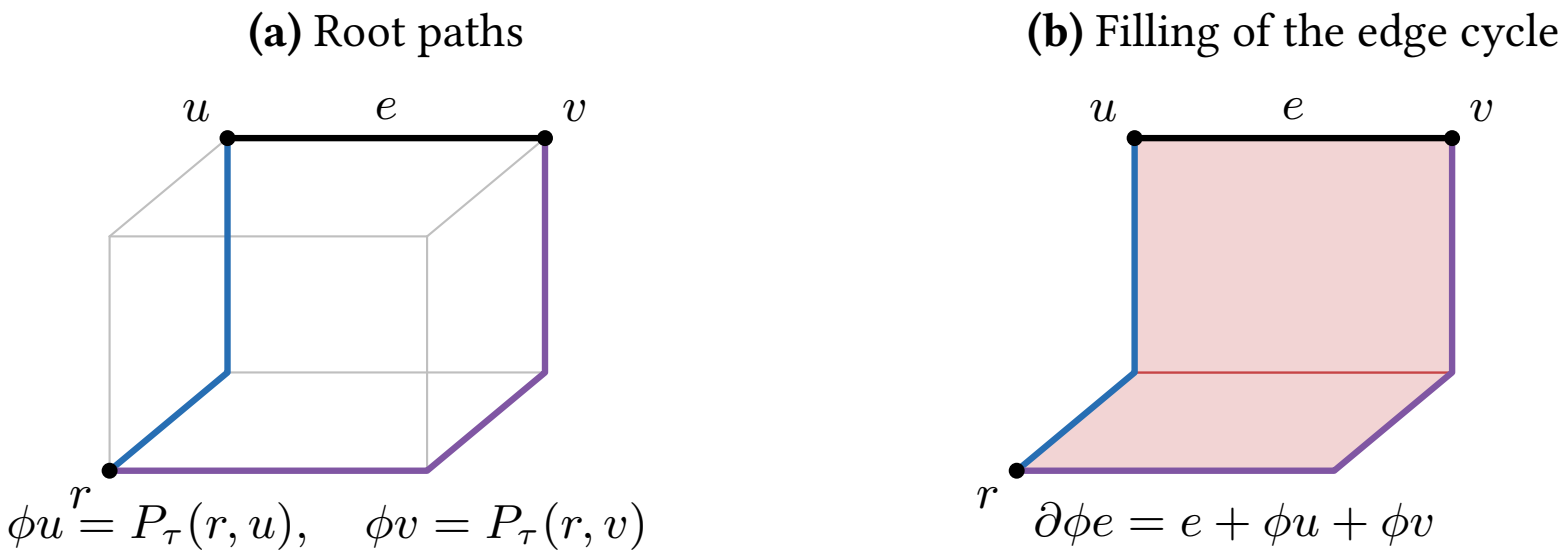

\begin{proof}
    The proof is exactly that of  Lemma 66 of \cite{yuan2026optimal}, but for completeness, we also include it here.
    Starting with the 0 degree, let $\iota:H_0(Y)\cong \F_2\to Y_0$ map to the root vertex $r$, and $\pi$ compute the parity of vertices.
    By the SDR equation, we wish to define $\phi:Y_0\to Y_1$ such that $\iota \pi = \mathrm{id} + \partial \phi$ or equivalently $\partial \phi u = u +r$ for all vertices $u$.
    Therefore, it's natural to define $\phi u = P_{\tau}(r,u)$ as in the statement.
    Figure~\ref{fig:coarse-sdr} illustrates the corresponding construction in degree one. By the SDR equations, we wish to define $\phi:Y_1 \to Y_2$ such that $\mathrm{id} = \partial \phi + \phi\partial$ or equivalently $\partial \phi e= e + P_{\tau}(r,u) + P_{\tau}(r,v)$ for all edges $e=uv$.
    Hence, we must show that $\phi$ defined in the statement satisfies this property.
    Note that
    \begin{align}
        \partial \left(\prod_{h<_{\tau} k} w_h \times u_jv_j\times  r_k w_k\times \prod_{h>_{\tau} k} r_k\right) &= \prod_{h\le_{\tau} k} w_h \times u_jv_j\times  \prod_{h>_{\tau} k} r_k + \prod_{h<_{\tau} k} w_h \times u_jv_j\times  \prod_{h\ge_{\tau} k} r_k \\
        &\quad + \sum_{c=a,b}\prod_{h <_{\tau} k} c_h \times r_k c_k \times \prod_{h>_{\tau}k} r_k
    \end{align}
    If we were to sum over all $k>_{\tau} j$, we see that cancellation occurs in the first two terms.
    Combined with the last two terms, we thus have the desired equality
    \begin{align}
        \partial \phi e =\partial R_{\tau}(r,e) = e +P_{\tau}(r,u) + P_{\tau}(r,v)
    \end{align}
    Finally, we can define the maps $\iota,\pi$ at degree 2.
    Since $H_2(Y) = \ker \partial$, we see that $\iota$ can simply be the inclusion (identity) map.
    We further define $\pi = \mathrm{id} + \phi\partial$ which satisfies $\im \pi \subseteq \ker \partial$ and thus is well-defined.
    It's then straightforward to check that $(\iota,\pi,\phi)$ forms an SDR.
\end{proof}

\begin{lemma}[Subdivision SDR, \cite{yuan2026optimal}]
    \label{lem:subdivision-SDR}
    Let $\Lambda_{\rm c}$ be the 2-skeleton of a coarse hull, and $\Lambda$ be its fine (unit grid) subdivision. Then the following forms an SDR
    \begin{equation}
        \Lambda_{\rm c} \to \Lambda(s)
    \end{equation}
    More specifically, $\iota$ at degree 0 maps any coarse vertices to the same vertex in its subdivision, while $\pi$ at degree 0 maps any fine vertex to its \textit{floor} (closest lower-left) coarse vertex.
\end{lemma}
\begin{proof}
    Exactly the same as Lemma 67 of \cite{yuan2026optimal} and thus omitted. The rough idea is to consider the subdivision of a single edge, and since tensor products preserve SDR, the statement follows.
\end{proof}

\begin{theorem}[$x$-Layer SDR]
    \label{thm:x-layer-SDR}
    $H_{\bullet}(Y(x)) \to Y_{\bullet}(x)$ forms an SDR, as shown below\footnote{Note that SDR implies that the extend row on the right is indeed a complex, i.e., $\partial \iota =0$.}
    \begin{equation}
    \begin{tikzpicture}[baseline]
    \matrix(a)[matrix of math nodes, nodes in empty cells, nodes={minimum size=25pt},
    row sep=2em, column sep=3em,
    text height=1.25ex, text depth=0.25ex]
    {H_2(Y) & 0  & H_0(Y)  \\
     Y_2 & Y_1  & Y_0 \\};
    \path[-left to,font=\scriptsize,transform canvas={yshift=0.2ex}]
    (a-1-1) edge (a-1-2)
    (a-1-2) edge (a-1-3)
    (a-2-1) edge (a-2-2)
    (a-2-2) edge (a-2-3);
    \path[left to-,font=\scriptsize,transform canvas={yshift=-0.2ex}]
    (a-2-1) edge node[below]{$\phi$} (a-2-2)
    (a-2-2) edge node[below]{$\phi$} (a-2-3);
    \path[-left to,font=\scriptsize,transform canvas={xshift=0.2ex}]
    (a-1-1) edge node[right]{$\iota$} (a-2-1)
    (a-1-2) edge node[right]{$0$} (a-2-2)
    (a-1-3) edge node[right]{$\iota$} (a-2-3);
    \path[left to-,font=\scriptsize,transform canvas={xshift=-0.2ex}]
    (a-1-1) edge node[left]{$\pi$} (a-2-1)
    (a-1-2) edge node[left]{$0$} (a-2-2)
    (a-1-3) edge node[left]{$\pi$} (a-2-3);
    \end{tikzpicture}
    =
    \begin{tikzpicture}[baseline]
    \matrix(a)[matrix of math nodes, nodes in empty cells, nodes={minimum size=25pt},
    row sep=2em, column sep=3em,
    text height=1.25ex, text depth=0.25ex]
    {& 0 & 0  & H_0(Y)  \\
     H_2(Y) & Y_2 & Y_1  & Y_0 \\};
    \path[-left to,font=\scriptsize,transform canvas={yshift=0.2ex}]
    (a-1-2) edge (a-1-3)
    (a-1-3) edge (a-1-4)
    (a-2-1) edge node[above]{$\iota$} (a-2-2)
    (a-2-2) edge (a-2-3)
    (a-2-3) edge (a-2-4);
    \path[left to-,font=\scriptsize,transform canvas={yshift=-0.2ex}]
    (a-2-1) edge node[below]{$\pi$} (a-2-2)
    (a-2-2) edge node[below]{$\phi$} (a-2-3)
    (a-2-3) edge node[below]{$\phi$} (a-2-4);
    \path[-left to,font=\scriptsize,transform canvas={xshift=0.2ex}]
    (a-1-2) edge node[right]{$0$} (a-2-2)
    (a-1-3) edge node[right]{$0$} (a-2-3)
    (a-1-4) edge node[right]{$\iota$} (a-2-4);
    \path[left to-,font=\scriptsize,transform canvas={xshift=-0.2ex}]
    (a-1-2) edge node[left]{$0$} (a-2-2)
    (a-1-3) edge node[left]{$0$} (a-2-3)
    (a-1-4) edge node[left]{$\pi$} (a-2-4);
    \end{tikzpicture}
    \end{equation}
    More specifically, for any root vertex $r\in Y_0(x)$, we can choose a SDR tuple $(\iota,\pi,\phi)$ such that $\iota$ at degree 0 maps $H_0(Y(q))\cong \F_2$ to $r$, while $\pi$ at degree 0 computes the parity.
\end{theorem}

\begin{proof}
    Note that by Lemma \ref{lem:coarse-SDR} and \ref{lem:subdivision-SDR}, $H_{\bullet}(\Lambda_{\rm c}(\bar{A}(x))) \to \Lambda_{\rm c}(\bar{A}(x)) \to Y(x)$ is a sequence of SDRs.
    Since SDRs compose, the statement follows.
\end{proof}

\begin{remark}[Transpose]
    \label{rem:transpose}
    Since $H_{\bullet}(Y) \to Y_{\bullet}$ with $(\iota,\pi,\phi)$ is an SDR, it's clear that $H^{\bullet}(Y)\to Y^{\bullet}$ with $(\pi^{\top},\iota^{\top},\phi^{\top})$ is an SDR.
\end{remark}

\begin{theorem}[$q$-Layer SDR]
    \label{thm:q-layer-SDR}
    $H_{\bullet}(Y(q)) \to Y_{\bullet}(q)$ forms an SDR, as shown below
    \begin{equation}
    \begin{tikzpicture}[baseline]
    \matrix(a)[matrix of math nodes, nodes in empty cells, nodes={minimum size=25pt},
    row sep=2em, column sep=3em,
    text height=1.25ex, text depth=0.25ex]
    {H_1(Y) & H_0(Y)  \\
     Y_1  & Y_0 \\};
    \path[-left to,font=\scriptsize,transform canvas={yshift=0.2ex}]
    (a-1-1) edge (a-1-2)
    (a-2-1) edge (a-2-2);
    \path[left to-,font=\scriptsize,transform canvas={yshift=-0.2ex}]
    (a-2-1) edge node[below]{$\phi$} (a-2-2);
    \path[-left to,font=\scriptsize,transform canvas={xshift=0.2ex}]
    (a-1-1) edge node[right]{$\iota$} (a-2-1)
    (a-1-2) edge node[right]{$\iota$} (a-2-2);
    \path[left to-,font=\scriptsize,transform canvas={xshift=-0.2ex}]
    (a-1-1) edge node[left]{$\pi$} (a-2-1)
    (a-1-2) edge node[left]{$\pi$} (a-2-2);
    \end{tikzpicture}
    =
    \begin{tikzpicture}[baseline]
    \matrix(a)[matrix of math nodes, nodes in empty cells, nodes={minimum size=25pt},
    row sep=2em, column sep=3em,
    text height=1.25ex, text depth=0.25ex]
    {& 0  & H_0(Y)  \\
     H_1(Y) & Y_1  & Y_0 \\};
    \path[-left to,font=\scriptsize,transform canvas={yshift=0.2ex}]
    (a-1-2) edge (a-1-3)
    (a-2-1) edge node[above]{$\iota$} (a-2-2)
    (a-2-2) edge (a-2-3);
    \path[left to-,font=\scriptsize,transform canvas={yshift=-0.2ex}]
    (a-2-1) edge node[below]{$\pi$} (a-2-2)
    (a-2-2) edge node[below]{$\phi$} (a-2-3);
    \path[-left to,font=\scriptsize,transform canvas={xshift=0.2ex}]
    (a-1-2) edge node[right]{$0$} (a-2-2)
    (a-1-3) edge node[right]{$\iota$} (a-2-3);
    \path[left to-,font=\scriptsize,transform canvas={xshift=-0.2ex}]
    (a-1-2) edge node[left]{$0$} (a-2-2)
    (a-1-3) edge node[left]{$\pi$} (a-2-3);
    \end{tikzpicture}
    \end{equation}
    More specifically, for any root vertex $r\in Y_0(q)$, we can choose a SDR tuple $(\iota,\pi,\phi)$ such that $\iota$ at degree 0 maps $H_0(Y(q))\cong \F_2$ to $r$, while $\pi$ at degree 0 computes the parity.
\end{theorem}
\begin{proof}
    Similar to Theorem \ref{thm:x-layer-SDR} and thus omitted.
\end{proof}
\begin{theorem}[$z$-Layer SDR]
    \label{thm:z-layer-SDR}
    Let $\tilde{H}_0(Y(z))$ be the reduced 0-homology of $Y(z)$.
    Then $\F_2 \to \bar{Y}_{\bullet}(z)$ forms an SDR, as shown below
    \begin{equation}
    \begin{tikzpicture}[baseline]
    \matrix(a)[matrix of math nodes, nodes in empty cells, nodes={minimum size=25pt},
    row sep=2em, column sep=3em,
    text height=1.25ex, text depth=0.25ex]
    {& \F_2  \\
     \tilde{H}_0((Y))  & Y_0 \\};
    \path[-left to,font=\scriptsize,transform canvas={yshift=0.2ex}]
    (a-2-1) edge (a-2-2);
    \path[left to-,font=\scriptsize,transform canvas={yshift=-0.2ex}]
    (a-2-1) edge node[below]{$\phi$} (a-2-2);
    \path[-left to,font=\scriptsize,transform canvas={xshift=0.2ex}]
    (a-1-2) edge node[right]{$\iota$} (a-2-2);
    \path[left to-,font=\scriptsize,transform canvas={xshift=-0.2ex}]
    (a-1-2) edge node[left]{$\pi$} (a-2-2);
    \end{tikzpicture}
    \end{equation}
    More specifically, for any root vertex $r\in Y_0(z)$, we can choose a SDR tuple $(\iota,\pi,\phi)$ such that $\iota$ map $\F_2$ to $r$ and $\pi$ computes the parity.
\end{theorem}
\begin{proof}
    Omit the $z$ dependence since it is fixed.
    Let $\iota,\pi$ be as in the statement.
    Note that by definition, to obtain the reduced homology $\tilde{H}_0(Y)$, we extend $Y_0 \to \F_2$ so that all vertices are adjacent to the \textit{external vertex} $\F_2$; the reduced homology is then just the kernel of this degree $-1$ map.
    Hence, $\tilde{H}_0(Y) \to Y_0$ is simply the inclusion map, and thus we can define $\phi u = r+u$ for any vertex $u$ and the SDR properties would hold.
\end{proof}

\subsection{Half-Step}

\begin{theorem}[Half-Step SDR]
    \label{thm:half-step-SDR}
    $C\mapsto \bar{\Gamma}(C)$ is a bounded level map with layer-local SDR tuple $(\iota,\pi,\phi)$ such that the inclusion $\iota$ maps cells $c=x,q,z$ to the constant function on vertices $\cY^0(c)$ in the $c$-layer, i.e.,
    \begin{equation}
        \iota c = \bm{1}^c
    \end{equation}
\end{theorem}
\begin{proof}
    Let $g$ denote the direct sum of gluing maps $g^{qx},g^{zq}$ over all $x\sim q\sim z$ in Definition \ref{def:nested-complex}, so that $g$ denotes the \textit{off-diagonal} maps relative to the lower-triangular codifferential $\delta$ of the half-step $\Gamma$
    In particular, we write $\delta = \delta_0 + g$ so that $\delta_0$ is the \textit{diagonal terms}, i.e., direct sum of (co)differentials of $Y^{\bullet}(x),Y^{\bullet}(q),Y^{\bullet}(z)$ over all input $x,q,z$.
    Further write $\iota_0,\pi_0,\phi_0$ as the direct sum of the SDRs of $Y^{\bullet}(x),Y^{\bullet}(q),Y^{\bullet}(z)$ as defined in Theorem \ref{thm:x-layer-SDR}, \ref{thm:q-layer-SDR} and \ref{thm:z-layer-SDR} (but taking the transpose as in Remark \ref{rem:transpose}).
    Then based on the homological perturbation lemma \cite{balasubramanian2026passive}, define
    \begin{align}
        \label{eq:HPL}
        \iota &= \sum_{h\ge 0} (\phi_0 g)^h \iota_0, \quad \pi = \pi_0 \sum_{h\ge 0} (g\phi_0)^h,\quad \phi = \phi_0 \sum_{h\ge 0} (g\phi_0)^h \\
        \tilde{\delta} &= \pi_0 g \sum_{h\ge 0} (\phi_0 g)^h \iota_0
    \end{align} 
    where we note that summation is finite (at most $h=2$ in our case).
    Note that it's straightforward \cite{balasubramanian2026passive} to check that $\tilde{\delta} = \delta \oplus 0$ is the (co)differential of $\tilde{C}$, which is the direct sum of the input CSS code $C = (C,\delta)$ and 
    \begin{equation}
        0 \to 0 \to \underbrace{\bigoplus_{x} H^2(Y(x)) \oplus \bigoplus_{q} H^1(Y(q)) \oplus \bigoplus_{z} \tilde{H}^0(Y(z))}_{MZ(\bar{\Gamma})}
    \end{equation}
    By definition, it's also straightforward to check that $\iota,\pi,\phi$ forms a layer-local SDR from $\tilde{C}\to \Gamma$ as follows 
    \begin{equation}
    \begin{tikzpicture}[baseline]
    \matrix(a)[matrix of math nodes, nodes in empty cells, nodes={minimum size=25pt},
    row sep=2em, column sep=3em,
    text height=1.25ex, text depth=0.25ex]
    {X & Q  & Z\oplus MZ(\bar{\Gamma})  \\
     X(\Gamma) & Q(\Gamma)  & Z(\Gamma) \\};
    \path[-left to,font=\scriptsize,transform canvas={yshift=0.2ex}]
    (a-1-1) edge (a-1-2)
    (a-1-2) edge (a-1-3)
    (a-2-1) edge (a-2-2)
    (a-2-2) edge (a-2-3);
    \path[left to-,font=\scriptsize,transform canvas={yshift=-0.2ex}]
    (a-2-1) edge node[below]{$\phi$} (a-2-2)
    (a-2-2) edge node[below]{$\phi$} (a-2-3);
    \path[-left to,font=\scriptsize,transform canvas={xshift=0.2ex}]
    (a-1-1) edge (a-2-1)
    (a-1-2) edge (a-2-2)
    (a-1-3) edge (a-2-3);
    \path[left to-,font=\scriptsize,transform canvas={xshift=-0.2ex}]
    (a-1-1) edge (a-2-1)
    (a-1-2) edge (a-2-2)
    (a-1-3) edge (a-2-3);
    \end{tikzpicture}
    =
    \begin{tikzpicture}[baseline]
    \matrix(a)[matrix of math nodes, nodes in empty cells, nodes={minimum size=25pt},
    row sep=2em, column sep=3em,
    text height=1.25ex, text depth=0.25ex]
    { X & Q  & Z & \\
     X(\Gamma) & Q(\Gamma) & Z(\Gamma)  & MZ(\bar{\Gamma}) \\};
    \path[-left to,font=\scriptsize,transform canvas={yshift=0.2ex}]
    (a-1-1) edge (a-1-2)
    (a-1-2) edge (a-1-3)
    (a-2-1) edge (a-2-2)
    (a-2-2) edge (a-2-3)
    (a-2-3) edge (a-2-4);
    \path[left to-,font=\scriptsize,transform canvas={yshift=-0.2ex}]
    (a-2-1) edge node[below]{$\phi$} (a-2-2)
    (a-2-2) edge node[below]{$\phi$} (a-2-3)
    (a-2-3) edge node[below]{$\phi$} (a-2-4);
    \path[-left to,font=\scriptsize,transform canvas={xshift=0.2ex}]
    (a-1-1) edge (a-2-1)
    (a-1-2) edge (a-2-2)
    (a-1-3) edge (a-2-3);
    \path[left to-,font=\scriptsize,transform canvas={xshift=-0.2ex}]
    (a-1-1) edge (a-2-1)
    (a-1-2) edge (a-2-2)
    (a-1-3) edge (a-2-3);
    \end{tikzpicture}
    \end{equation}
    where we rearranged the diagram similar that in Theorem \ref{thm:x-layer-SDR} and \ref{thm:q-layer-SDR}.
    Hence, we see that $C\to \bar{\Gamma}$ is a level map, where the extension from $\Gamma$ to $\bar{\Gamma}$ is naturally obtained via the homological perturbation lemma (for completeness, we define it explicitly in Definition \ref{def:carrier-meta-checks}).
    Note that the inclusion $Z\to Z(\Gamma)$ is $=\iota_0$ and thus map each $z$ to the nonzero constant function on the $z$-layer, which is simply the collection of all vertices $\cY^0(z)$.
\end{proof}

\begin{definition}[Meta-Checks]
    \label{def:carrier-meta-checks}
    Since we are dealing with self-correction (no measurement error occurs), it is \textit{unnecessary} to specify the meta-checks and only included for completeness; we note that its definition naturally arised from the homological perturbation lemma in the proof of Theorem \ref{thm:half-step-SDR}.
    Based on Theorem \ref{thm:x-layer-SDR}, \ref{thm:q-layer-SDR},\ref{thm:z-layer-SDR}, meta-checks are first added to the layers $Y(c)$ for each cell $c\in \cC$ so that the extended cell cocomplex $\bar{Y}(c)$ contracts onto its constant $0$-cochain over $\F_2$, i.e.,
    \begin{align}
        \bar{Y}^{\bullet}(x) &= Y^{\bullet}(x) \to H^2(Y(x)) \\
        \bar{Y}^{\bullet}(q) &= Y^{\bullet}(q) \to H^1(Y(q)) \\
        \bar{Y}^{\bullet}(z) &= Y^{\bullet}(z) \to \tilde{H}^0(Y(z))
    \end{align} 
    where $\tilde{H}$ is the reduced (co)homology.
    The extended $\bar{Y}(c)$ will then be glued accordingly to obtain the \textbf{(extended) half-step} $\bar{\Gamma}$ as follows
    \begin{equation}
        \bar{\Gamma}(C) \equiv 
        X(\Gamma) \to Q(\Gamma) \to Z(\Gamma) \to MZ(\bar{\Gamma}) =
        \begin{tikzpicture}[baseline]
        \matrix(a)[matrix of math nodes, nodes in empty cells, nodes={minimum size=5mm},
        row sep=1.5em, column sep=1.5em,
        text height=1.5ex, text depth=0.25ex]
        {Y^0(x) & Y^1(x) & Y^2(x) & \bar{Y}^3(x)\\
         Y^0(q) & Y^1(q) & \bar{Y}^2(q) & \\
         Y^0(z) & \bar{Y}^1(z) &&  \\};
        \path[->,font=\scriptsize]
        (a-1-1) edge (a-1-2)
        (a-1-2) edge (a-1-3)
        (a-1-3) edge (a-1-4)
        (a-2-1) edge (a-2-2)
        (a-2-2) edge (a-2-3)
        (a-3-1) edge (a-3-2);
        \path[->,font=\scriptsize]
        (a-1-1) edge (a-2-1)
        (a-1-2) edge (a-2-2)
        (a-2-1) edge (a-3-1);
        \path[->, red, font=\scriptsize]
        (a-1-3) edge (a-2-3)
        (a-2-2) edge (a-3-2);
        \end{tikzpicture}
    \end{equation}
    where it remains to define the gluing maps denoted by the red arrows. For the degree 2 gluing $g^{qx}_2:Y^2(x) \to \bar{Y}^2(q)$, let us define its transpose $g^{xq}_2$. Since $\bar{Y}^2(q) = \ker \partial^q \cap Y^1(q)$, the map $\bar{Y}^2(q) \to Y^1(x)$ is well-defined via the degree 1 transpose $g^{xq}_1$. We then compose it with the homotopy $\phi^x: Y^1(x) \to Y^2(x)$ as in Theorem \ref{thm:x-layer-SDR} so that $g^{xq}_2 = \phi^x g^{xq}_1$.
    The case is similar for the other gluing $Y^1(q) \to \bar{Y}^1(z)$.
    It's then straightforward to check that the gluing are indeed chain maps.
\end{definition}

% \begin{remark}[Meta-Check Sparsity]
%     \label{rem:meta-sparsity}
%     Suppose each half-step has uniformly bounded layer size after unit
%     subdivision, and the input weights and degrees remain uniformly
%     bounded under iteration, as controlled by Lemma~\ref{lem:sparsity}.
%     Each layer then contains boundedly many syndrome cells and selected
%     meta-checks. Each meta-check is supported in its own layer and
%     boundedly many incident layers, so its weight is uniformly bounded.
%     Conversely, each syndrome cell occurs in meta-checks from only
%     boundedly many incident layers, each contributing boundedly many
%     meta-checks. Thus the meta-degree is uniformly bounded as well.
% \end{remark}

% \begin{remark}[Uniform Geometric Parameters]
%     If the anchor diameter is at most $R$, the coloring numbers are
%     $K_h$, and the thickening parameter is $s$, then
%     \begin{equation}
%         \operatorname{diam}\bar A_h(x)
%         \le sK_h(R+1)-1,\qquad
%         L\le\max\{1,s(\max_h K_h)(R+1)-1\}.
%     \end{equation}
%     Thus fixed $R,s,K_h$ give a uniform meta-check weight bound.
%     Here $L$ is the maximum coarse coordinate-edge length.
%     Bare QLDPC bounds alone do not control $L$; the uniformity of the
%     geometric parameters must also be established for a hierarchy.
%     The meta-degree bound, in contrast, is independent of $L$.
% \end{remark}

\section{Cleaning}
\label{sec:clean}

Consider the half-step map $\Gamma=\Gamma(C)$ in Definition \ref{def:nested-complex}.

\subsection{$Q$ Cleaning}

As implictly noted in \cite{yuan2026unified,yuan2026quantum,baspin2025fast}, the key property of proving distance boosting is the \textbf{relative expansion}, e.g., given $\gamma \in \im \delta^{q}$, we wish to find $\gamma = \delta^q h$ such that
\begin{equation}
    |h|_{\cT(q)} \lesssim |\delta^q h|
\end{equation}
It should be noted that for conventional (absolute) expansion, the inequality simply defines the Cheeger constant, which is closely related to the spectral gap of a corresponding random walk along the gap.
Based on this \textit{intuition}, to prove relative expansion, we shall construct an analogous random walk.

\begin{definition}[$Q$ Random Walk]
    \label{def:Q-RW}
    Fix qubit $q$, and consider the \textbf{random walk (RW)} $w_t$ on $\cT(q)$ with transition probability 
    \begin{equation}
        p^q (u,v) = \frac{1}{\cT(q)} 1\{u,v\in\cT(q)\}
    \end{equation}
    so that the uniform distribution $\pi^q$ on $\cT(q)$ is reversible relative to $p^q$.
    Note that $p^q$ is irreducible and thus $\pi^q$ is its unique stationary distribution.
    Write $\E^q h(w_{\bullet})$ to indicate averaging over the RW with initial state $w_0\sim \pi^q$ and further states $w_{t}$ determined by the transition $p^q$; if $h$ only depends on the initial state $w_0$, we omit the dependence, i.e., $\E^q h = \E^q h(w_0)$.
    We also write $\cE^q(h)$ for the corresponding \textbf{Dirichlet energy} 
    \begin{equation}
        \cE^q(h) = \frac{1}{2}\E^q (h(w_0) -h(w_1))^2
    \end{equation}
\end{definition}
\begin{remark}[Motivation]
    \label{rem:Q-motivation}
    Note that if $h\in Y^0(q)$ is regarded as a binary function on $\cT(q)$, then
    \begin{equation}
        \E^q h = \frac{1}{B^q s^D} |h|_{\cT(q)}
    \end{equation}
    describes the \textit{restriction} of $h$ to corresponding $z$-layers.
    Note that $\cE^q(h) = \Var^q h = t(1-t)$ for $t= \E^q h$.
    Hence, if we choose between $h$ and $h+\bm{1}$ which minimizes $t$ so that $t\le 1/2$, then 
    \begin{equation}
        \frac{1}{s^D} |h|_{\cT(q)} \le 2B_q\cE^q(h) \le \frac{2 }{s^D}|h|_{\cT(q)}
    \end{equation}
    Note that $\cE^{q}(h)$ only depends on the gradient $\delta^q h$ and thus provides the correct quantity for cleaning.
\end{remark}
\begin{definition}[$Q$ Transport]
    \label{def:Q-transport}
    As in Remark \ref{rem:Q-motivation}, $\cE^{q}$ is the correct quantity to describe cleaning, but it needs to be extended from $\im \delta^q$ to $Y^1(q)$.
    Hence, let $P_{\tau}(u,v)$ be that in Lemma \ref{lem:coarse-SDR}, where we write $P(u,v)$ if $\tau=\mathrm{id}$.
    Let $\gamma \in Y^1 (q)$ be a collection of edges. Define the \textbf{$Q$ transport} $\Psi^q:Y^1(q) \to \R$
    \begin{equation}
        \Psi^q (\gamma) =  B_q  \E^{q} |\bra \gamma,P(w_0,w_1)\ket| 
    \end{equation}
    where $\bra \gamma,P(u,v)\ket \in \F_2$ and $|\cdots |\in \{0,1\}$, and $w_t$ is the RW in Definition \ref{def:Q-RW}.
    Note that $\Psi^q(\delta^q h) = 2B_q \cE^q(h)$.
\end{definition}

\begin{remark}[Subadditive]
    \label{rem:sub-additive}
    Note that the expected transport $\Psi^q(c)$ is sub-additive, i.e., $\Psi^q(c+c') \le \Psi^q(c) +\Psi^q(c')$
\end{remark}

\begin{lemma}[$Q$ Coordinate Mixture]
    \label{lem:Q-coordinate-mixture}
    Let $b$ be a vertex and $\varnothing \ne I\subseteq [D]$ be partitioned into $I_0 \sqcup I_1$.
    Then
    \begin{equation}
        \Pr^q[b|_{I_t} = w_t|_{I_t},t=0,1] \le \frac{1}{B_q s^{|I|}}
    \end{equation}
\end{lemma}
\begin{proof}
    Note that 
    \begin{align}
        \Pr^q[b|_{I_t} = w_t|_{I_t},t=0,1] &= \frac{1}{B_q^2} \frac{1}{s^{2D}} \sum_{z_0,z_1\succ q}\prod_{i=0,1}\sum_{w_i\in \cT(z_i)} 1\{b|_{I_t} = w_t|_{I_t}\}\\
        &\le \frac{1}{B_q^2} \frac{1}{s^{|I|}} \sum_{z_0,z_1\succ q}  1\{b_h \in \bar{A}_h(z_t),\forall h\in I_t,t=0,1\}
    \end{align}
    Note that $\bar{A}_h(z)$ are disjoint for distinct $z\succ q$. 
    If both $I_0,I_1$ are nonempty, then the summation is $\le 1$, while if only one is nonempty, then the summation is $\le B_q$.
    Hence, the statement follows.
\end{proof}

\begin{lemma}[$Q$ Cleaning]
    \label{lem:Q-cleaning}
    Let $\gamma \in Y^1(q)$ be any collection of edges in $\Lambda(q)$. Then
    \begin{equation}
        \Psi^q(\gamma) \le \frac{1}{s^{D-1}} |\gamma|
    \end{equation}
    If $\gamma = \delta^q h$ and $h$ is chosen between $h$ and $h+\bm{1}$ to minimizes $\E^q h(w_0)$, then 
    \begin{equation}
        \frac{1}{s^D} |h|_{\cT(q)} \le \Psi^q(\gamma)
    \end{equation}
\end{lemma}
\begin{proof}
    Since $q$ is fixed, we shall omit the superscript.
    Note that $\Psi(\gamma)$ is sub-additive, and thus let us focus on a single edge $e$ in $\Lambda(q)$, such that $e$ is parallel with the $i$-axis. Let $e_h$ denotes its fixed coordinates for all $h\ne i$. 
    If $I_0$ denotes indices $>i$ and $I_1$ denote those $<i$, then
    \begin{equation}
        |\bra e,P(w_0,w_1)\ket| = 1\{ e|_{I_t} = w_t|_{I_t},t=0,1\}
    \end{equation}
    Hence, by Lemma \ref{lem:Q-coordinate-mixture}, we see that $\Psi(e) \le |e|/s^{D-1}$ and thus the general inequality follows from sub-additivity. 
    The case where $\gamma \in \im \delta^q h$ follows from Remark \ref{rem:Q-motivation}.
\end{proof}

\subsection{$X$ Cleaning}

\begin{definition}[$X$ Transport]
    \label{def:X-transport}
    Let $\Psi^q$ be the $Q$ transport in Definition \ref{def:Q-transport}. Then define the \textbf{$X$ transport} $\Psi^x:Y^1(x) \to \R$ via 
    \begin{equation}
        \Psi^x(\gamma) \equiv \sum_{q\succ x} \Psi^q(\res^q \gamma), \quad \gamma\in Y^1(x)
    \end{equation}
    By Remark \ref{rem:sub-additive}, it's clear that $\Psi^x$ is also sub-additive.
\end{definition}

\begin{definition}[$X$ Random Walk]
    \label{def:X-RW}
    Given fixed $x$, define the random-walk (RW) $w_t$ on $\cT(x)$ with transition probability 
    \begin{equation}
        p^x(u,v) = \frac{1}{\ft} \sum_{q \succ x} \frac{1}{|\cT(q)|} 1\{u,v\in \cT(q)\}  + \sum_{z\succ x} 1\{u=v \in \cT(z)\} \left(1- \frac{\ft_{xz}}{\ft}\right)
    \end{equation}
    where $\ft_{xz} = |x\wedge z|\le \ft$, so that $p^x$ is symmetric and normalized.
    Similar to Definition \ref{def:Q-RW} the uniform distribution $\pi^x$ over $\cT(x)$ is reversible with respect to $p^x$, so that $\E^x$ and the Dirichlet energy $\cE^x$ are similarly defined.
\end{definition}

\begin{remark}[$X,Q$ Relation]
    \label{rem:X-Q-relation}
    Note that if $F(u,v)$ is a function with $F(u,u)=0$, then 
    \begin{equation}
        \sum_{q\succ x} B_q \E^q F(w_0,w_1) = \ft B_x \E^x F(w_0,w_1)
    \end{equation}
    In particular,
    \begin{equation}
        \Psi^x(\gamma) = \ft B_x \E^x |\bra \gamma, P(w_0,w_1)\ket|, \quad \Psi^x(\delta^x h) = 2 \ft B_x \cE^x(h)
    \end{equation}
\end{remark}

\begin{definition}[$X$ Cleaning]
    \label{def:X-cleaning}
    Fix an $x$ check.
    Let $(\iota,\pi,\phi)$ denote the SDR for $H^{\bullet}(Y(x))\to Y^{\bullet}(x)$ obtained by the composition SDR of Lemma \ref{lem:subdivision-SDR} and \ref{lem:coarse-SDR}, and then taking the transpose.
    Write $\phi = \phi_{r}$ to denote that obtained by using the homotopy in Lemma \ref{lem:coarse-SDR} with some fixed root $r\in \cT(x)$.
    If $\sigma^x = \delta^x a^x$, then define 
    \begin{equation}
        f_{r}^x(\sigma^x) = (\mathrm{id} + \delta^x \phi_{r}) a^x = \phi_r \sigma^x
    \end{equation}
    Note that by SDR at degree 1, $\mathrm{id} = \delta^x \phi_{r} + \phi_{r} \delta^x$, and thus $f_{r}^x$ is independent of the specific choice of $a^x$.
    We define the $X\to Q$ \textbf{cleaning map} as $f^x:\im \delta^x \cap Y^2(x) \to Y^1(x)$ as 
    \begin{equation}
        f^x(\sigma^x) = \arg\min_{r\in \cT(x)} \Psi^x(f_{r}(\sigma^x))
    \end{equation}
\end{definition}

\begin{lemma}[$X$ Cleaning]
    \label{lem:X-cleaning}
    Let $f^x$ be that in Definition \ref{def:X-cleaning}.
    Then it maps $0\mapsto 0$ and $\delta^x f^x = \mathrm{id}$ on $\im \delta^x$ and, if $f^x =f^x(\sigma^x)$, then
    \begin{equation}
        \Psi^x(f^x) \le \frac{\ft}{s^{D-2}} |\sigma|
    \end{equation}
\end{lemma}
\begin{proof}
    For simplicity, let me omit the $x$ superscript in cochains $f,\sigma$, etc, since we fix the $x$ layer.
    Note that by definition, $f$ maps $0\mapsto 0$ and $\delta^x f(\sigma) =\sigma$.
    Hence, it remains to obtain the inequality.
    The \textit{proof strategy} is then to upper bound $\Psi(f)$ via its expectation $\E_{r} \Psi(f_{r})$ over all uniformly random choices.
    By Lemma \ref{lem:coarse-SDR},
    \begin{equation}
        \bra f_{r},P(w_0,w_1)\ket =\bra \sigma,R(r,w_0,w_1)\ket
    \end{equation}
    where $R(r,w_0,w_1)$ is that obtained by considering all segments in $P(w_0,w_1)$.
    The parity $|\bra \sigma, R(r,w_0,w_1)\ket|$ can be bounded by the sum of faces $R\in \sigma$ contained in the rectangular planes $R(r,w_0,w_1)$. 
    Specifically,
    \begin{align}
        \Psi(f_{r}) &= \ft B_x \E^x |\bra \sigma, R(r,w_0,w_1)\ket| \\
        \E_{r} \Psi(f_{r}) &\le  \ft B_x \sum_{R\in \sigma }  \E_{r}\Pr^x [ R\in R(r,w_0,w_1)]
    \end{align}
    where $r$ is uniform on $\cT(x)$, independently of the random walk.
    % Fix a permutation $\tau$ and fix a face $R$ which is extended in the $j<k$ directions and has (lower-left) corner coordinates $b$.
    % Define $J(w_0)=J_{R}(w_0) = 1\{(w_0)_j > b_j\}$ and $K(w_0)=K_{R}(w_0) = 1\{(w_0)_k> b_k\}$.
    % Let $w_{1/2}$ denote the intermediate vertex along $P(w_0,w_1)$ just before its $j$-direction segment: $(w_{1/2})_h=(w_1)_h$ for $h<j$ and $(w_{1/2})_h=(w_0)_h$ for $h\ge j$. Then
    Then similar to Lemma \ref{lem:Q-coordinate-mixture} (and applying Remark \ref{rem:X-Q-relation}), we have
    \begin{align}
        1\{R\in R(r,w_0,w_1)\} &\le 1\{w_0\ne w_1\}  \\
        &\quad \times 1\{b_h = (w_1)_h,\forall h<j\} 1\{b_h = (w_0)_h, \forall j<h<k\} 1\{b_h =r_h,\forall h> k \} \\
        \ft B_x \E_r\Pr^x[R\in R_{\tau}(r,w_0,w_1)]&\le \frac{\ft}{s^{D-2}}
    \end{align}
    The statement then follows since $\Psi^x(f) \le \E_{r} \Psi^x(f_r)$.
    % If $k$ is not the last index in $\tau$, then there exists transverse index $i\ne j,k$ such that $r_i=b_i$. Since $r$ averages of $\cT(x)$, we see that
    % \begin{equation}
    %     \E[\text{underbraced} | jk \text{ coordinates} ] \le \frac{1}{s^{D-2}} \frac{1}{B_x}
    % \end{equation}
    % Hence,
    % \begin{equation}
    %     \ft B_x \E_r\Pr^x[R\in R_{\tau}(r,w_0,w_1)] \le \frac{\ft}{s^{D-2}} \E_r\Pr^x[J(w_0)\ne J(w_1),K(r) \ne K(w_0)]
    % \end{equation}
    % where we used Remark \ref{rem:X-Q-relation}, and the fact that $K(w_{1/2})=K(w_0)$ if $k>j$ and $=K(w_1)$ if $k<j$. By the technical Lemma \ref{lem:cut}, we see that the random walk probability is $\le 1/4$ and thus
    % \begin{equation}
    %     \ft B_x \E_r\Pr^x[R\in R_{\tau}(r,w_0,w_1)] \le \frac{\ft}{4s^{D-2}}
    % \end{equation}
    % Combining the two possibilities, we have
    % \begin{equation}
    %     \ft B_x \E_r\Pr^x[R\in R_{\tau}(r,w_0,w_1)] \le \frac{\ft}{s^{D-2}}\left(1\{jk \text{ end of } \tau\} +\frac{1}{4}1\{jk \text{ not end of } \tau\} \right)
    % \end{equation}
    % Averaging over all permutation $\tau$ gives
    % \begin{equation}
    %     \ft B_x \E_{\tau, r}\Pr^x[R\in R_{\tau}(r,w_0,w_1)] \le \frac{3\ft}{4s^{D-2}} \left(\frac{1}{3} + \frac{2}{D}\right)
    % \end{equation}
    % The statement then follows from $D\ge 3$.
\end{proof}

\subsection{Physical Contraction}
This subsection introduces further properties used to prove the physical contraction, i.e., (code) distance boosting in Theorem \ref{thm:physical-contraction}.

\begin{lemma}[Reduced Transport]
    \label{lem:reduced-transport}
    Let $f^x$ be as in Definition \ref{def:X-cleaning} and Lemma \ref{lem:X-cleaning}. If $\sigma^x = \delta^x a^x$ and $f^x= f^x(\sigma^x)$, then
    \begin{equation}
        \Psi^x(a^x +f^x) \le \frac{4\ft}{s^{D-1}} |a^x|
    \end{equation}
\end{lemma}
\begin{proof}
    Since $x$ is fixed, we may omit the notation when no confusion arises.
    By definition, $f = f_{r^*,\tau^*}$ for some $r^*,\tau^*$ which minimizes the transport $\Psi(f)$. 
    Als note that $a + f = \delta \phi_{r^*,\tau^*}a$, and thus the \textit{purpose} of this lemma is to bound the size of this stabilizer.
    Note that by an analogue of Lemma \ref{lem:Q-cleaning}, we have
    \begin{equation}
        \Psi^x(a) = \ft B_x \E^x|\bra a, P(w_0,w_1)|\le \frac{\ft}{s^{D-1}} |a|
    \end{equation}
    % \begin{align}
    %     \Psi(a) &\le \sum_{q\succ x} \Psi^q(\res^q a)\\
    %     &\le \frac{1}{s^{D-1}} \sum_{q\succ x} |\res^q a| \\
    %     &\le \frac{\fw}{s^{D-1}} |a|
    % \end{align}
    By sub-additivity, we note that
    \begin{align}
        \Psi^x(a+f) &\le \Psi^x(a) +\Psi^x(f) \\
        &\le \Psi^x(a) + \E_{r} \Psi^x(f_{r}) \\
        &\le 2\Psi^x(a) + \E_{r} \Psi^x(a + f_{r})
    \end{align}
    where we took $f_{r} =f_{r,\mathrm{id}}$ so that the permutation is simply the identity.
    Note that by Definition \ref{def:X-cleaning}, $f_{r}$ is independent of $a$ and thus
    \begin{align}
        \Psi(a+f_{r}) &= \Psi(\delta^x \phi_{r} a) \\
        &= \ft B_x \E^x |\bra \delta^x \phi_{r} a, P(w_0,w_1)\ket|\\
        &= \ft B_x \E^x |\bra a, P(r,w_0) + P(r,w_1)\ket\\
        &\le 2\ft B_x \E^x |\bra a,P(r,w_0)\ket|, \quad \E^x h(w_0) = \E^x h(w_1)\\
        \E_{r\in \cT(x)} \Psi(a+f_{r}) &\le 2 \ft \underbrace{B_x \E_{r,v\in \cT(x)}|\bra a, P(r,v)|}_{\text{analogue of Lemma \ref{lem:Q-cleaning}}} \\
        &\le \frac{2\ft}{s^{D-1}} |a|
    \end{align}
    where we used the fact that for stationary distribution, we must have $\E^x h(w_0) = \E^x h(w_t)$.
    % \begin{align}
    %     \Psi(a+f_{r}) &= \Psi(\delta^x \phi_{r} a) \\
    %     &= \sum_{q\succ x} \underbrace{\Psi^q (\delta^q \res^q \phi_{r}a)}_{\text{Remark \ref{rem:Q-motivation}}}\\
    %     &\le \frac{2}{s^{D}} \sum_{q\succ x} \sum_{z\succ q} |\res^z \phi_{r} a| \\
    %     &= 2 \sum_{q\succ x} B_q\E_{v\in \cT(q)}|\bra a, P(r,v)| \\
    %     \E_{r\in \cT(x)} \Psi(a+f_{r}) &\le 2\sum_{q\succ x} \underbrace{B_x\E_{r,v\in \cT(x)}|\bra a, P(r,v)|}_{\text{analogue of Lemma \ref{lem:Q-cleaning}}} \\
    %     &\le 2 \sum_{q\succ x} \frac{|a|}{s^{D-1}} \\
    %     &\le \frac{2\fw}{s^{D-1}} |a|
    % \end{align}
    Hence, the statement follows.
\end{proof}

\begin{definition}[Irreducibility]
    Note that $p^x$ in Definition \ref{def:X-RW} is not necessarily irreducible. 
    Indeed, $p^x(u,v) \ne 0$ where $u\in \cT(z),v\in \cT(z')$ only if and there exists $q$ such that $x\prec q \prec z,z'$.
    Hence, let us define a local graph $\cG^x$ with vertices $z\succ x$ and edges $zz'$ if there exists $q$ such that $x\prec q\prec z,z'$.
    Let $\cG^{x,j}$ denote the connected components of $\cG^x$, referred as \textbf{terminal components} and $\cT(x,j)$ denote the (disjoint) union of $\cT(z)$ over $z\in \cG^{x,j}$.
    Then $p^{x}$ is irreducible when restricted to some $\cT(x,j)$, i.e., $p^{x}$ is the direct sum of its restrictions $p^{x,j}$. Also note that if $q\succ x$, then there exists unique $j=j(q)$ such that $\{z:z\succ q\} \subseteq \cG^{x,j}$.
\end{definition}

\begin{definition}[Coarse-Grained RW]
    \label{def:coarse-grained-RW}
    Define the \textbf{coarse-grained} RW on $\cG^{x,j}$ via 
    \begin{equation}
        \bar{p}^{x,j}(z,z') = \frac{1}{\ft} \sum_{q\succ x} \frac{1}{B_q} 1\{z,z'\succ q\} + \left(1- \frac{\ft_z}{\ft}\right)1\{z=z'\}
    \end{equation}
    Similarly define notations $\bar{\E}^{x,j}$ and $\bar{\cE}^{x,j}$.
\end{definition}

\begin{remark}[Motivation]
    \label{rem:coarse-grain-motivation}
    Similar to the decomposition of states in fast and slow modes in \cite{yuan2026optimal}, here we can treat terminal vertices $\cT(z)$ as fast states and $z\succ x$ as slow states, i.e.,
    \begin{equation}
        \cT(x) = \bigsqcup_{z\succ x} \cT(z)
    \end{equation}
    Note that $\bar{\pi}^x(z)\equiv \pi^x (\cT(z))$ is the uniform distribution over $\{z\succ x\}$, and the conditional distribution $\pi^x(\cdot|z) = \pi^z$ is the uniform distribution over $\cT(z)$.
    Similarly, the slow state transition rate is 
    \begin{equation}
        \bar{p}^x(z,z')\equiv \sum_{u\in \cT(z)} \pi^x(u|z)\sum_{v\in \cT(z')} p^x(u,v)
    \end{equation}
    which is exactly the coarse-grained RW in Definition \ref{def:coarse-grained-RW} (restricted to irreducible components).
\end{remark}

\begin{lemma}[Gap]
    \label{lem:X-gap}
    Fix $x$ check and let $p^x$ denote the RW in Definiton \ref{def:X-RW}. Then, on every irreducible component, it has spectral gap, independent of $s$,
    \begin{equation}
        \gap p^x \ge \frac{2}{\ft \fw^2 \fd}
    \end{equation}
    Here $\gap p^x$ denotes the minimum of the gaps of its irreducible restrictions, or equivalently the Poincare gap on functions with zero mean on each terminal component.
\end{lemma}

\begin{proof}
    For notation simplicty, we shall assume that the local graph $\cG^x$ is connected so that $p^x$ is irreducible; the case where there are multiple components follows similarly since $p^x$ is a direct sum of its irreducible restrictions $p^{x,j}$.
    As discussed in Remark \ref{rem:coarse-grain-motivation}, the idea is to decompose the gap into its fast and slow components.
    Speficially, let
    Let $h:\cT(x) \to \R$ be given and decompose $h$ into \textit{fast} and \textit{slow} parts.
    Specifically, let $\bar{h}$ denote the function on $\cT(x)$ which takes the average value $\E^z h$ over $\cT(z)$ for every $u\in \cT(z)$, and write $h= \bar{h} + h_{\perp}$, so that $\bar{h}$ and $h_{\perp}$ denote the slow and fast parts.
    In particular, $\bar{h}$ is also well-defined as a function on $\{z\succ x\}$, while $\E^z h_{\perp} =0$ for all $z\succ x$.
    Note that if $\bra\cdot,\cdot\ket^x$ denotes the inner product on $L^2(\cT(x),\pi^x)$, then 
    $\bra \bar{h},h_{\perp}\ket^x =0$. Note that 
    \begin{equation}
        (I-p^x) h_{\perp} (u)= \frac{\ft_{xz}}{\ft} h_{\perp}(u), \quad u\in \cT(z)
    \end{equation}
    Hence, the Dirichlet energy is given by
    \begin{align}
        \cE^x(h) &= \bra h, (I-p^x) h\ket^x \\
        &= \bra \bar{h}, (I-p^x) \bar{h}\ket^x + 2\underbrace{\bra \bar{h},(I-p^x)h_{\perp}\ket^x}_{\text{cross term } =0} + \bra h_{\perp}, (I-p^x) h_{\perp}\ket^x \\
        &= \bar{\cE}^x(\bar{h}) + \frac{1}{B_x}\sum_{z\succ x}\frac{\ft_{xz}}{\ft}\E^z h_{\perp}^2.
    \end{align}
    where $\bar{\cE}^x$ is the Dirichlet energy relative to the coarse-grained walk $\bar{p}^x$ with stationary distribution $\bar{\pi}^x$.
    Let $\bar{\E}^x,\overline{\Var}^x$ denote those relative to the coarse-grained $\bar{\pi}^x$ and $\E^{z},\Var^{z}$ denote those relative to uniform distribution $\pi^z$ on $\cT(z)$ (which is equal to the conditional distribution $\pi^x(\cdot|z) = \pi^z$).
    Then by total variance decomposition, we have
    \begin{align}
        \Var^x h &= \bar{\E}^x \Var^{z} h + \overline{\Var}^x \E^{z} h\\
        &= \overline{\Var}^x\bar h+\frac{1}{B_x}\sum_{z\succ x}\E^z h_{\perp}^2.
    \end{align}
    Since $\ft_{xz}\ge 2$ for $z\succ x$, the fast energy is at least $2/\ft$ times the fast variance.
    Suppose that the coarse-grained version has $\gap \bar{p}^x$.
    Then by the Poincare inequality (which utilizes irreducibility), we have 
    \begin{align}
        \Var^x h &\le \frac{1}{\gap \bar{p}^x} \bar{\cE}^x(\bar{h}) + \frac{1}{2/\ft} \frac{1}{B_x} \sum_{z\succ x} \frac{\ft_{xz}}{\ft} \E^z h_\perp^2 \\
        &\le \left(\min \left(\gap \bar{p}^x, \frac{2}{\ft}\right)\right)^{-1} \cE^x (h)
    \end{align}
    Hence,
    \begin{equation}
        \gap p^x \ge \min \left(\gap \bar{p}^x, \frac{2}{\ft}\right)
    \end{equation}
    It thus remains to bound the gap of the coarse-grained random walk.
    To bound the slow gap, write $H(z)=\bar h(z)$ and define
    \begin{equation}
        H_q=\frac{1}{B_q}\sum_{z \succ q}H(z),\qquad A_q=\sum_{z\succ q}(H(z)-H_q)^2.
    \end{equation}
    The coarse-grained Dirichlet energy is exactly
    \begin{align}
        \bar{\cE}^x(H)&= \frac{1}{2}\sum_{z,z'} \bar{\pi}^x(z) \bar{p}^x(z,z') (H(z)-H(z'))^2 \\
        &=\frac{1}{2\ft B_x}\sum_{q\succ x}\frac{1}{B_q}\sum_{z,z' \succ q}(H(z)-H(z'))^2 \\
        &=\frac{1}{\ft B_x}\sum_{q\succ x}A_q.
    \end{align}
    If $H$ is nonconstant, choose terminal labels $z_-,z_+$ attaining its minimum and maximum. In (connected) local graph $\cG^x$, take a shortest path from $z_-$ to $z_+$. Write its terminal labels as $z_0=z_-,\ldots,z_m=z_+$ and its qubits as $q_1,\ldots,q_m$, with $z_{i-1},z_i \succ q_i$. 
    These qubits are distinct, so $m\le\fw$. Moreover,
    \begin{equation}
        (H(z_i)-H(z_{i-1}))^2
        \le2\bigl((H(z_i)-H_{q_i})^2+(H(z_{i-1})-H_{q_i})^2\bigr)\le2A_{q_i}.
    \end{equation}
    Cauchy--Schwarz and the variance bound by one quarter of the squared range therefore give
    \begin{align}
        (\max H-\min H)^2&\le m\sum_{i=1}^m(H(z_i)-H(z_{i-1}))^2\le2\fw\sum_{q\succ x}A_q,\\
        \overline{\Var}^x H&\le\frac{\fw}{2}\sum_{q\succ x}A_q
        =\frac{\ft B_x\fw}{2}\bar{\cE}^x(H).
    \end{align}
    Since $B_x\le \fw\fd$, the slow gap is at least $2/(\ft\fw^2\fd)$. The statement then follows.
\end{proof}

\begin{corollary}[Lower Bound]
    \label{cor:X-lower-bound}
    Given $h^x\in h^0(x)$, there are constants $c_{x,j}\in \F_2$ ($j$ ranges over terminal components $\cG^{x,j}$) such that 
    \begin{equation}
        \frac{1}{s^D} \sum_{q\succ x} |h^x  + c_{x,j(q)}|_{\cT(q)} \le \frac{1}{\gap p^x}\Psi^x(\delta^x h^x) 
    \end{equation}
\end{corollary}

\begin{proof}
    For notation simplicty, we shall assume that the local graph $\cG^x$ is connected so that $p^x$ is irreducible; the case where there are multiple components follows similarly since $p^x$ is a direct sum of its irreducible restrictions $p^{x,j}$.
    Recall in Remark \ref{rem:Q-motivation}, the inequality is obtained by computing the variance.
    For the random walk in Definition \ref{def:Q-RW}, the Dirichlet and variance of binary functions are equal.
    However, this is not true in general, and thus we use Lemma \ref{lem:X-gap} and the Poincare inequality.
    Specifically, let $\hat{h}^x$ be either $h^x$ or $h^x +\bm{1}$ such that $\E^x \hat{h}^x(w_0) = \Pr^x[ \hat{h}^x(w_0) = 1]$ is minimized, i.e, $\le 1/2$.
    Note that since $\cG^x$ is connected, we see that 
    \begin{equation}
        \Pr^x[ \hat{h}^x(w_0) = 1] = \frac{1}{B_x s^D} 
    \end{equation}
    Therefore, by the Poincare inequality,
    \begin{align}
        \Var^{x} \hat{h}^x(w_0) &\le \frac{1}{\gap p^x}\cE^x(\hat{h}) \\
        \Pr^x[ \hat{h}^x(w_0) = 1] \Pr^x[ \hat{h}^x(w_0) = 0] &\le \frac{1}{\gap p^x} \frac{1}{2 \ft B_x} \Psi^x(\delta^x h^x)\\
        \frac{1}{s^D} |\hat{h}^x|_{\cT(x)} &\le \frac{1}{\ft \gap p^x} \Psi^x(\delta^x h^x)
    \end{align}
    Finally, note that 
    \begin{align}
        \sum_{q\succ x} |\hat{h}^x|_{\cT(q)} &\le \sum_{q\succ x} \sum_{z\succ q} |\hat{h}|_{\cT(z)} \\
        &\le \sum_{z\succ x} |\hat{h}^x|_{\cT(z)} \left(\sum_{q} 1\{z \succ q \succ x\}\right)\\
        &\le \ft |\hat{h}^x|_{\cT(z)}
    \end{align}
    The statement then follows.
\end{proof}
\begin{remark}[Stabilizer]
    \label{rem:stabilizer}
    Let
    \begin{equation}
        r_x = \sum_{q\succ x} q c_{x,j(q)}
    \end{equation}
    Then $\delta r_x =0$ and $r_x$ is supported in $\succ x$.
    Hence, by local triviality\footnote{As long as the seed code is locally trivial, then any $i\ge 0$ level $C\super{i}$ is locally trivial by local stability \cite{yuan2026one}}, it is a stabilizer in input code $C$.
\end{remark}

\section{Memory Time Bound}
\label{sec:memory-upper-bound}

Consider a stabilizer Hamiltonian on $n$ qubits in a $D$-dimensional box of side length $L$, with bounded interaction range, qubit density, and check degree.
Work on the full Pauli label space $Q=\mathbb F_2^{2n}$ (phases omitted). Write $S e$ for the full syndrome and $E(e)=|S e|$ for its energy. A single-qubit Pauli update $q$ adds its label to $e$. We assume independent single-qubit Pauli bath couplings including the $X$ and $Z$ updates. Following the heat-bath convention of Ref.~\cite{yuan2026optimal}, define for single-qubit $q$ transitions 
\begin{equation}
    q_{\rm HB}(e,e+q)=\frac{1}{1+e^{\beta(E(e+q)-E(e))}},
    \qquad E(e)=|S e|.
    \label{eq:memory-heat-bath-rate}
\end{equation}
The induced Davies error process is reversible with respect to $\pi_\beta(e)\propto e^{-\beta E(e)}$. Assume its rates depend on the syndrome and satisfy
\begin{equation}
    q_{\rm Dav}(e,e+q)\ge c_\beta q_{\rm HB}(e,e+q), \quad c_\beta\ge c_0e^{-c_1\beta}
\end{equation}
for constants $c_0,c_1$ independent of $n$ and $\beta$. 
This is the rate comparison used in the Davies-dynamics appendix of Ref.~\cite{yuan2026optimal}.
Let $V$ embed the logical register in the code space. For each valid syndrome $s$, choose a Pauli decoder representative $r(s)$ with $Sr(s)=s$ and write $P_e$ for the Pauli of label $e$. The decoder-defined thermal encoding is
\begin{equation}
    \operatorname{Enc}_{\beta,r}(\rho)
    =\sum_s \mu_\beta(s) P_{r(s)}V\rho V^\dagger P_{r(s)}^\dagger,
    \qquad \mu_\beta(s)=\frac{e^{-\beta |s|}}{\sum_{s'\in\operatorname{im}S}e^{-\beta |s'|}} .
    \label{eq:decoder-thermal-encoding}
\end{equation}
Readout can measure the syndrome and undo its representative, so this encoding is exactly recoverable initially. It is the thermal encoding of Ref.~\cite{balasubramanian2026passive} in the tensor decomposition specified by the decoder. For either this preparation or code-space initialization $\rho\mapsto V\rho V^\dagger$, define $T_{\rm mem}$ as the first time the optimal recovered entanglement fidelity falls below $2/3$, using a maximally entangled state of the entire logical register and an untouched reference of the same dimension.

\begin{theorem}[Upper bound]
    \label{thm:slab-sweep-memory-upper}
    For fixed $D\ge3$ and $\beta\ge\beta_0>0$, the memory time for either initialization satisfies
    \begin{equation}
        T_{\rm mem}\le O\!\left(\frac{n^2}{c_\beta}\right)
        e^{O(\beta L^{D-2})},
        \qquad
        \log T_{\rm mem}=O(\beta L^{D-2}).
        \label{eq:slab-sweep-memory-upper}
    \end{equation}
    The constants depend only on $\beta_0$, the bath-rate bounds, the dimension, and the geometric locality bounds.
\end{theorem}

\begin{proof}
    Proposition 1 of Bravyi--Terhal~\cite{bravyi2009nogo} supplies a nontrivial logical Pauli $\ell$ with energy barrier $\Delta(\ell) = O(L^{D-2})$ and a monotone\footnote{The qubit change is different at each step} single-qubit Pauli path $\ell_{\bullet} = (\ell_0,\ldots,\ell_\tau): 0 \to \ell$ which achieves this energy barrier so that
    \begin{equation}
        \tau\le n,\quad \Delta(\ell)=\max_{t} |S\ell_t| =O(L^{D-2}).
    \end{equation}
    We convert this sweep to a memory bound by a cut comparison, in the same reversible-chain framework as Ref.~\cite{temme2017thermalization}. First consider the heat-bath process, working with Pauli labels modulo phase (the $\F_2$ vector spaces $Q$). 
    A collection $\cS$ of Paulis (chains) is separating if $\cS$ contains only one of $e$ or $e+\ell$ for any error $e \in Q$, and write
    \begin{equation}
        \mathsf Q(\cS,\cS^c)=\sum_{e\in \cS}\sum_{q:e+q\notin \cS}\pi_\beta(e)q_{\rm HB}(e,e+q),
        \qquad \Phi(\cS)=\frac{\mathsf Q(\cS,\cS^c)}{\pi_\beta(\cS)}.
    \end{equation}
    Route each $e\in\cS$ along $e+\ell_0,\ldots,e+\ell_\tau$. Since $\cS$ is separating, $e+\ell$ lies outside $\cS$, so the route crosses the cut. Assign $e$ to its first crossing edge $uv$, i.e., $e\mapsto uv$ is such that $u,v$ differ by a single qubit and one of $u,v$ belongs in $\cS$, while the other $\notin \cS$.
    We bound the total Gibbs weight assigned to each undirected cut edge.
    By sub-additivity,
    \begin{align}
        E(u),E(v)&\le E(e)+\Delta(\ell),\\
        \pi_\beta(u),\pi_\beta(v)&\ge e^{-\beta\Delta(\ell)}\pi_\beta(e).
    \end{align}
    Detailed balance makes the undirected edge conductance
    \begin{equation}
        \mathsf Q(uv) :=\pi_\beta(u)q_{\rm HB}(u,v) \ge\frac12e^{-\beta\Delta(\ell)}\pi_\beta(e)
    \end{equation}
    Thus every starting point assigned to this edge has weight at most $2e^{\beta\Delta(\ell)}\mathsf Q(uv)$. Moreover, the edge determines its update $q=u+v$. 
    By the monotone property of $\ell_{\bullet}$, each qubit is flipped only once in the sweep, and thus the qubit flip along edge $uv$ occurs at most once along the Pauli path $\ell_{\bullet}$. 
    Summing their weights over the cut gives
    \begin{align}
        \pi_\beta(\cS)
        &=\sum_{e\in\cS}\pi_\beta(e)\\
        &\le 2 e^{\beta\Delta(\ell)}
        \sum_{e\in \cS} \sum_{uv:u+v\text{ a single-qubit update}} \mathsf Q(uv)1\{e\mapsto uv\} (1\{u\in \cS,v\notin \cS\} + 1\{u\notin \cS,v\in \cS\}) \\
        &\le 4e^{\beta\Delta(\ell)}Q(\cS,\cS^c).
    \end{align}
    Hence, if $\cS$ is nonempty separating relative to $\ell$, we have
    \begin{equation}
        \Phi(\cS)\ge\frac14 e^{-\beta \Delta(\ell)}
    \end{equation}
    Note that translation by logical $\ell$ commutes with the generator. 
    Let $\lambda_{\rm odd}^{\rm HB}$ be the heat-bath gap on functions satisfying $g(e+\ell)=-g(e)$. The positive level sets of such a function are separating; the Dirichlet Cheeger inequality applied to its positive and negative parts gives
    \begin{equation}
        \lambda_{\rm odd}^{\rm HB}\ge
        \frac{\inf_\cS\Phi(\cS)^2}{2 \nu_{\rm exit}}
        \ge\frac{1}{96n}e^{-2\beta \Delta(\ell)},
        \qquad \nu_{\rm exit} = \max_{e} \sum_{e'\ne e} q_{\rm HB} (e,e')\le 3n.
    \end{equation}
    Comparing Dirichlet forms on the same odd subspace gives $\lambda_{\rm odd}^{\rm Dav}\ge c_\beta\lambda_{\rm odd}^{\rm HB}\ge c_\beta e^{-2\beta \Delta(\ell)}/(96n)$.
    Let $p_t$ be the distribution of the cumulative Pauli label, including the preparation label. Conditional on that label, the initial state lies in a definite syndrome sector. The syndrome-dependent rates therefore evolve $p_t$ by the same error process for either preparation. Write $h_t=p_t/\pi_\beta$ and $J_\ell h(e)=h(e+\ell)$. Reversibility and commutation with $J_\ell$ give
    \begin{equation}
        \|p_t-J_\ell p_t\|_{\rm TV}
        =\tfrac12\|h_t-J_\ell h_t\|_{1,\pi_\beta}
        \le e^{-\lambda_{\rm odd}^{\rm Dav}t}
            \tfrac12\|h_0-J_\ell h_0\|_{2,\pi_\beta}
        \le e^{-\lambda_{\rm odd}^{\rm Dav}t}\|h_0\|_{2,\pi_\beta}.
    \end{equation}
    For a code-space start $p_0$ is a point mass at zero and $\|h_0\|_{2,\pi_\beta}=\pi_\beta(0)^{-1/2}\le 2^n$. For thermal encoding, every syndrome fiber has $M=|\ker S|$ labels of equal Gibbs weight, so $\pi_\beta(e)=\mu_\beta(Se)/M$. Equation~\eqref{eq:decoder-thermal-encoding} gives $h_0(e)=M\,\mathbf{1}\{e=r(Se)\}$ and hence $\|h_0\|_{2,\pi_\beta}=\sqrt M\le 2^n$. This bound holds for any choice of representatives.

    To translate label mixing into loss of logical information, replace $p_t$ by $\bar p_t=(p_t+J_\ell p_t)/2$. The resulting channel applies the equal mixture of the identity and the nontrivial logical Pauli induced by $\ell$ before the physical error channel. This dephases one logical qubit (in a suitable logical basis). Its entanglement fidelity after any recovery is at most $1/2$: the two measurement branches each have Schmidt rank at most half the logical dimension across the reference cut, even after processing the output. For a fixed recovery the fidelity is an average of numbers in $[0,1]$ over Pauli labels, so replacing $\bar p_t$ by $p_t$ increases even the optimal fidelity by at most $\|p_t-\bar p_t\|_{\rm TV}=\|p_t-J_\ell p_t\|_{\rm TV}/2$. Taking the total variation to be at most $1/4$ therefore gives
    \begin{equation}
        T_{\rm mem} =O\!\left(\frac{n}{\lambda_{\rm odd}^{\rm Dav}}\right).
    \end{equation}
    Applying the gap bound above, and the fact that $\Delta(\ell)=O(L^{D-2})$ and  $n=O(L^D)$, yields the statement.
\end{proof}

% For the Cartesian RG output, $L$ in Theorem~\ref{thm:slab-sweep-memory-upper} is the final physical side length. In the notation of Theorem~\ref{thm:almost-optimal-SC}, this is $\widetilde O(L)$ in the seed side length, giving $\log T_{\rm mem}=\widetilde O(L^{D-2})$ at fixed temperature.

\section{Linear-Time Stable Decoder}
\label{sec:stable-decoder}

The syndrome-repair construction of Gay--Jeronimo~\cite{gay2026asymptotically} gives a linear-time decoder with adversarial stability at linear syndrome weight. We treat the two CSS sectors separately and fix the family parameters, with incidence lists and local matrices supplied with the code.

\begin{theorem}[Stable decoding of the Gay--Jeronimo codes]
    \label{thm:GJ-stable-decoder}
    The good binary CSS family of Theorem 2.4.3 of Ref.~\cite{gay2026asymptotically} admits a deterministic decoder $\cE_0$ and constants $a,\rho,\gamma>0$, independent of its length $n$, such that
    \begin{equation}
        T(\cE_0)=O(n),\qquad
        \delta\cE_0(\sigma)=\sigma,\qquad
        |\cE_0(\sigma)|\le a|\sigma|
        \quad(\sigma\in\im\delta,\ |\sigma|\le\rho n).
    \end{equation}
    It corrects every error of reduced weight at most $\gamma n$. For every fixed step size $w$, it is adversarially $w$-stable up to syndrome weight $\Omega(n)$.
\end{theorem}

\begin{proof}
    The proof uses the locally cominimal distance bound (Corollary 6.3.2), local syndrome descent (Lemma 6.4.1), and transpose filling construction (Proposition 7.3.3) of Ref.~\cite{gay2026asymptotically}. All geometric degrees, field sizes, and stalk dimensions in its family are fixed; block and binary weights therefore differ by constant factors (Proposition 8.1.1 therein).

    For the coboundary sector, use the descent in Lemma 6.4.1: a nonzero cocycle below the locally cominimal distance has a correction on one vertex star that strictly decreases its block weight. Each correction has bounded weight, so at most $|\sigma|_b$ moves fill $\sigma$ with weight $O(|\sigma|_b)$.

    For the transpose sector, apply Proposition 7.3.3 to the syndrome in degree $p-1$, where $p$ is the qubit degree in the reference's $t$-dimensional complex. Its lifting produces a cocycle $b$ of the auxiliary cosheaf $\mathcal K$ in degree $t-p+1$, with $|b|_b\le B|\sigma|_b$ for a fixed $B$. Choose $\rho$ so this is below $m^{t-p+1}(\mathcal K)$, and use Lemma 6.4.1 to fill $b$, instead of the minimum-weight primitive used in that proposition. The same descent back through the anchored arrays gives the required correction and its linear weight bound.

    For a linear-time implementation, enumerate all corrections on each constant-size star once. Initialize a FIFO queue with all stars and maintain a flag preventing duplicate entries. On processing a star, test its finite correction list and apply the first strictly improving move, if any. A move changes only $O(1)$ syndrome blocks; requeue all stars whose tests involve those blocks. There are $O(n)$ initial tests and $O(1)$ new tests per move, hence $O(n+|\sigma|_b)=O(n)$ work. Fixing the lists and queue order makes the map deterministic. Emptying the queue at a nonzero syndrome reports failure; below the stated threshold this cannot happen. The transpose construction adds only a fixed number of passes through $O(n)$ anchored entries, using constant-size right inverses and cube contractions. The resulting correction satisfies the weight bound for a fixed constant $a$.

    Finally, let $d_0\ge\delta_0 n$ be the quantum distance. For valid $\sigma_\pm$ with $\sigma_-+\sigma_+=\delta e$ and $|e|\le w$, the chain
    \begin{equation}
        z=e+\cE_0(\sigma_-)+\cE_0(\sigma_+)
    \end{equation}
    is a cycle and has $|z|\le w+2aR$ when $|\sigma_\pm|\le R$. Hence it is a stabilizer whenever
    \begin{equation}
        R\le\rho n,\qquad 2aR+w<d_0.
        \label{eq:GJ-stable-radius}
    \end{equation}
    This gives radius $\Omega(n)$ for every fixed $w$. If an error has reduced weight $r$, its syndrome has weight at most $\fd r$, and the residual cycle has a representative of weight at most $(1+a\fd)r$. Taking $\gamma\fd\le\rho$ and $(1+a\fd)\gamma<\delta_0$ proves the correction-radius assertion. Both arguments apply to each CSS sector, and hence to their Pauli combination after adjusting constants.
\end{proof}

\begin{theorem}[Optimal Layer Codes with stable linear-time decoding]
    \label{thm:stable-layer-decoder}
    Fix $D\ge3$ and use the codes of Theorem~\ref{thm:GJ-stable-decoder}, of length $n=\Theta(L^{D-2})$, as inputs to the $D$-dimensional Layer Codes of Ref.~\cite{yuan2026optimal}. The output is geometrically local and has optimal parameter scaling
    \begin{equation}
        N=\Theta(L^D),\qquad k=\Theta(L^{D-2}),\qquad d=\Theta(L^{D-1}).
    \end{equation}
    It admits a decoder running in $O(N)$ time, correcting all errors of reduced weight $\Omega(L^{D-1})$, and adversarially $w$-stable up to syndrome weight $\Omega(L^{D-2})$ for each fixed $w$.
\end{theorem}

\begin{proof}
    The parameter bounds follow from Theorem 36 and Corollary 47 of Ref.~\cite{yuan2026optimal}. Its linear-time SDR and cleaning (Theorems 38 and 39) satisfy, for constants $\kappa_0,A_0$ independent of $L$,
    \begin{equation}
        |\desc\sigma|\le\kappa_0|\sigma|,\qquad
        \|\desc e\|_{\rm stab}\le\frac{A_0}{L}\|e\|_{\rm stab}.
    \end{equation}
    Use its concatenated decoder (Definition 41),
    \begin{equation}
        \cE_L(\sigma)=f(\sigma)+\iota\cE_0(\desc\sigma).
    \end{equation}
    The runtime is $O(N)+O(n)=O(N)$. The physical contraction and noise-reduction theorem (Theorem 43 therein) give correction radius $\gamma nL/A_0=\Omega(L^{D-1})$. To prove adversarial stability, compare two valid syndromes as follows.
    Suppose $\sigma_-+\sigma_+=\delta e$ with $|e|\le w$. Choose any lift $a_-$ of $\sigma_-$ and set $a_+=a_-+e$. Let
    \begin{equation}
        \tau_\pm=\desc\sigma_\pm,\qquad r=\desc a_-+\desc a_+.
    \end{equation}
    Layer-local stability (Lemma 45 of Ref.~\cite{yuan2026optimal}, importing Lemma 55 of Ref.~\cite{yuan2026one}) gives $|r|\le\beta w$ for a constant $\beta$, and the chain-map identity gives $\delta r=\tau_-+\tau_+$. The seed theorem therefore makes
    \begin{equation}
        r+\cE_0(\tau_-)+\cE_0(\tau_+)
    \end{equation}
    a stabilizer whenever $|\sigma_\pm|\le R$, $\kappa_0R\le\rho n$, and $2a\kappa_0R+\beta w<d_0$. This chain is the projection of the fine cycle $e+\cE_L(\sigma_-)+\cE_L(\sigma_+)$. Since the SDR induces an isomorphism on logical classes, the fine cycle is also a stabilizer. These inequalities allow $R=\Omega(n)=\Omega(L^{D-2})$.
\end{proof}

\bibliography{refs.bib}

\end{document}